\documentclass[aps,superscriptaddress,pra,reprint,amsmath,amssymb,nofootinbib]{revtex4-2}
\usepackage[T1]{fontenc}
\usepackage{times}
\usepackage{amsthm,bm,mathtools}
\usepackage[colorlinks=true,linkcolor=blue,urlcolor=blue]{hyperref}
\usepackage{comment}
\hypersetup{pdftitle={Universality of Entanglement Purification},
 pdfsubject={APS manuscript draft with detailed supplemental proofs}}
\allowdisplaybreaks[2]
\newtheorem{theorem}{Theorem}
\newtheorem{lemma}[theorem]{Lemma}
\newtheorem{proposition}[theorem]{Proposition}
\newtheorem{corollary}[theorem]{Corollary}
\theoremstyle{definition}

\theoremstyle{remark}

\DeclareMathOperator{\Tr}{Tr}
\DeclareMathOperator{\supp}{supp}
\DeclareMathOperator{\ran}{ran}
\DeclareMathOperator{\SR}{SR}
\DeclareMathOperator{\SN}{SN}

\DeclareMathOperator{\vecop}{vec}
\DeclareMathOperator{\rank}{rank}
\DeclareMathOperator{\diag}{diag}
\newcommand{\ket}[1]{\lvert #1\rangle}
\newcommand{\bra}[1]{\langle #1\rvert}
\newcommand{\braket}[2]{\langle #1|#2\rangle}
\newcommand{\proj}[1]{\ket{#1}\bra{#1}}
\newcommand{\cE}{\mathcal E}
\newcommand{\cT}{\mathcal T}
\newcommand{\cH}{\mathcal H}
\newcommand{\cG}{\mathcal G}
\newcommand{\cM}{\mathcal M}
\newcommand{\cA}{\mathcal A}
\newcommand{\cN}{\mathcal N}
\newcommand{\cS}{\mathcal S}
\newcommand{\cV}{\mathcal V}
\newcommand{\fvec}{\boldsymbol F}
\newcommand{\Fout}{F_{\mathrm{out}}}
\newcommand{\Fjoint}{F_{\mathrm{joint}}}
\newcommand{\Feff}{F_{\mathrm{eff}}}
\newcommand{\Fstar}{F_\star}
\newcommand{\tr}{\mathrm{Tr}}

\newif\ifSupplementContentsActive
\newcommand{\StartSupplementContents}{\SupplementContentsActivetrue}
\makeatletter
\newcommand{\PrintSupplementContents}{%
 \begingroup
 \section*{Contents}
 \SupplementContentsActivefalse
 \let\SavedContentsLine\contentsline
 \renewcommand{\contentsline}[4]{%
  \ifSupplementContentsActive
   \SavedContentsLine{##1}{##2}{##3}{##4}%
  \fi}
 \let\appendix\appendix@toc
 \@starttoc{toc}%
 \endgroup
 \addtocontents{toc}{\protect\StartSupplementContents}%
}
\makeatother

\begin{document}
\title{Universality of Entanglement Purification}

\author{Allen Zang}
\thanks{These authors contributed equally.}
\altaffiliation[Present address: ]{QuEra Computing Inc., Boston, MA, USA}
\affiliation{Pritzker School of Molecular Engineering, University of Chicago, Chicago, IL, USA}

\author{Xinan Chen}
\thanks{These authors contributed equally.}
\affiliation{Department of Electrical and Computer Engineering, University of Illinois Urbana-Champaign, Urbana, IL, USA}
\affiliation{Ming Hsieh Department of Electrical and Computer Engineering, University of Southern California, Los Angeles, CA, USA}

\author{Eric Chitambar}
\affiliation{Department of Electrical and Computer Engineering, University of Illinois Urbana-Champaign, Urbana, IL, USA}

\author{Martin Suchara}
\affiliation{IonQ Inc., College Park, MD, USA}

\author{Tian Zhong}
\affiliation{Pritzker School of Molecular Engineering, University of Chicago, Chicago, IL, USA}

\begin{abstract}
    Entanglement purification protocols (EPPs) transform multiple noisy entangled states into fewer less noisy ones. EPPs are thus an essential primitive for resource state preparation in fault-tolerant quantum information processing. Although commonly assumed, identical copies of noisy input state is almost never justified in reality. The potential heterogeneity among the multiple input states poses a natural and important question: can EPPs guarantee that the successful output state always has no lower fidelity than all input states, i.e. can EPPs be universal? Despite the importance, only partial no-go results were known for EPPs of 2-qubit Bell states. Here, we completely examine all pure entangled target states defined on an arbitrary number of qudits of arbitrary local dimension, under arbitrary noise but with fidelity above an arbitrarily high threshold. We rule out nontrivial separable (SEP) universal EPPs under multiple natural operational settings characterized by different levels of available information and catalysis. Exceptions exist only when the target state has a rank-deficient one-party reduced state and the best input is known, or when a mixed catalyst only needs marginal preservation on success. We further generalize to $n$-to-$k$ EPPs and the effective successful output fidelity is given by the $k$-th root of the joint fidelity of the $k$ outputs, and $k>1$ eliminates the nontrivial exceptions for one-output EPPs. In contrast, for arbitrary pure target state and $n\ge 2,k\ge 1$, there always exist completely positive partial transpose-preserving (PPT) universal EPPs, as long as the input states have sufficiently high fidelity.
\end{abstract}

\maketitle

\section{Introduction}
Entanglement~\cite{horodecki2009quantum} is one of the most important resources for quantum information processing. Entangled states enable protocols and applications that span across quantum computing, quantum communication, and quantum metrology. Bipartite entangled states, such as the canonical Bell state, underlie quantum teleportation~\cite{bennett1993teleporting}, superdense coding~\cite{bennett1992communication}, and entanglement-based quantum key distribution~\cite{ekert1991quantum}, while it also permit certified randomness via Bell's theorem~\cite{pironio2010random}. Multipartite entanglement further empower quantum secret sharing~\cite{hillery1999quantum}, conference key agreement~\cite{proietti2021experimental}, measurement-based quantum computing~\cite{raussendorf2001one}, and distributed quantum sensing~\cite{komar2014quantum,zhang2021distributed}. Distributed quantum computing~\cite{cirac1999distributed,eisert2000optimal,jiang2007distributed} and quantum communication networking~\cite{kimble2008quantum,wehner2018quantum,azuma2023quantum} would not be possible without such entangled states. Beyond these, entangled states find important applications in quantum error correction and fault-tolerant quantum computing~\cite{shor1996fault,knill2005quantum,brun2006correcting} as well.

We need high-fidelity entangled states to realize all these protocols and applications. In practical scenarios, however, quantum entanglement is fragile and suffers from decoherence, which drastically impacts the utility of quantum entanglement. A common way to resolve this problem is by performing entanglement purification protocols (EPPs) \cite{bennett1996purification,deutsch1996quantum, bennett1996mixed,dur2007entanglement,horodecki2009quantum}, which aim at transforming multiple noisy entangled states into fewer highly entangled states by performing local operations and classical communication (LOCC) \cite{chitambar2014everything}. Significant theoretical progress has been made on understanding the performance of EPPs when the inputs are independent and identically distributed (i.i.d.). The asymptotic rate of purifying entangled states into maximally entangled states with vanishing error (i.e., distillable entanglement) was characterized by Devetak and Winter \cite{devetak2005distillation}, and various lower and upper bounds of distillable entanglement have been proposed \cite{garciapatron2009reverse,rains2001semidefinite,christandl2004squashed}. Similar efforts have been made in the non-asymptotic regime as well, as the rate of converting finite copies of an entangled state into maximally entangled states up to a small error was extensively studied in Refs. \cite{buscemi2010distilling,hahn2025deterministic,fang2019non}. 

However, much less is known about the EPPs' performance when the input states are not identical copies. In particular, for all known EPPs, when the input entangled states are sufficiently different, the output state may have lower quality than one of the input states. Zang and Chen \textit{et al.} \cite{zang2025no} investigated the possibility of universal EPP, in the sense that the EPP always produces an output state that is closer to the maximally entangled state than the input states on success, with the input states being arbitrarily selected from some allowed set. It was shown that when the input states can be arbitrary two-qubit entangled states, no such universal EPP can be implemented with separable (SEP) operations, which include LOCC. Related questions have since been raised in other contexts. In Ref. \cite{he2025no}, the authors showed that universal state purification cannot be achieved using classically simulable operations, while Ref. \cite{liu2025no} proved that universal state purification is impossible if a pure output that depends nontrivially on the unknown input is required. Nevertheless, these results still implicitly assume identical copies of input state, including more recent results on universal quantum resource or entanglement distillation~\cite{lami2026universal,tirone2026universal,takagi2026universal}. On the other hand, Ref. \cite{chen2026universal} found an entanglement-assisted encoding and decoding strategy that universally improves the worst-case fidelity of arbitrarily given quantum channels as long as these channels satisfy a weak fidelity threshold.

In the present work, we extend EPP target state from 2-qubit Bell state to \textit{every entangled pure target state}, shared by any number of parties with arbitrary local dimensions, and we determine when universal EPP is possible. The parties share $n$ independently prepared noisy versions of the target, whose fidelities with it may differ and are promised only to exceed a threshold, which may be arbitrarily close to one. A protocol is universal if, whenever it succeeds, its output fidelity is at least the largest input fidelity, and nontrivial if it is strictly larger for some inputs. Our no-go theorems hold for SEP and thus LOCC EPPs, and we contrast them with the larger class of operations that completely preserve positivity of the partial transpose (PPT). Section~\ref{sec:setting} makes these notions precise.

Our first result is that, when the position of the best input is unknown, no SEP protocol is universal for any entangled pure target, any $n\ge2$ and any threshold (Theorems~\ref{thm:bell} and~\ref{thm:mp-unordered}). We then consider the case where the position of the best input is known, which may occur because entangled states stored in quantum memories at earlier times suffer from more noise than those stored later. Retaining the best input and discarding all others is then trivially universal. We show that every universal SEP protocol is trivial if and only if every one-party reduced state of the target has full rank (Theorem~\ref{thm:mp-ordered}). Otherwise, each party can test whether its share of the best input lies in the support of its reduced state, which gives a nontrivial universal LOCC protocol. Restricting the noise, for example to depolarizing noise, allows further exceptions for some targets, such as $W$ states~\cite{dur2000three}, but none for targets whose one-party reduced states are all maximally mixed (Sec.~\ref{sec:multipartite}). A catalyst that is exactly preserved on success changes none of these conclusions (Theorem~\ref{thm:catalyst}), whereas a mixed catalyst that only needs marginal preservation on success allows a nontrivial universal LOCC protocol with one output, even when the best input is unknown (Sec.~\ref{sec:catalytic}).

We then extend universality to protocols with $k$ outputs by requiring the $k$-th root of their joint fidelity to be no lower than any input fidelity. For $k\ge2$, no SEP protocol is universal for any entangled pure target, even if the full order of the inputs is known and a catalyst is preserved on success, exactly or only in marginal (Theorem~\ref{thm:multiple}). Several outputs thus remove every exception found for one output. In contrast, for every entangled pure target, $n\ge2$ and $k\ge1$, a PPT protocol is universal and nontrivial once the threshold is high enough, and it needs neither order information nor a catalyst (Theorem~\ref{thm:ppt}).

\section{Preliminaries}
\label{sec:setting}

We consider $m\ge2$ separated parties that share $n\ge2$
independently prepared noisy entangled states and wish to
distill a state closer to a known pure target. Each input lives on
$\cH=\bigotimes_{a=1}^m\cH_a$, where party $a$ holds a system of
dimension $d_a$, and $D=\prod_ad_a$ is the dimension of one input. The
target is a known unit vector $\ket\psi\in\cH$ with projector
$P=\proj\psi$, and $Q=I-P$ projects onto its orthogonal complement.
Input $i$ is in the state $\rho_i$. The inputs are independent but may be
different, so the joint input is $\rho=\rho_1\otimes\cdots\otimes\rho_n$.
We measure the quality of each input by its fidelity with the target,
\begin{equation}
 F_i=\Tr(P\rho_i),
 \label{eq:fidelity}
\end{equation}
which is the overlap with the specified $\psi$, without an optimization
over local unitaries.

A purification protocol with $k$ outputs is a two-outcome quantum
instrument $\{\cE,\cE_{\rm fail}\}$ from $\cH^{\otimes n}$ to
$\cH^{\otimes k}$. Both maps are completely positive and trace
nonincreasing (CP-TNI), and their sum preserves trace. The success branch
$\cE$ is fixed before the inputs are supplied. It may depend on $\psi$,
$n$, $k$, the threshold below, and any order information, but not on the
unknown states or fidelities. For one output, its success probability is
$p_{\cE}(\rho)=\Tr\cE(\rho)$, and, when $p_{\cE}(\rho)>0$, its conditional
fidelity is
\begin{equation}
 F_{\cE}(\rho)=\frac{\Tr[P\cE(\rho)]}{p_{\cE}(\rho)}.
 \label{eq:conditional-fidelity}
\end{equation}
The corresponding universality requirement for several outputs is introduced in
Sec.~\ref{sec:multiple}.

A promise specifies a family $\cS$ of states on $\cH$ that contains
$P$, together with a threshold $0\le\tau<1$. The promised inputs are all
products of states $\rho_i\in\cS$ with $\tau<F_i\le1$ for every $i$.
Any number of inputs may be perfect, including all of them. Unless stated
otherwise, $\cS$ contains every density operator. A fixed success branch
is \emph{universal} on a promise if it succeeds with positive probability
on at least one promised input and satisfies
\begin{equation}
 F_{\cE}(\rho)\ge\max_iF_i
 \label{eq:universality}
\end{equation}
on every promised input on which it succeeds. It is \emph{nontrivial} if
this inequality is strict for at least one of them. Universality thus asks for no loss relative to the best
input, whose position need not be known, rather than for a gain at every
input. No numerical lower bound on the success probability is imposed.
Every nonzero branch nevertheless succeeds on every full-rank input
[Eq.~\eqref{eq:full-rank-success}], so a universal branch can decline
only rank-deficient inputs, such as those in which some $\rho_i$ is perfect. A promised
input on which $\cE$ succeeds with positive probability but violates
Eq.~\eqref{eq:universality}, or its counterpart for several outputs in
Sec.~\ref{sec:multiple}, is called a \emph{non-universality
witness}. When the
position of the best input is known, we label that input $1$, so the
promise adds $F_1=\max_iF_i$. Ties are allowed, and supplying the entire
order $F_1\ge\cdots\ge F_n$ changes none of the results below. Retaining
input~1 and discarding the others is then universal, and the question
becomes whether a nontrivial universal branch exists.

We bound local operations and classical communication (LOCC) by two
larger classes~\cite{chitambar2014everything}. A success branch is \emph{separable}
(SEP) if it has a finite Kraus decomposition
$\cE(X)=\sum_\ell K_\ell XK_\ell^\dagger$ into product operators
\begin{equation}
 K_\ell=K_{\ell,1}\otimes\cdots\otimes K_{\ell,m},
 \label{eq:sep}
\end{equation}
where $K_{\ell,a}$ acts jointly on all registers held by party $a$.
It is completely PPT preserving, abbreviated PPT, if
$\Gamma_S\circ\cE\circ\Gamma_S$ is CP for every bipartition $S|\bar S$ of
the parties, where $\Gamma_S$ transposes every input and output
register held in $S$. An instrument is PPT if each of its outcomes is.
The inclusions $\mathrm{LOCC}\subseteq\mathrm{SEP}\subseteq\mathrm{PPT}$
allow a SEP impossibility theorem to exclude LOCC.

Sections~\ref{sec:bell}--\ref{sec:catalytic} treat one output, first for
a maximally entangled pair and then for arbitrary entangled targets,
without and with a catalyst. Section~\ref{sec:multiple} treats several
outputs, and Sec.~\ref{sec:ppt} turns to PPT protocols, which behave
differently.

\section{One output for a maximally entangled pair}
\label{sec:bell}

We first treat the canonical bipartite case that motivates the universality problem. Two parties,
Alice and Bob, share $n$ pairs of $d$-level systems, input $i$ occupying
the pair $A_iB_i$, and the target is $\ket{\Phi_d}=\frac1{\sqrt d}\sum_{j=0}^{d-1}\ket{j,j}$
with $P=\proj{\Phi_d}$. We write $\overline{A_iB_i}$ for all pairs other
than $A_iB_i$, and $\overline{A_i}$ and $\overline{B_i}$ for Alice's and
Bob's shares of them. The isotropic states $\omega_x=xP+(1-x)\frac{I-P}{d^2-1}$
are full rank for $0<x<1$ and separable exactly when
$x\le1/d$~\cite{horodecki1999reduction}. For fidelities
$\fvec=(F_1,\ldots,F_n)$ we write $\Omega_{\fvec}=\bigotimes_i\omega_{F_i}$.
Bilateral twirling, an average over $U\otimes\overline U$, maps every
pair to the isotropic state of the same fidelity by LOCC, so isotropic
tuples are natural test inputs. Our main tool describes how a single
product Kraus operator acts on the subspace $\cH_i=\ket{\Phi_d}^{A_iB_i}\otimes\cH^{\overline{A_iB_i}}$
of input vectors whose $i$th factor is $\ket{\Phi_d}$. An operator annihilates $\cH_i$
if it maps every vector of $\cH_i$ to zero.

\begin{theorem}[Two-qudit SEP purification]
\label{thm:bell}
Let $d,n\ge2$. For every threshold $0\le\tau<1$, no SEP branch, and hence
no LOCC branch, purifies $n$ noisy versions of $\Phi_d$ universally. If the
best input is known, every universal SEP branch is trivial.
\end{theorem}

We prove both statements in a stronger form. When the best input is
unknown, every nonzero SEP success branch $\cE$ has an isotropic
non-universality witness $\Omega_{\fvec}$ with $\max\{\tau,1/d\}<F_i<1$,
$1\le i\le n$.
This extends the two-qubit impossibility and the high-threshold obstruction for bilocal
Clifford protocols~\cite{zang2025no} to arbitrary SEP branches, local
dimensions, and thresholds. When the best input is known, every SEP branch
that is universal on the ordered isotropic promise satisfies
$F_{\cE}(\rho)=F_1$ on every independent input
$\rho=\rho_1\otimes\cdots\otimes\rho_n$ on which it succeeds. Knowledge of
the order therefore helps only in the trivial way: a universal SEP branch
can only pass the best input through local unitaries that fix the target,
with weights set by the other inputs.

To prove this result, we will make use of the following technical lemma,
the proof of which is given in Appendix~\ref{app:lemma2} of the
Supplemental Material.

\begin{lemma}\label{lem:kraus-op}
Consider a nonzero product operator $K=M\otimes N$ from the $n$ input
pairs to one output pair, where $M$ acts on Alice's inputs
$A_1\cdots A_n$ and $N$ on Bob's inputs $B_1\cdots B_n$. Fix an input $i$,
and list it first in tensor products.
\begin{enumerate}
\item[(i)] If $K$ does not annihilate $\cH_i$, and
$K(\ket{\Phi_d}^{A_iB_i}\otimes\ket{\xi}^{\overline{A_iB_i}})\propto
\ket{\Phi_d}$ for all $\ket\xi$, then there are $d\times d$ matrices
$M_\alpha$ and $N_\beta$ with $M_\alpha N_\beta^{\mathsf T}=\gamma I$
for a complex $\gamma\ne0$, and linear functionals $\bra f$ on
$\overline{A_i}$ and $\bra g$ on $\overline{B_i}$, such that
\begin{align}
 &K\bigl(\ket\varphi^{A_iB_i}\otimes\ket\xi^{\overline{A_iB_i}}\bigr)\nonumber\\
 &=\bigl(\bra f\otimes\bra g\bigr)\ket\xi\;
  (M_\alpha\otimes N_\beta)\ket\varphi
 \label{eq:lemma2-factor}
\end{align}
for all $\ket\varphi$ and $\ket\xi$. For every state $Y$ of the other
pairs on which this term succeeds, the fidelity of
$K(\omega_{F_i}\otimes Y)K^\dagger/\tr[K(\omega_{F_i}\otimes Y)K^\dagger]$
is at most $F_i$. For $0<F_i<1$, equality holds if and only if
$M_\alpha\otimes N_\beta=\gamma\, U\otimes\overline U$ for a unitary $U$.
\item[(ii)] If $K$ annihilates $\cH_i$ and $Y>0$ is a full-rank state of
the other pairs, then for $0\le x\le1$
\begin{equation}
 K(\omega_x\otimes Y)K^\dagger=\frac{1-x}{d^2-1}K(I\otimes Y)K^\dagger .
 \label{eq:lemma2-annihilate}
\end{equation}
Its conditional fidelity is therefore independent of $x$, and it is
strictly less than one for $0<x<1$.
\item[(iii)] If $K$ annihilates every $\cH_j$, $1\le j\le n$, then the
fidelity of $K\Omega_{\fvec} K^\dagger/\tr(K\Omega_{\fvec} K^\dagger)$ is at
most $1/d$.
\end{enumerate}
\end{lemma}

In part~(i) the filter $M_\alpha\otimes N_\beta$ multiplies
$\ket{\Phi_d}$ by $\gamma$, and the other inputs enter only through the
scalar weight $\bra{u}Y\ket{u}$ with $\bra u=\bra f\otimes\bra g$. Part~(ii)
needs the full-rank companions because another input could be perfect.

Universality supplies the hypothesis of part~(i). Let $Y>0$ be a
full-rank state of the pairs other than $A_iB_i$, and suppose that
$F_{\cE}(\omega_x\otimes Y)\ge x$ for all $x<1$ sufficiently close to one.
The unnormalized error $\tr[Q\cE(\omega_x\otimes Y)]$, with $Q=I-P$, is
affine in $x$. The universality inequality and trace nonincrease give
\begin{equation}
 0\le\tr[Q\cE(\omega_x\otimes Y)]
 \le(1-x)\,p_{\cE}(\omega_x\otimes Y)\le1-x .
 \label{eq:error-limit-main}
\end{equation}
Letting $x\to1^-$ yields $\tr[Q\cE(P\otimes Y)]=0$. In terms of the
Kraus operators this reads
$\sum_\ell\|QK_\ell(P\otimes Y^{1/2})\|_2^2=0$, where
$\|L\|_2^2=\tr(L^\dagger L)$. Since $Y$ is full-rank $Y^{1/2}$ is
invertible, and every Kraus operator obeys
\begin{equation}
 K_\ell\bigl(\ket{\Phi_d}^{A_iB_i}\otimes\ket\xi\bigr)\propto
 \ket{\Phi_d}\quad\text{for every }\ket\xi .
 \label{eq:perfect-constraint}
\end{equation}
This perfect-input constraint uses only imperfect inputs and requires no
success at $x=1$.

\begin{proof}[Proof of Thm.~\ref{thm:bell}, unknown best input]
Consider an arbitrary nonzero separable operation
$\cE(\rho)=\sum_\ell K_\ell\rho K_\ell^\dagger$ where
$K_\ell=M_\ell\otimes N_\ell$, and fix $\max\{\tau,1/d\}<r<u<1$. If the
universality inequality fails on a tuple with one input at fidelity $x\in(r,1)$ and all
others at $r$, that tuple is the required non-universality witness. Otherwise
Eq.~\eqref{eq:perfect-constraint} holds for every input $i$, with
$Y=\omega_r^{\otimes(n-1)}$. Each Kraus operator $K_\ell$ either
annihilates all $\cH_i$ or there exists some $i$ such that $K_\ell$ does
not annihilate $\cH_i$. In the first case, Lemma~\ref{lem:kraus-op}(iii)
bounds the fidelity of its normalized output by $1/d$. In the latter
case, Eq.~\eqref{eq:perfect-constraint} is the hypothesis of
Lemma~\ref{lem:kraus-op}(i), and the fidelity is at most $F_i$. On a
full-rank isotropic product every nonzero Kraus operator has positive
weight $w_\ell=\tr(K_\ell\Omega_{\fvec} K_\ell^\dagger)$. Writing
$f_\ell=\tr(PK_\ell\Omega_{\fvec} K_\ell^\dagger)/w_\ell$ for its
fidelity, we therefore have
\begin{align}
 F_{\cE}(\Omega_{\fvec})
 &=\frac{\tr[P\cE(\Omega_{\fvec})]}{\tr[\cE(\Omega_{\fvec})]}
  =\frac{\sum_\ell\tr(PK_\ell\Omega_{\fvec} K_\ell^\dagger)}
        {\sum_\ell w_\ell}\nonumber\\
 &=\frac{\sum_\ell f_\ell\,w_\ell}{\sum_\ell w_\ell}
  \le\frac{\sum_\ell \max_iF_i\cdot w_\ell}{\sum_\ell w_\ell}
  =\max_iF_i .
 \label{eq:unordered-chain}
\end{align}
The bound holds term by term, so it is strict as soon as one term of
positive weight lies strictly below the maximum. To exhibit such a
term, choose a nonzero $K_\ell$. If it does not annihilate some $\cH_i$,
let $j$ be any input other than $i$; otherwise let $j$ be any input. On
the tuple with $F_j=u$ and all other fidelities equal to $r$, input $j$
is strictly best. The fidelity of $K_\ell$ is at most
$\max\{r,1/d\}=r<u$, while every other term has fidelity at most $u$.
Hence $F_{\cE}(\Omega_{\fvec})<u=\max_iF_i$, and this tuple is the non-universality witness.
\end{proof}

\begin{proof}[Proof of Thm.~\ref{thm:bell}, known best input]
Retaining the best input~1 is LOCC and gives trivial universality $F_1=\max_iF_i$. For
the converse, consider an arbitrary separable operation
$\cE(\rho)=\sum_\ell K_\ell\rho K_\ell^\dagger$ with
$K_\ell=M_\ell\otimes N_\ell$, now universal on the ordered isotropic
promise. Fix
$\tau<r_n\le\cdots\le r_2<1$, let
$Y=\omega_{r_2}\otimes\cdots\otimes\omega_{r_n}$, and test the first input
at $\omega_x$ with $r_2<x<1$. Input~1 is then best, so
Eq.~\eqref{eq:perfect-constraint} holds for $i=1$. We split the Kraus
operators into the set $\cA$ of those annihilating $\cH_1$ and the set
$\cN$ of the others. With $w_\ell$ and $f_\ell$ defined on
$\omega_x\otimes Y$ as before, the conditional fidelity is
\begin{equation}
 F_{\cE}(\omega_x\otimes Y)
 =\frac{\sum_{\ell\in\cA}f_\ell w_\ell+\sum_{\ell\in\cN}f_\ell w_\ell}
        {\sum_\ell w_\ell}.
 \label{eq:ordered-split}
\end{equation}
By Lemma~\ref{lem:kraus-op}(ii) the pooled annihilating output is
$(1-x)Z/(d^2-1)$ with
$Z=\sum_{\ell\in\cA}K_\ell(I\otimes Y)K_\ell^\dagger$. Its fidelity
$f_{\cA}=\tr(PZ)/\tr Z$, defined when $Z\ne0$, is a weighted average of
fidelities below one, hence strictly less than one, and it is the same
for every $x$, because $Y$ is held fixed. Pooling is
necessary here: the fidelities of the terms in $\cN$ change with $x$, so
a maximum over all Kraus fidelities need not stay below the value of $x$
to which it is compared. By Lemma~\ref{lem:kraus-op}(i), every term in
$\cN$ has fidelity at most $x$. With
$w_{\cA}=\sum_{\ell\in\cA}w_\ell$ and $w_{\cN}=\sum_{\ell\in\cN}w_\ell$, we
obtain
\begin{equation}
 F_{\cE}(\omega_x\otimes Y)\le
 \frac{f_{\cA} w_{\cA}+x\,w_{\cN}}{w_{\cA}+w_{\cN}}.
 \label{eq:ordered-bound}
\end{equation}
If $Z\ne0$, choose $\max\{f_{\cA},r_2\}<x<1$. Then $w_{\cA}>0$, and
Eq.~\eqref{eq:ordered-bound} gives $F_{\cE}(\omega_x\otimes Y)<x=F_1$, in
contradiction to universality. Hence $Z=0$, and since $Y$ is full rank,
$\cA$ contains no nonzero operator. Every nonzero $K_\ell$ therefore
factors as in Eq.~\eqref{eq:lemma2-factor}, with filter
$L_\ell=M_{\ell,\alpha}\otimes N_{\ell,\beta}$ and spectator bra
$\bra{u_\ell}$. At any such $x$ each term has positive weight and
fidelity at most $x$, while their weighted average is at least $x$.
Each term thus attains equality, and the equality condition of
Lemma~\ref{lem:kraus-op}(i) gives
$L_\ell=\gamma_\ell\,U_\ell\otimes\overline U_\ell$ with $U_\ell$
unitary. These are identities of operators, so for every independent
input, with $Y'=\rho_2\otimes\cdots\otimes\rho_n$,
\begin{align}
 \cE(\rho_1\otimes Y')&=\sum_\ell|\gamma_\ell|^2\bra{u_\ell}Y'\ket{u_\ell}\nonumber\\
 &\quad\times(U_\ell\otimes\overline U_\ell)\rho_1
 (U_\ell\otimes\overline U_\ell)^\dagger .
 \label{eq:rigid-action-main}
\end{align}
Each $U_\ell\otimes\overline U_\ell$ fixes $\ket{\Phi_d}$, so each term
has fidelity $\tr(P\rho_1)=F_1$. Hence $F_{\cE}(\rho)=F_1$ whenever the
success probability $\sum_\ell|\gamma_\ell|^2\bra{u_\ell}Y'\ket{u_\ell}$
is positive. This establishes Thm.~\ref{thm:bell} for a known best input.
\end{proof}

Independence enters only through Eq.~\eqref{eq:rigid-action-main}. For
an input correlated across the pairs, contracting the spectators would
leave a different state of the first pair in each term. Both proofs use
only imperfect test inputs, so Theorem~\ref{thm:bell} also holds when
perfect inputs are excluded and for thresholds arbitrarily close to one.
In contrast, PPT operations admit a universal branch for every
$F_i\ge1/d$ (Sec.~\ref{sec:ppt}).

\section{One output for an arbitrary multipartite entangled pure target}
\label{sec:multipartite}

We now allow $m\ge2$ parties and an arbitrary pure target $\psi$
that is entangled across at least one bipartition of them. We write
$\psi_a=\Tr_{\bar a}P$ for its one-party marginals and take their ranks
on the physical spaces $\cH_a$. The isotropic states become the
globally depolarized states $\omega_x=xP+(1-x)\frac{I-P}{D-1}$
and $\Omega_{\fvec}$ again denotes their products. The three parts of
Lemma~\ref{lem:kraus-op} survive under different conditions on the
target (Appendix~\ref{app:mp-lemma}). Part~(ii) holds
for every entangled target with $d^2-1$ replaced by $D-1$. Suppose a
product Kraus operator $K$ does not annihilate the input vectors
whose $i$th factor is $\ket\psi$ and maps all of them into the target ray. If
every $\psi_a$ has full rank, then $K=T\otimes\bra u$. Here
$T=\bigotimes_aT_a$ is a product filter on input~$i$ with
$T\ket\psi=c\ket\psi$, $c\ne0$, and $\bra u=\bigotimes_a\bra{u_a}$, where
$\bra{u_a}$ acts on party $a$'s registers of the other inputs. The fidelity bound of part~(i),
however, is guaranteed only when every $\psi_a$ is maximally mixed. Which
of these
properties a promise can exploit decides the results below.

\emph{Unknown best input.}---When the position of the best input is
unknown, any input may be the best, so universality constrains the branch
at every input. For a maximally entangled pair this excludes every SEP
branch (Theorem~\ref{thm:bell}). The following theorem extends the
exclusion to every entangled pure target.

\begin{theorem}[Unknown best input]
\label{thm:mp-unordered}
Let $\psi$ be entangled and $n\ge2$. For every threshold $0\le\tau<1$, no
SEP branch, and hence no LOCC branch, purifies $n$ noisy versions of $\psi$
universally when the best input is unknown, even if every input is
imperfect and every error has full support.
\end{theorem}

Precisely, no SEP branch is universal on the inputs
$\rho_i=F_iP+(1-F_i)\sigma_i$ with $\tau<F_i<1$ and arbitrary error states
$\sigma_i$ of full support on $Q\cH$. The reason is that a separable branch
must commit to one input. If it never loses fidelity when input~1 is best,
then, after restriction to the local supports, each of its Kraus operators
acts on input~1 as an invertible filter, and the other inputs enter only as
weights. For a fixed noisy input~1 the output fidelity then stays bounded
away from one, and a sufficiently good other input gives a non-universality
witness (Appendix~\ref{app:mp-one}).

The generality of the noise matters. If all errors are depolarized, the
existence of a universal SEP branch depends on the target
(Proposition~\ref{prop:unordered-criterion}). None exists when every
$\psi_a$ is maximally mixed (Corollary~\ref{cor:mp-isotropic}), but one
does for two inputs and the target $\ket{W_m}$ with $m\ge5$
(Proposition~\ref{prop:wstate}(i)). It projects a randomly chosen input onto
$\ket{0^m}$, which is orthogonal to the target, and keeps the other input
after a local filter. Success thus reveals that the projected input was
faulty. This has a price: the protocol never succeeds when both inputs are
perfect. Our definition of universality allows this, but it cannot be
avoided: with unknown best input, every universal SEP branch on depolarized
inputs has zero success whenever two inputs are perfect
(Proposition~\ref{prop:two-perfect}).

\emph{Known best input.}---With input~1 known to be best, retaining it is
trivially universal, and the question is whether a fixed SEP branch can do
strictly better somewhere.

\begin{theorem}[Known best input]
\label{thm:mp-ordered}
Let $\psi$ be entangled and $n\ge2$, and let the best input be known. For
every threshold $0\le\tau<1$, every universal SEP branch is trivial if and
only if every marginal $\psi_a$ has full rank on $\cH_a$.
\end{theorem}

If some $\psi_a$ is rank deficient, a nontrivial branch exists already in
LOCC. Each party tests the support of $\psi_a$ on its share of input~1, and
the parties keep input~1 when every test passes. The tests
$\Pi=\bigotimes_a\Pi_a$ satisfy $\Pi\ket\psi=\ket\psi$, so the output
fidelity $F_1/\Tr(\Pi\rho_1)$ exceeds $F_1$ for every positive-definite
$\rho_1$. This gain only removes errors outside the local supports, as for
a Bell pair embedded in two qutrits. If instead every $\psi_a$ has full
rank, no such unused space is available. Universality on positive-definite
inputs then forces every Kraus operator to act on input~1 as a product
unitary that fixes $\psi$, with weights set by the other inputs, and
$F_{\cE}(\rho)=F_1$ follows on every independent input on which $\cE$
succeeds.

As before, the generality of the noise matters, and restricting it can make
nontrivial branches possible for further targets. If the errors have full
support but commute with $P$, the only further targets are entangled
two-qubit states that are not maximally entangled. If all errors are
depolarized, a nontrivial branch exists exactly when some local filter that
fixes the target up to a factor improves every depolarized state with
$0<F<1$, as for $\ket{W_3}$, but never when every $\psi_a$ is maximally
mixed. Theorem~\ref{thm:mp-ordered-full} and Table~\ref{tab:classification}
in Appendix~\ref{app:mp-known} give the exact conditions and the LOCC
branches.

\section{Exact catalytic assistance}
\label{sec:catalytic}

An entangled catalyst could, in principle, supply what a separable branch
cannot create. Let the catalyst be a finite-dimensional system $C$ shared by the parties,
where party $a$ holds the part $C_a$, so that
$\cH_C=\bigotimes_{a=1}^m\cH_{C_a}$. It is prepared in a fixed state $\eta$ independent of the inputs, 
which is possibly mixed and entangled. Party $a$ acts
jointly on $C_a$ and on its share of the inputs. The success branch is now a SEP map $\Lambda_s$ on the inputs and the
catalyst, with effective map $\cE_\eta(X)=\Tr_C\Lambda_s(X\otimes\eta)$. The catalyst is
\emph{exactly preserved on success} if
\begin{equation}
 \Lambda_s(X\otimes\eta)=\cE_\eta(X)\otimes\eta
 \label{eq:exact-return}
\end{equation}
for every promised input $X$. Nothing is required on failure. Both sides
of Eq.~\eqref{eq:exact-return} are linear in $X$, so the
identity holds for all linear combinations of promised inputs, which need
not be promised inputs themselves. For all promises above, these
combinations include the maximally mixed input $\nu=I/D^n$
(Lemma~\ref{lem:cat-span}), on which the next lemma relies.

\begin{lemma}[Removing an exactly preserved catalyst]
\label{lem:removal}
Suppose that $\cE_\eta\ne0$, that the finite catalyst $\eta$ is exactly
preserved on success, and that $\nu$ is a linear combination of promised
inputs. Then there are an LOCC success branch $\cG$ without a catalyst and a
constant $p>0$ such that $\cE_\eta(X)=p\,\cG(X)$ for every linear
combination $X$ of promised inputs.
\end{lemma}

On every promised input the two branches thus produce the same output
state, with success probabilities that differ only by the factor $p$. The
idea of the proof (Appendix~\ref{app:removal-proof}) is that an exactly
preserved catalyst can be reused. If no branch without a catalyst
reproduced $\cE_\eta$ on the promised inputs up to a factor, the catalytic
branch would outperform all of them in some test of its outputs, and this
advantage would multiply with every reuse. A finite catalyst, however, can
outperform separable catalysts, which the parties can prepare themselves,
only by a bounded factor. Because $\nu$ is a linear combination of promised
inputs, the test inputs, too, can be chosen separable. Lemma~\ref{lem:removal}
implies the following result.

\begin{theorem}[Classifications with an exact catalyst]
\label{thm:catalyst}
A finite catalyst that is exactly preserved on success cannot enable any
universal purification that is impossible without it:
Theorems~\ref{thm:bell}, \ref{thm:mp-unordered}, \ref{thm:mp-ordered} and \ref{thm:mp-ordered-full}
hold unchanged on their promised inputs.
\end{theorem}

Appendix~\ref{app:transfer-proof} states which other results carry over and
what holds beyond the promised inputs.

Exact preservation cannot be weakened to marginal preservation on success when
failure is unrestricted: for one output, a mixed catalyst then allows an
LOCC branch that strictly improves every tuple of imperfect inputs, even
when the best input is unknown (Appendices~\ref{app:cat-counterexample}
and~\ref{app:cat-unordered}), whereas other
preservation conditions again give SEP effective maps under the hypotheses of
Appendix~\ref{app:cat-other}.

\section{Several outputs for every entangled pure target}
\label{sec:multiple}

A branch with $k\ge2$ outputs produces a joint state $\sigma_{\rm out}$
on $\cH^{\otimes k}$, whose $k$ outputs need not be independent. We compare
the joint state actually produced with $k$ ideal copies of $\psi$, through
\begin{equation}
 \Feff=\bigl[\Tr(P^{\otimes k}\sigma_{\rm out})\bigr]^{1/k},
 \label{eq:Feff}
\end{equation}
and call $\Fjoint=\Tr(P^{\otimes k}\sigma_{\rm out})$ the joint fidelity.
The universality requirement $\Feff\ge\max_iF_i$ is equivalent to
$\Fjoint\ge(\max_iF_i)^k$, the joint fidelity of $k$ independent copies
of the best input. 

\begin{theorem}[Several outputs]
\label{thm:multiple}
Let $\psi$ be entangled and $n,k\ge2$. For every threshold $0\le\tau<1$, no
SEP branch, and hence no LOCC branch, purifies $n$ noisy versions of $\psi$
universally into $k$ outputs, even if every input is imperfect and
depolarized, the entire order is known, and a finite catalyst is exactly
preserved on success.
\end{theorem}

\begin{proof}
A SEP branch can neither turn one perfect input into $k\ge2$ perfect copies of $\psi$
nor create them from unentangled inputs. We show that a universal SEP branch
$\cE$ would have to do one or the other.

Fix the fidelities $\tau<F_n\le\cdots\le F_2<1$ of all other inputs, let
$Y=\omega_{F_2}\otimes\cdots\otimes\omega_{F_n}$, and let the best input be
$\omega_x$ with $F_2<x<1$. This input has full rank, so $\cE$ succeeds on it,
with joint fidelity at least $x^k$. As in Eq.~\eqref{eq:error-limit-main},
the unnormalized error $\Tr[(I-P^{\otimes k})\cE(\omega_x\otimes Y)]$ is
affine in $x$ and at most $1-x^k$, so it vanishes at $x=1$. Hence
$\cE(P\otimes Y)=a\,P^{\otimes k}$ with $a\ge0$.

If $a>0$, then $\cE(P\otimes I)$ is also a nonzero multiple of
$P^{\otimes k}$, because the full-rank $Y$ lies between two positive
multiples of $I$. Choose a bipartition of the parties across which $\psi$ has
Schmidt rank $r>1$. The operator $P\otimes I$ is a sum of projectors onto
vectors $\ket\psi\otimes\ket\xi$ with product vectors $\ket\xi$, which have
Schmidt rank $r$. Product Kraus operators cannot increase the Schmidt rank,
so they map none of these vectors to a nonzero multiple of
$\ket\psi^{\otimes k}$, which has Schmidt rank $r^k>r$. This is a
contradiction.

If $a=0$, only the error part of $\omega_x$ contributes,
\begin{equation}
 \cE(\omega_x\otimes Y)=\frac{1-x}{D-1}\,\cE(I\otimes Y),
\end{equation}
so the output state is the same for every $x$. Its joint fidelity is at least
$x^k$ for every $F_2<x<1$ and therefore equals one, so $\cE(I\otimes Y)$ is a
nonzero multiple of $P^{\otimes k}$. As before, so is $\cE(I\otimes I)$. But
$I\otimes I$ is a sum of projectors onto product vectors, which product Kraus
operators map to product vectors, whereas $\ket\psi^{\otimes k}$ is
entangled. This is again a contradiction.

Finally, $\nu$ is a linear combination of imperfect depolarized inputs, so
by Lemma~\ref{lem:removal} a universal branch with a catalyst exactly
preserved on success would yield a universal branch without one.
\end{proof}

For $k=1$ the two Schmidt ranks coincide, consistent with retaining the
best input. Retaining the best $k$ inputs does not meet the universality requirement in
general, since their joint fidelity $\prod_{i\le k}F_i$ can be smaller
than $F_1^k$.

Appendix~\ref{app:multiple} extends Theorem~\ref{thm:multiple} to catalysts
of which only the marginal is preserved on success, with output--catalyst
correlations and unrestricted failure. Several outputs thus close the
loophole left open for one output by the counterexamples of
Sec.~\ref{sec:catalytic}.

\section{Universal PPT protocols}
\label{sec:ppt}
\label{sec:ppt-general}

PPT operations escape the SEP obstructions above once the threshold is
high enough.

\begin{theorem}[A PPT instrument for every pure target]
\label{thm:ppt}
Let $\psi$ be entangled, $n\ge2$, and $k\ge1$. For some threshold
$\tau_{n,k}<1$, a PPT protocol purifies $n$ noisy versions of $\psi$
universally into $k$ outputs, with $\Feff>\max_iF_i$ whenever all inputs are
imperfect. It needs neither the order nor a catalyst.
\end{theorem}

The success branch of this protocol is a positive multiple of
\begin{align}
 \cE(X)&=\Tr(P^{\otimes n}X)\,P^{\otimes k}\nonumber\\
 &\quad+\lambda_{n,k}\Tr(Q^{\otimes n}X)\,\frac{I-P^{\otimes k}}{D^k-1}.
 \label{eq:ppt-map}
\end{align}
It acts directly on the supplied states, without a preliminary
twirl, and it never identifies the best input. It asks only whether all
inputs are on target, through the effect $P^{\otimes n}$, or all are
off target, through $Q^{\otimes n}$, and it discards mixed patterns. On
independent inputs both effects factorize with $\Tr(P^{\otimes n}X)=\prod_iF_i$ and $\Tr(Q^{\otimes n}X)=\prod_i(1-F_i)$, so the joint fidelity is
\begin{equation}
 \Fjoint=\frac{\prod_iF_i}{\prod_iF_i+\lambda_{n,k}\prod_i(1-F_i)} .
 \label{eq:ppt-fidelity}
\end{equation}
The branch succeeds with positive probability on every promised input, and
it outputs $P^{\otimes k}$ when some input is perfect.

Without the second term the output would always be perfect, but the branch
would not be PPT. Any sufficiently large coefficient of the second term makes
it PPT. Since a larger coefficient lowers the fidelity, we take the smallest
such value for $\lambda_{n,k}$, which is given by Eq.~\eqref{eq:lambda} in
Appendix~\ref{app:ppt}.

The universality requirement
$\Fjoint\ge x^k$ with $x=\max_iF_i<1$ is equivalent to
\begin{equation}
 \lambda_{n,k}\prod_i\frac{1-F_i}{F_i}\le x^{-k}-1 .
 \label{eq:ppt-odds}
\end{equation}
Factoring out the best input and using
$(x^{-k}-1)x/(1-x)=\sum_{h=0}^{k-1}x^{-h}\ge k$ gives the sufficient
threshold
\begin{equation}
 \tau_{n,k}=\frac{(\lambda_{n,k}/k)^{1/(n-1)}}
                 {1+(\lambda_{n,k}/k)^{1/(n-1)}} .
 \label{eq:tau}
\end{equation}
For $\Phi_d$ and one output it equals $1/d$. For a three-qubit GHZ target
and $n=2$ it equals $7/10$ for one output and $63/73$ for two.
Appendix~\ref{app:ppt} verifies the
success branch, constructs a failure outcome that is PPT across every
bipartition, and shows that $\tau_{n,k}$ is the exact threshold of this
particular instrument.

For the maximally entangled pair the protocol is optimal: at given input
fidelities $F_i\ge1/d$, no PPT protocol without a catalyst can guarantee a
higher joint fidelity (Theorem~\ref{thm:bell-ppt} in
Appendix~\ref{app:optimum}). We do not address optimality for other targets
or against PPT protocols with a catalyst.

\section{Conclusion}
In this work, we examine universality of $n$-to-$k$ EPPs for all pure entangled multi-qudit target states. We cover multiple naturally motivated operational setups, including knowing that all input states have fidelity above a certain threshold, further knowing which input has the highest fidelity, and having generally mixed catalyst that should be exactly preserved. Our results show that universality of EPPs is generally impossible to achieve with separable protocols, and thus LOCC. The impossibility results demonstrate fundamental limit on entanglement purification as a form of entanglement manipulation, while the possibility of PPT universal EPPs provide another instance of strong operational gap between PPT and SEP operations. Beyond entanglement theory alone, the LOCC no-go theorems have practical implications on the implementation of fault-tolerant quantum architecture with non-identical noisy entangled state sources and decohering quantum memories: when entangled states are generated at different times, which can be the result of probabilistic state generation processes, entangled states decohere over time when waiting for all input states to be established and become non-identical when performing the EPP. On the other hand, the positive results demonstrate the important role played by the structures in the target state and errors. Such universal protocols may serve as useful tools for error management of the entangled states when the operational condition permits. It remains very interesting to identify additional instances of universal EPPs for different target states, under errors of different structures, given different amount of available information and resources. When the operational scenarios fundamentally permit no universal EPPs, acquiring additional information about the noisy resource states and more clever strategies of performing EPPs become especially important to explore.

\noindent\textit{Note added:} During the final phase of manuscript preparation, we became aware of independent concurrent Refs.~\cite{liu2026nouniversal} and~\cite{liu2026nogo}, which contain similar results to ours but without consideration of all possible entangled multi-qudit target states, multi-output EPPs, mixed catalyst, or PPT possibility of universal EPPs.

\section*{Acknowledgments}
We acknowledge support from the NSF Quantum Leap Challenge Institute for Hybrid Quantum Architectures and Networks (NSF Award 2016136). Part of this work was supported by the U.S. Department of Energy Office of Science National Quantum Information Science Research Centers. T.Z. would like to acknowledge the support from the Marshall and Arlene Bennett Family Research Program. Part of this research was performed while X.C. and A.Z. were visiting the Institute for Mathematical and Statistical Innovation (IMSI) in 2024, which is supported by the National Science Foundation (Grant No. DMS-1929348). OpenAI GPT-5.4 and GPT-5.5 were used to explore some of the proof techniques. Anthropic Claude Opus 5.5 and OpenAI GPT-6 Astra were used to develop some generalization results and refine the manuscript. The authors take full responsibility for the work.

\bibliography{refs}

\clearpage
\onecolumngrid
\appendix
\makeatletter
\@addtoreset{equation}{section}
\makeatother
\setcounter{theorem}{0}
\renewcommand{\thetheorem}{S\arabic{theorem}}
\providecommand{\theHtheorem}{}
\renewcommand{\theHtheorem}{supp.\arabic{theorem}}
\setcounter{equation}{0}
\renewcommand{\theequation}{\thesection\arabic{equation}}
\renewcommand{\theHequation}{supp.\thesection.\arabic{equation}}
\begin{center}
\textbf{SUPPLEMENTAL MATERIAL}
\end{center}
\PrintSupplementContents
\clearpage

\section{Conventions and basic facts}
\label{app:conventions}

\subsection{Targets, promises, and success branches}
\label{app:setting}

There are $m\ge2$ parties with single-input space
$\cH=\bigotimes_{a=1}^m\cH_a$, local dimensions $d_a$, and $D=\prod_ad_a$.
The target is a unit vector $\ket\psi$, with $P=\proj\psi$ and $Q=I-P$.
Its one-party marginals are $\psi_a=\Tr_{\bar a}P$, and full rank always
refers to the physical space $\cH_a$. The target is entangled if it is
not a product across at least one bipartition $A|\bar A$ of the
parties. For the maximally entangled pair of
Sec.~\ref{sec:bell}, $m=2$, $d_1=d_2=d$, $D=d^2$, and
$\ket\psi=\ket{\Phi_d}$.

Each of the $n$ independent inputs is promised to lie in one of three
families, each containing the perfect target $P$ as an endpoint. For
$0<F<1$ their imperfect members are
\begin{enumerate}
\item[(a)] all positive-definite states of fidelity $F$;
\item[(b)] the states $FP+(1-F)\sigma$ with $\sigma$ a density operator
of full support on $Q\cH$;
\item[(c)] the globally depolarized states $\omega_F=FP+(1-F)\omega_0$,
with $\omega_0=Q/(D-1)$.
\end{enumerate}
Family~(c) is contained in~(b), and~(b) in~(a). Family~(a) can also be
described as the mixtures $(1-t)P+t\zeta$ with $0<t<1$ and $\zeta$
positive definite. Indeed, for $\rho>0$, subtracting $\delta P$ with
$0<\delta<\lambda_{\min}(\rho)$ and dividing by $1-\delta$ gives such a
$\zeta$, and the fidelity of the mixture is $1-t+t\Tr(P\zeta)$. For the
two-qudit target, family~(c) is the isotropic state family. A tuple is promised if $\tau<F_i\le1$ for every
$i$, where $0\le\tau<1$, and the strictly noisy domain is $\tau<F_i<1$.
A known best input is labeled $1$. Ties are allowed, and a branch may be
chosen separately for each announced order; within one order it is
fixed. We write $P_i\otimes I_{\ne i}$ for the projector onto input vectors
whose $i$th factor is $\ket\psi$, and when one input is singled out we list it
first in tensor products.

\subsection{Positive outputs and the perfect-input constraint}
\label{app:positivity}

For positive operators $A$ and $B$, cyclicity of the trace gives
$\Tr(AB)=\|A^{1/2}B^{1/2}\|_2^2$, where $\|L\|_2^2=\Tr(L^\dagger L)$.
Hence $\Tr(AB)=0$ implies $\supp B\subseteq\ker A$. For a CP map with
Kraus operators $K_\ell$, a positive input $X$, and an orthogonal
projector $R$ on the output,
\begin{equation}
 \Tr[R\cE(X)]=\sum_\ell\|RK_\ell X^{1/2}\|_2^2 .
 \label{eq:kraus-support}
\end{equation}
If this sum vanishes, each $RK_\ell X^{1/2}$ vanishes, so every $K_\ell$
maps $\supp X$ into $\ker R$. Taking $R=I$ shows that a nonzero CP map
succeeds on every positive-definite input,
\begin{equation}
 \Tr\cE(X)\ge\lambda_{\min}(X)\sum_\ell\|K_\ell\|_2^2>0 .
 \label{eq:full-rank-success}
\end{equation}
This justifies every division by a success probability on a strictly
noisy, full-rank input, independently of what happens at a
rank-deficient endpoint.

\begin{lemma}[Perfect-input constraint]
\label{lem:perfect-constraint}
Let $\cE$ be a CP-TNI map with Kraus operators $K_\ell$ and $k\ge1$
outputs, and let $Y>0$ be a full-rank state of all inputs except
input $i$, which is listed first. Suppose that, along a sequence of
$x<1$ tending to one,
\begin{equation}
 \Tr\bigl[(I-P^{\otimes k})\cE(\omega_x\otimes Y)\bigr]
 \le(1-x^k)\Tr\cE(\omega_x\otimes Y).
 \label{eq:benchmark-unnormalized}
\end{equation}
Then $(I-P^{\otimes k})K_\ell(P\otimes I)=0$ for every $\ell$.
\end{lemma}

\begin{proof}
Inequality~\eqref{eq:benchmark-unnormalized} holds wherever the universality requirement
$\Fjoint\ge x^k$ holds with positive success, and trivially where the
success vanishes. Its left side is affine in $x$, and by trace
nonincrease its right side is at most $1-x^k$, which tends to zero.
Hence $\Tr[(I-P^{\otimes k})\cE(P\otimes Y)]=0$. Applying
Eq.~\eqref{eq:kraus-support} with $X=P\otimes Y$ gives
$(I-P^{\otimes k})K_\ell(P\otimes Y^{1/2})=0$, and right multiplication
by $I\otimes Y^{-1/2}$ proves the claim. No success at $x=1$ was assumed.
\end{proof}

For one output, the lemma states that $QK_\ell(P_i\otimes I_{\ne i})=0$,
which for the two-qudit target is Eq.~\eqref{eq:perfect-constraint}.
With a known best input we apply it to input~1; with unknown order we may
apply it to every input.

\subsection{Schmidt rank and Schmidt number}
\label{app:schmidt}

Fix a bipartition of the parties. In this subsection, product vectors and
product operators are products across it. The Schmidt rank $\SR(v)$ of a
nonzero vector $\ket v$ is the number of its nonzero Schmidt coefficients,
which is also the smallest number of product vectors that sum to $\ket v$. A
product operator maps every product vector to a product vector or to zero, so
a nonzero image of $\ket v$ has Schmidt rank at most
$\SR(v)$~\cite{terhal2000schmidt}.

The Schmidt number extends this notion to mixed states. For a nonzero
positive operator $\xi$, $\SN(\xi)$ is the smallest $s$ such that $\xi$ is a
positive combination of projectors onto vectors of Schmidt rank at most $s$.
Thus $\SN(\proj v)=\SR(v)$, and $\SN(\xi)=1$ exactly when $\xi$ is separable.
Positive scaling does not change the Schmidt number.

\begin{lemma}[Schmidt number and the adjoint test]
\label{lem:schmidt}
\begin{enumerate}
\item[(a)] A nonzero output of a SEP success branch has Schmidt number at
most that of its input.
\item[(b)] For a unit vector $\ket v$ and a state $\eta$,
$\SN(\proj v\otimes\eta)=\SR(v)\SN(\eta)$.
\item[(c)] Adjoining a separable state does not change the Schmidt
number.
\item[(d)] If a CP map $\mathcal L$ satisfies
$\mathcal L^\dagger(\proj v)=a\proj w$ with $a>0$ and
$\SR(w)>\SR(v)$, then $\mathcal L$ is not SEP.
\end{enumerate}
\end{lemma}

\begin{proof}
(a) Choose a decomposition of the input into vectors of Schmidt rank at
most $s$. The images of these vectors under all Kraus operators form a
decomposition of the output, and each nonzero image has Schmidt rank at
most $s$. No lower bound on the success probability is needed.

(b) Tensoring an optimal decomposition of $\eta$ with $\ket v$ gives the
upper bound, since pure-state Schmidt ranks multiply. Conversely, every
vector in a positive pure-state decomposition of $\proj v\otimes\eta$
lies in its support, $\ket v\otimes\supp\eta$, and therefore factors as
$\ket v\otimes\ket{w_j}$. Tracing out the first factor leaves a
decomposition of $\eta$ by the $\ket{w_j}$, at least one of which has
Schmidt rank at least $\SN(\eta)$. The corresponding vector has rank at
least $\SR(v)\SN(\eta)$. This argument does not assume multiplicativity
for two mixed states.

(c) Decomposing the separable state into product vectors gives the upper
bound. Its registers can be discarded by local partial traces, which are
SEP, so part~(a) gives the lower bound.

(d) If $\mathcal L$ had product Kraus operators $K_\ell$, then
$\mathcal L^\dagger(\proj v)=\sum_\ell K_\ell^\dagger\proj vK_\ell$.
For every $\ket{w'}\perp\ket w$ this gives
$\sum_\ell|\bra{w'}K_\ell^\dagger\ket v|^2=0$, so every nonzero
$K_\ell^\dagger\ket v$ is proportional to $\ket w$. The operators
$K_\ell^\dagger$ are products, so every nonzero $K_\ell^\dagger\ket v$
has Schmidt rank at most $\SR(v)<\SR(w)$. All of them therefore vanish,
which contradicts $a>0$.
\end{proof}

\subsection{Choi operators, SEP, PPT, and completion}
\label{app:choi}

The Choi operator of a map $\cE$ is
\begin{equation}
 J_{\cE}=\sum_{u,v}\ket u\bra v_{\rm ref}\otimes\cE(\ket u\bra v),
 \label{eq:choi-convention}
\end{equation}
where $\ket u$ and $\ket v$ run over an orthonormal product basis of the
input, and the reference holds a copy of the input. It determines the map:
every operator $X$ on the input satisfies
$\cE(X)=\Tr_{\rm ref}[(X^{\mathsf T}\otimes I)J_{\cE}]$, with the transpose
taken in the same basis~\cite{wilde2013quantum}. Each party's part of the
reference is grouped with its outputs. Four facts are used below.
\begin{enumerate}
\item[(i)] $\cE$ is CP if and only if $J_{\cE}\ge0$. It is then trace
nonincreasing if and only if $\Tr_{\rm out}J_{\cE}\le I$.
\item[(ii)] A CP map is SEP if and only if its Choi operator is fully
separable.
\item[(iii)] A CP map is PPT if and only if $J_{\cE}^{\Gamma_S}\ge0$ for
every $S$, with the transposition on the references and outputs of the
parties in $S$.
\item[(iv)] A PPT branch maps PPT inputs to PPT outputs.
\end{enumerate}
For (i) and (ii), a decomposition $J_{\cE}=\sum_\ell\proj{v_\ell}$ with
$\ket{v_\ell}=\sum_u\ket u\otimes K_\ell\ket u$ is the same as a Kraus
decomposition of $\cE$, where
$\Tr_{\rm out}J_{\cE}=(\sum_\ell K_\ell^\dagger K_\ell)^{\mathsf T}$, and
$\ket{v_\ell}$ is a product vector exactly when $K_\ell$ is a product
operator. For (iii), $J_{\cE}^{\Gamma_S}$ is the Choi operator of
$\Gamma_S\circ\cE\circ\Gamma_S$. Part~(iv) follows from
$[\cE(X)]^{\Gamma_S}=(\Gamma_S\circ\cE\circ\Gamma_S)(X^{\Gamma_S})$.

The inclusion $\mathrm{LOCC}\subseteq\mathrm{SEP}$ is strict for
instruments: some SEP measurements cannot be implemented by
LOCC~\cite{bennett1999quantum}. For a single success branch, however, it is
an equality up to scale~\cite{chitambar2014everything}. Given a SEP branch
$\cE(X)=\sum_\ell K_\ell XK_\ell^\dagger$ with any number of product Kraus
operators~\eqref{eq:sep}, shared randomness can select the term $\ell$ with
probability proportional to $\prod_a\|K_{\ell,a}\|_\infty^2$. Each party
then applies the contraction $K_{\ell,a}/\|K_{\ell,a}\|_\infty$ as one
outcome of a local measurement, and success is declared when every party
obtains that outcome, whichever $\ell$ was selected. The resulting LOCC
success branch is $\cE/Z$ with $Z=\sum_\ell\prod_a\|K_{\ell,a}\|_\infty^2$.
This rescaling changes the success probability and the failure branch, but
neither positive success nor conditional states. Universality constrains
only the latter, so SEP and LOCC have the same universal branches up to
scale.

A PPT protocol also needs a PPT failure branch, which a given PPT success
branch may not admit. The following lemma shows that it does after
rescaling. It is therefore enough to construct PPT success branches up to a
positive factor.

\begin{lemma}[Completion after rescaling]
\label{lem:completion}
Every nonzero PPT map becomes, after multiplication by a sufficiently small
positive constant, the success branch of a PPT protocol.
\end{lemma}

\begin{proof}
Let $J_0$ be the Choi operator of the map and $T_0=\Tr_{\rm out}J_0\ne0$.
Choose $\kappa>0$ with $\kappa\|T_0^{\Gamma_S}\|_\infty\le1$ for every $S$,
including $S=\emptyset$, and let
$J_{\rm fail}=(I-\kappa T_0)\otimes I_{\rm out}/\dim\cH_{\rm out}$. The
output partial traces of $\kappa J_0$ and $J_{\rm fail}$ sum to $I$, so the
two maps together preserve trace. The maximally mixed output is unchanged by
partial transposition, so
$J_{\rm fail}^{\Gamma_S}=(I-\kappa T_0^{\Gamma_S})\otimes
I_{\rm out}/\dim\cH_{\rm out}\ge0$ for every $S$. Hence the failure branch is
CP and PPT.
\end{proof}

\section{Proof of Lemma~\ref{lem:kraus-op}}
\label{app:lemma2}

We use the notation of Sec.~\ref{sec:bell}. In particular $K=M\otimes N$,
input $i$ is listed first, and $\vecop(X)=\sum_{k,l}X_{kl}\ket k\ket l$,
so that $\ket{\Phi_d}=\vecop(I)/\sqrt d$ and
$(A\otimes B)\vecop(X)=\vecop(AXB^{\mathsf T})$.

The three parts distinguish how $K$ acts on the subspace $\cH_i$ of input
vectors whose $i$th factor is $\ket{\Phi_d}$. In part~(i), $K$ does not
annihilate $\cH_i$ and maps it into the target ray. Evaluating $K$ on
$\ket{\Phi_d}^{A_iB_i}$ times product basis vectors $\ket\alpha\ket\beta$ of
the other pairs produces matrices $M_\alpha$ and $N_\beta$, and the
hypothesis forces every product $M_\alpha N_\beta^{\mathsf T}$ to be a
multiple of the identity. One nonzero multiple makes the matrices
invertible, after which every $M_\alpha$ and every $N_\beta$ is
proportional to a fixed one. Hence $K$ applies a single local filter $L$ to
pair~$i$, and the other pairs enter only through a scalar weight, which is
Eq.~\eqref{eq:lemma2-factor}. The filter multiplies $\ket{\Phi_d}$ by
$\gamma$ and moves no error into the target. The fidelity bound therefore
reduces to a lower bound on the error that $L$ transmits, which follows from
the Cauchy--Schwarz inequality, with equality exactly when $L$ is
proportional to $U\otimes\overline U$. In part~(ii), $K$ annihilates
$\cH_i$, so only the error part of $\omega_x$ contributes, and the output is
$1-x$ times a fixed operator. Its fidelity is therefore independent of $x$.
It is below one because, for a full-rank $Y$, the output is supported on the
whole range of $K$, which contains a product vector, whereas $\ket{\Phi_d}$
is entangled. In part~(iii), $K$ annihilates $\cH_j$ for every $j$, so only
the all-error term of $\Omega_{\fvec}$ survives. That term is separable, a
product operator keeps it separable, and separable states have fidelity at
most $1/d$.

\begin{proof}
(Proof of (i).) Consider a state of the form
$\ket{\Phi_d}^{A_iB_i}\otimes\ket{\alpha}^{\overline{A_i}}\otimes\ket\beta^{\overline{B_i}}$,
where $\ket\alpha$ and $\ket\beta$ run over product bases of
$\overline{A_i}$ and $\overline{B_i}$:
\begin{align}
 K\left(\ket{\Phi_d}^{A_iB_i}\otimes\ket{\alpha}^{\overline{A_i}}\otimes\ket\beta^{\overline{B_i}}\right)
 &= M\otimes N\left(\frac{1}{\sqrt{d}}\sum_{j=0}^{d-1}\ket{j}^{A_i}\ket{\alpha}^{\overline{A_i}}\otimes\ket{j}^{B_i}\ket{\beta}^{\overline{B_i}}\right)\nonumber\\
 &= \frac{1}{\sqrt{d}}\sum_{j=0}^{d-1}M_\alpha\ket{j}\otimes N_\beta\ket{j}\nonumber\\
 &= \frac{1}{\sqrt{d}}\sum_{j,k,l=0}^{d-1} (M_{\alpha})_{kj}\ket{k} \otimes (N_{\beta})_{lj}\ket{l}\nonumber\\
 &= \frac{1}{\sqrt{d}}\vecop\left(M_\alpha N_\beta^{\mathsf T}\right),
 \label{eq:lemma2-slices}
\end{align}
where $M_\alpha$ and $N_\beta$ are linear operators defined by
$M_\alpha\ket{j}=M(\ket{j}^{A_i}\otimes\ket{\alpha}^{\overline{A_i}})$ and
$N_\beta\ket{j}=N(\ket{j}^{B_i}\otimes\ket{\beta}^{\overline{B_i}})$.
The last equality follows from the definition of vectorization. By
hypothesis, this vector is proportional to
$\ket{\Phi_d}=\vecop(I)/\sqrt d$; therefore,
\begin{equation}
 M_\alpha N_\beta^{\mathsf T} = c_{\alpha\beta}I
 \label{eq:lemma2-scalar}
\end{equation}
for complex numbers $c_{\alpha\beta}$. The vectors in
Eq.~\eqref{eq:lemma2-slices} span $\cH_i$, and $K$ does not annihilate
$\cH_i$. By virtue of this fact, for some choice of $\ket{\alpha^*}$ and
$\ket{\beta^*}$ we have $c_{\alpha^*\beta^*}\ne0$. The coefficient may
be complex; only its being nonzero is used. The square matrices
$M_{\alpha^*}$ and $N_{\beta^*}$ are then invertible, and we can conclude
that $M_{\alpha^*}^{-1}=N_{\beta^*}^{\mathsf T}/c_{\alpha^*\beta^*}$.
Thus, $M_{\alpha^*}N_{\beta}^{\mathsf T}=c_{\alpha^*\beta}I$ implies that
$N_{\beta}=(c_{\alpha^*\beta}/c_{\alpha^*\beta^*})N_{\beta^*}$.
Similarly, $M_{\alpha}=(c_{\alpha\beta^*}/c_{\alpha^*\beta^*})M_{\alpha^*}$.
This means that every $M_\alpha$ is proportional to the fixed operator
$M_{\alpha^*}$, and every $N_\beta$ is proportional to the fixed operator
$N_{\beta^*}$, possibly with a vanishing constant. We define linear
functionals by $\braket{f}{\alpha}=c_{\alpha\beta^*}/c_{\alpha^*\beta^*}$
and $\braket{g}{\beta}=c_{\alpha^*\beta}/c_{\alpha^*\beta^*}$. Therefore,
for every $\ket\varphi$ on $A_iB_i$ and every
$\ket\xi=\sum_{\alpha,\beta}\xi_{\alpha\beta}\ket\alpha\ket\beta$ on the
other pairs,
\begin{align}
 K\left(\ket{\varphi}^{A_iB_i}\otimes\ket{\xi}^{\overline{A_iB_i}}\right)
 &= \sum_{\alpha,\beta}\xi_{\alpha\beta}\,(M_\alpha\otimes N_\beta)\ket{\varphi}\nonumber\\
 &= \sum_{\alpha,\beta}\xi_{\alpha\beta}\braket{f}{\alpha}\braket{g}{\beta}\,
    (M_{\alpha^*}\otimes N_{\beta^*})\ket{\varphi}\nonumber\\
 &= (\bra f\otimes\bra g)\ket\xi\;(M_{\alpha^*}\otimes N_{\beta^*})\ket{\varphi}.
 \label{eq:lemma2-factor-proof}
\end{align}
This establishes Eq.~\eqref{eq:lemma2-factor}, with the fixed slices
$M_{\alpha^*}\otimes N_{\beta^*}$ and $\gamma=c_{\alpha^*\beta^*}$.

To see the fidelity bound, let $L=M_{\alpha^*}\otimes N_{\beta^*}$, so
that $M_{\alpha^*}N_{\beta^*}^{\mathsf T}=\gamma I$ and
$L\ket{\Phi_d}=\gamma\ket{\Phi_d}$. For a state $Y$ of the other pairs,
Eq.~\eqref{eq:lemma2-factor-proof} gives
\begin{equation}
 K(\omega_{F_i}\otimes Y)K^\dagger=\bra uY\ket u\,L\omega_{F_i}L^\dagger,
 \label{eq:lemma2-spectator}
\end{equation}
with $\bra u=\bra f\otimes\bra g$. Since $L$ is invertible, the term
succeeds exactly when $\bra uY\ket u>0$, and this factor cancels from its
conditional state. Then,
\begin{align}
 L\omega_{F_i}L^\dagger
 &= F_iLPL^\dagger + (1-F_i)L\frac{I-P}{d^2-1}L^\dagger\nonumber\\
 &= |\gamma|^2 F_iP + (1-F_i)L\frac{I-P}{d^2-1}L^\dagger .
\end{align}
Now,
\begin{align}
 \tr\left[L(I-P)L^\dagger P\right]
 &= \tr\left[(I-P)L^\dagger PL\right]\nonumber\\
 &= \tr\left[(I-P)(N_{\beta^*}^{\mathsf T}M_{\alpha^*}\otimes I)^\dagger P(N_{\beta^*}^{\mathsf T}M_{\alpha^*}\otimes I)\right].
\end{align}
The second line uses
$\bra{\Phi_d}L=\bra{\Phi_d}(N_{\beta^*}^{\mathsf T}M_{\alpha^*}\otimes I)$,
which follows from
$L^\dagger\vecop(I)=\vecop(M_{\alpha^*}^\dagger\overline{N_{\beta^*}})$.
Since $N_{\beta^*}^{\mathsf T}$ and $M_{\alpha^*}$ are inverses of each
other up to the proportionality constant $\gamma$, namely
$N_{\beta^*}^{\mathsf T}M_{\alpha^*}=\gamma I$, the expression above
equals $|\gamma|^2\tr[(I-P)P]=0$. That is to say,
$L(I-P)L^\dagger$ remains orthogonal to $P$. To bound the fidelity of the
normalized output, therefore, we simply need to bound the trace
\begin{align}
 \tr\left[L(I-P)L^\dagger\right]
 &= \tr(LL^\dagger) - \tr(LPL^\dagger)\nonumber\\
 &= \|M_{\alpha^*}\otimes N_{\beta^*}\|_2^2 - \|L\ket{\Phi_d}\|^2\nonumber\\
 &= \|M_{\alpha^*}\|_2^2\|N_{\beta^*}\|_2^2-|\gamma|^2\nonumber\\
 &= \|M_{\alpha^*}\|_2^2\|\overline{N_{\beta^*}}\|_2^2-|\gamma|^2\nonumber\\
 &\geq |\tr(M_{\alpha^*}N_{\beta^*}^{\mathsf T})|^2 - |\gamma|^2\nonumber\\
 &= (d^2-1)|\gamma|^2,
 \label{eq:lemma2-cs}
\end{align}
where the inequality follows from the Cauchy--Schwarz inequality for the
Hilbert--Schmidt inner product $\tr(M_{\alpha^*}^\dagger\overline{N_{\beta^*}})$,
whose modulus is $|\tr(M_{\alpha^*}N_{\beta^*}^{\mathsf T})|$, and the
last line uses $\tr(M_{\alpha^*}N_{\beta^*}^{\mathsf T})=d\gamma$. So,
\begin{equation}
 F\left(\frac{K(\omega_{F_i}\otimes Y)K^\dagger}{\tr[K(\omega_{F_i}\otimes Y)K^\dagger]}\right)
 \leq \frac{|\gamma|^2F_i}{|\gamma|^2F_i+|\gamma|^2(1-F_i)} = F_i.
 \label{eq:lemma2-bound}
\end{equation}

For $0<F_i<1$, equality in Eq.~\eqref{eq:lemma2-bound} holds exactly when
the Cauchy--Schwarz inequality in Eq.~\eqref{eq:lemma2-cs} is saturated.
Both matrices are nonzero, so this means $N_{\beta^*}=z\overline{M_{\alpha^*}}$
for a nonzero complex number $z$. Combined with
$M_{\alpha^*}N_{\beta^*}^{\mathsf T}=\gamma I$, it gives
\begin{equation}
 z\,M_{\alpha^*}M_{\alpha^*}^\dagger=\gamma I .
\end{equation}
The matrix $M_{\alpha^*}M_{\alpha^*}^\dagger$ is positive definite, so
$\gamma/z>0$, and $U=(\gamma/z)^{-1/2}M_{\alpha^*}$ is unitary. Then
$N_{\beta^*}=z(\gamma/z)^{1/2}\,\overline U$ and $L=\gamma\,U\otimes\overline U$.
Conversely, the coefficient of $\ket{k,l}$ in
$(U\otimes\overline U)\ket{\Phi_d}$ is
$d^{-1/2}\sum_jU_{kj}\overline{U_{lj}}=d^{-1/2}\delta_{kl}$, so
$U\otimes\overline U$ fixes $\ket{\Phi_d}$, fixes $P$ and $Q$, and
preserves the fidelity of every pair.

(Proof of (ii).) Since $K$ annihilates
$\cH_i=\ket{\Phi_d}^{A_iB_i}\otimes\cH^{\overline{A_iB_i}}$, it
annihilates the range of $P\otimes Z$ for every operator $Z$ of the other
pairs. Hence $K(P\otimes Y)K^\dagger=0$ and
$K((I-P)\otimes Y)K^\dagger=K(I\otimes Y)K^\dagger$. Expanding $\omega_x$
gives Eq.~\eqref{eq:lemma2-annihilate} for every $0\le x\le1$, so the
normalized output is the same for every $x<1$. Note that the eigenvectors
of $\omega_x\otimes Y$ span the entire Hilbert space when $0<x<1$ and
$Y>0$; this is where the full rank of the companions is used. If the
normalized output had fidelity one, $K(I\otimes Y)K^\dagger$ would be
supported on the target ray. Its support is the range of $K$, because
$I\otimes Y$ is invertible. However, this is clearly not possible, since
there exists at least one product vector in the range of a product
operator. Indeed, choose $\ket a$ and $\ket b$ with $M\ket a\ne0$ and
$N\ket b\ne0$; then $K(\ket a\otimes\ket b)=M\ket a\otimes N\ket b$ is a
nonzero product vector, whereas every nonzero vector on the target ray
has Schmidt rank $d\ge2$. The conditional fidelity is therefore a
constant strictly below one, and the term succeeds with positive
probability for $0\le x<1$. Without full-rank companions the conclusion
fails, because another input may be perfect: $\bra{0,1}^{A_iB_i}\otimes I$
annihilates $\cH_i$ but returns a perfect second input unchanged.

(Proof of (iii).) Since $K$ annihilates every $\cH_j$, it annihilates
every term of the expansion of $\Omega_{\fvec}$ that contains a factor
$P^{A_jB_j}$. Hence
\begin{align}
 K\Omega_{\fvec}K^\dagger
 &= K \left[\bigotimes_{j=1}^n \left(F_jP+(1-F_j)\frac{I-P}{d^2-1}\right)^{A_jB_j}\right] K^\dagger\nonumber\\
 &= \prod_{j=1}^n(1-F_j)\, K\left[\bigotimes_{j=1}^n \left(\frac{I-P}{d^2-1}\right)^{A_jB_j}\right]K^\dagger.
\end{align}
The state $(I-P)/(d^2-1)=\omega_0$ has fidelity $0\le1/d$ and is
therefore separable (Appendix~\ref{app:twirl}). Since
$\omega_0^{\otimes n}$ is separable across Alice's and Bob's
parties and $K$ is a product operator,
$K\omega_0^{\otimes n}K^\dagger$ is also separable. For unit vectors,
$|\braket{\Phi_d}{a\otimes b}|^2=|\sum_ja_jb_j|^2/d\le1/d$ by
Cauchy--Schwarz, and convexity extends this bound to separable states.
This establishes the claim.
\end{proof}

\section{Product Kraus operators near a perfect input for arbitrary targets}
\label{app:mp-lemma}

This section extends the three parts of Lemma~\ref{lem:kraus-op} to an
arbitrary pure target on $m$ parties. Fix a product Kraus operator
$K=\bigotimes_aK_a$ with one output and single out input $i$.
Party $a$ holds the register $\cH_a$ of input $i$ and the registers
$\cH_a^{(\ne i)}$ of the other inputs, and $K_a$ maps
$\cH_a\otimes\cH_a^{(\ne i)}$ into the output space $\cH_a$. Let
$p_{\max}$ be the largest squared overlap of $\psi$ with a product
vector across all $m$ parties. It is attained on the compact set of
unit product vectors and is strictly less than one for an entangled
target. For the Bell target $p_{\max}=1/d$.

\begin{lemma}[One perfect input, arbitrary targets]
\label{lem:mp-factor}
Let $K=\bigotimes_aK_a\ne0$ be a product Kraus operator with one output,
and fix an input $i$. Then the following hold.
\begin{enumerate}
\item[(a)] If $K(P_j\otimes I_{\ne j})=0$ for every $j$, then
$K\Omega_{\fvec}K^\dagger=\prod_j(1-F_j)\,KK^\dagger/(D-1)^n$ on every
depolarized product. Its conditional output is a product state
independent of $\fvec$, with fidelity at most $p_{\max}$.
\item[(b)] If $K(P_i\otimes I_{\ne i})=0$ and $Y>0$, then for $0\le x\le1$
\begin{equation}
 K(\omega_x\otimes Y)K^\dagger=\frac{1-x}{D-1}K(I\otimes Y)K^\dagger ,
 \label{eq:mp-annihilate}
\end{equation}
and its conditional fidelity is independent of $x$ and strictly below
one.
\item[(c)] Suppose every $\psi_a$ has full rank,
$K(P_i\otimes I_{\ne i})\ne0$, and $QK(P_i\otimes I_{\ne i})=0$. Then
there are invertible $T_a$ on $\cH_a$ and bras $\bra{u_a}$ on
$\cH_a^{(\ne i)}$ with $K_a=T_a\otimes\bra{u_a}$. Thus $K=T\otimes\bra u$
with $T=\bigotimes_aT_a$, $\bra u=\bigotimes_a\bra{u_a}$, and
$T\ket\psi=c\ket\psi$ for a complex $c\ne0$.
\item[(d)] If in addition every $\psi_a=I_a/d_a$, then
$T^\dagger\ket\psi=\bar c\ket\psi$ and $\Tr(T^\dagger T)\ge D|c|^2$. For
every state $Y$ of the other inputs on which the term succeeds, its
conditional fidelity on $\omega_{F_i}\otimes Y$ is at most $F_i$. For
$0<F_i<1$, equality holds if and only if $T$ is a scalar multiple of a
product unitary that fixes $P$.
\end{enumerate}
\end{lemma}

\begin{proof}
(a) Each $K(P_j\otimes I_{\ne j})=0$ gives $K(Q_j\otimes I_{\ne j})=K$,
hence $KQ^{\otimes n}=K$. Expanding $\Omega_{\fvec}$, all terms except the
all-error term vanish, which gives the displayed identity. The operator
$KK^\dagger=\bigotimes_aK_aK_a^\dagger$ is a tensor product of positive
local operators, so its normalized state is a convex combination of
product vectors and has fidelity at most $p_{\max}$.

(b) As in Lemma~\ref{lem:kraus-op}(ii), $K$ annihilates the range of
$P\otimes Z$ for every $Z$, so $K(P\otimes Y)K^\dagger=0$ and
$K(Q\otimes Y)K^\dagger=K(I\otimes Y)K^\dagger$, which gives
Eq.~\eqref{eq:mp-annihilate}. The support of $K(I\otimes Y)K^\dagger$ is
$\ran K$, which contains a nonzero product vector
$\bigotimes_aK_a\ket{x_a}$. An entangled target ray contains no such
vector, so the fidelity is strictly below one.

(c) Choose a basis of each $\cH_a^{(\ne i)}$. Evaluating $K_a$ on a basis
vector $\ket j$ leaves the square matrix $K_{a,j}$ with
$K_{a,j}v=K_a(v\otimes\ket j)$. By hypothesis,
\begin{equation}
 \Bigl(\bigotimes_aK_{a,j_a}\Bigr)\ket\psi=c_{\boldsymbol j}\ket\psi
 \label{eq:mp-slices}
\end{equation}
for every tuple $\boldsymbol j=(j_1,\ldots,j_m)$ of basis indices. At
least one coefficient is nonzero, because the product basis vectors span
all spectator inputs. Call the matrices of such a tuple $T_a$ and its
coefficient $c$. The output $c\ket\psi$ lies in $\bigotimes_a\ran T_a$,
so the support of $\psi_a$ lies in $\ran T_a$. Since $\psi_a$ has rank
$d_a$, every $T_a$ is invertible. Changing only the index at party
$a$ in Eq.~\eqref{eq:mp-slices} and multiplying by the inverse of
$\bigotimes_{b\ne a}T_b$ on the right yields
\begin{equation}
 (K_{a,j}T_a^{-1}\otimes I_{\bar a})\ket\psi=z_{a,j}\ket\psi .
\end{equation}
In a Schmidt decomposition across $a|\bar a$ all $d_a$ Schmidt
coefficients are positive. Comparing the coefficients of the orthonormal
Schmidt vectors on $\bar a$ gives $K_{a,j}T_a^{-1}=z_{a,j}I_a$, including
when $z_{a,j}=0$. Setting $\braket{u_a}{j}=z_{a,j}$ reconstructs
$K_a=T_a\otimes\bra{u_a}$ on a basis. All coefficients may be complex,
and only $c\ne0$ is required.

(d) Put $\delta_a=|\det T_a|^{1/d_a}$ and $\delta=\prod_a\delta_a$. The
polar decomposition of $T_a/\delta_a$ is $U_ae^{H_a}$ with $H_a$
Hermitian and traceless. Thus $T/\delta=Ue^H$, where
$U=\bigotimes_aU_a$ and $H$ is the sum of the $H_a$ acting on the
respective local systems. The maximally mixed marginals give
$\bra\psi H\ket\psi=\sum_a\Tr(H_a)/d_a=0$, and Jensen's inequality for
the spectral distribution of $H$ in $\psi$ gives
\begin{equation}
 \frac{|c|^2}{\delta^2}=\bra\psi e^{2H}\ket\psi
 \ge\exp\bigl(2\bra\psi H\ket\psi\bigr)=1 .
\end{equation}
The same argument for $T^{-1}$, whose eigenvalue on $\psi$ is $1/c$,
gives $|c|\le\delta$, so $|c|=\delta$. Equality in the strictly convex
exponential forces the spectral distribution to be concentrated at its
mean zero, so $H\ket\psi=0$. Therefore $U\ket\psi=(c/\delta)\ket\psi$
and
\begin{equation}
 T^\dagger\ket\psi=\bar c\ket\psi .
 \label{eq:mp-adjoint-lmm}
\end{equation}
For each local matrix, the arithmetic--geometric mean inequality for
its squared singular values gives
$\Tr(T_a^\dagger T_a)\ge d_a\delta_a^2$, and multiplication yields
$\Tr(T^\dagger T)\ge D|c|^2$, with equality exactly when the singular
values at each party coincide. Equation~\eqref{eq:mp-adjoint-lmm}
gives $PTQ=0$, so the error term stays orthogonal to the target. The
spectator weight $\bra uY\ket u$ multiplies numerator and denominator
alike, and the conditional fidelity is
\begin{equation}
 \frac{F_i|c|^2}{F_i|c|^2+(1-F_i)[\Tr(T^\dagger T)-|c|^2]/(D-1)}\le F_i .
 \label{eq:mp-isotropic-leaf}
\end{equation}
For $0<F_i<1$, equality requires equality in every local singular-value
bound, so $T$ is $\delta$ times a product unitary, which fixes $P$ by
$T\ket\psi=c\ket\psi$. Conversely such a $T$ preserves $P$ and $Q$.
\end{proof}

For the Bell target, Lemma~\ref{lem:mp-factor}(d) reduces to the
Cauchy--Schwarz argument of Lemma~\ref{lem:kraus-op}(i).
A product Kraus operator cannot protect two inputs at once: if it obeys the
perfect-input constraint at two inputs, it annihilates every input on which
both are perfect. Propositions~\ref{prop:two-perfect}
and~\ref{prop:unordered-criterion} rely on this.

\begin{lemma}[Two perfect inputs]
\label{lem:double-perfect}
Let $\psi$ be entangled, and let a product Kraus operator $K$ with one
output satisfy $QK(P_i\otimes I_{\ne i})=0$ and
$QK(P_j\otimes I_{\ne j})=0$ for inputs $i\ne j$. Then
\begin{equation}
 K(P_i\otimes P_j\otimes I_{\ne i,j})=0 .
 \label{eq:mp-double-perfect}
\end{equation}
\end{lemma}

\begin{proof}
Evaluate the other $n-2$ inputs on a basis vector that is a product
across the parties. If the left side of
Eq.~\eqref{eq:mp-double-perfect} were nonzero, one such choice would give
a product operator $K'$ on inputs $i$ and $j$ alone with
$K'(\ket\psi\otimes\ket\psi)\ne0$ and the same two perfect-input
constraints. Let $V=\bigotimes_aV_a$ be the inclusion of the intrinsic
space $\bigotimes_a\supp\psi_a$ into $\cH$, and set
$K''=V^\dagger K'(V\otimes V)$. Restriction of the inputs and compression
of the output are local, so $K''$ is again a product operator. Since
$\ket\psi=V\ket{\psi'}$ with $\ket{\psi'}=V^\dagger\ket\psi$, and the image
of $\ket\psi\otimes\ket\psi$ is a nonzero multiple of $\ket\psi$, the
operator $K''$ maps $\ket{\psi'}\otimes\ket{\psi'}$ to a nonzero multiple
of $\ket{\psi'}$, and it inherits both perfect-input constraints. The
intrinsic target $\psi'$ is entangled and has full local ranks.
Lemma~\ref{lem:mp-factor}(c) applied to input $i$ gives
$K''=T\otimes\bra u$ with $T$ invertible, and
$K''(\ket{\psi'}\otimes\ket{\psi'})=\braket u{\psi'}c\ket{\psi'}$ shows
that $\braket u{\psi'}\ne0$. Holding input $j$ perfect and varying input
$i$ therefore produces $\braket u{\psi'}T\ket\phi$ for every $\ket\phi$,
which spans the entire intrinsic output space. The perfect-input
constraint at input $j$ confines these vectors to the target ray.
Because $\psi'$ is entangled, the intrinsic space has dimension greater
than one, a contradiction.
\end{proof}

If every $\psi_a$ is maximally mixed, all parts of Lemma~\ref{lem:mp-factor}
apply, as those of Lemma~\ref{lem:kraus-op} do for $\Phi_d$. The proofs of
Theorem~\ref{thm:bell} then carry over, which gives the following result on
depolarized inputs.

\begin{corollary}[Maximally mixed marginals on depolarized inputs]
\label{cor:mp-isotropic}
Let $\psi$ be entangled with $\psi_a=I_a/d_a$ for every $a$, as for
$\Phi_d$, GHZ states, and connected graph states, and let $n\ge2$ and
$0\le\tau<1$.
\begin{enumerate}
\item[(i)] With unknown best input, every nonzero SEP branch has a depolarized
non-universality witness with $\max\{\tau,p_{\max}\}<F_i<1$ for every $i$.
\item[(ii)] With known best input, every SEP branch universal on the
ordered depolarized promise has Kraus operators
$K_\ell=c_\ell U_\ell\otimes\bra{u_\ell}$ with $U_\ell$ a product unitary
fixing $P$. Hence $F_{\cE}(\rho)=F_1$ on every independent input on which
it succeeds, and its output on $\omega_{F_1}\otimes Y$ is exactly
$\omega_{F_1}$.
\end{enumerate}
\end{corollary}

\begin{proof}
Repeat the proofs of Theorem~\ref{thm:bell} with
Lemma~\ref{lem:perfect-constraint} for the perfect-input constraint and
Lemma~\ref{lem:mp-factor} in place of Lemma~\ref{lem:kraus-op}:
part~(a) replaces Lemma~\ref{lem:kraus-op}(iii) with $1/d$ replaced by
$p_{\max}$, part~(b) replaces Lemma~\ref{lem:kraus-op}(ii), and
parts~(c) and (d) replace Lemma~\ref{lem:kraus-op}(i), with
$U\otimes\overline U$ replaced by a product unitary fixing $P$. In
part~(i) the parameters of the non-universality witness are $\max\{\tau,p_{\max}\}<r<u<1$. A
unitary that fixes $P$ also fixes $Q$, hence every $\omega_x$, which
gives the final statement of part~(ii).
\end{proof}

\section{One output for arbitrary targets: proofs of Theorems~\ref{thm:mp-unordered} and \ref{thm:mp-ordered}}
\label{app:mp-one}

Throughout this section $\psi$ is entangled and there is one output. Both
theorems rest on the lemma of Appendix~\ref{app:mp-error}.
Appendix~\ref{app:mp-unordered-proof} proves Theorem~\ref{thm:mp-unordered}
for unknown best input. Appendix~\ref{app:mp-known} states the classification
of three noise models for known best input, which implies
Theorem~\ref{thm:mp-ordered}. Appendix~\ref{app:mp-ordered-proof} proves it
for promises~(a) and~(b), and Appendix~\ref{app:mp-locc} treats the
depolarized promise~(c).

\subsection{Error in every direction near one perfect input}
\label{app:mp-error}

Suppose that the errors on the best input may point in every direction
orthogonal to the target. The lemma of this section shows that every Kraus
operator of a universal branch must then act on the best input as an
invertible filter that fixes $\psi$ and preserves the total error weight, if
every $\psi_a$ has full rank.

Fix full-rank depolarized companions
$Y=\omega_{F_2}\otimes\cdots\otimes\omega_{F_n}$ with
$\tau<F_n\le\cdots\le F_2<1$. We define the one-input map
$\cM(Z)=\cE(Z\otimes Y)$, its success effect $S=\cM^\dagger(I)$, its
error effect $H=\cM^\dagger(Q)$, and the target success weight
$a=\bra\psi S\ket\psi$. The companions may be entangled across the
parties; separability is used only for the Kraus operators of
$\cE$.

\begin{lemma}[Error in every direction]
\label{lem:mp-error}
Let $\cE$ be universal on the ordered promise of family~(b). Then
$0\le H\le aQ$ and $a>0$. If every $\psi_a$ has full rank, every nonzero
product Kraus operator of $\cE$ has the form
\begin{equation}
 K_\mu=T_\mu\otimes\bra{u_\mu},
 \label{eq:mp-quotient-form}
\end{equation}
where $T_\mu$ is an invertible product operator on input~1 with
\begin{equation}
 T_\mu\ket\psi=\ket\psi
 \label{eq:mp-quotient-fix}
\end{equation}
and
\begin{equation}
 T_\mu^\dagger QT_\mu=Q ,
 \label{eq:mp-quotient}
\end{equation}
and $\bra{u_\mu}$ is a product bra on the other inputs. Moreover $H=aQ$.
\end{lemma}

The proof goes as follows. Universality near a perfect first input bounds the
error weight in every direction, $H\le aQ$. If every $\psi_a$ has full rank,
the Kraus operators that do not annihilate a perfect first input act on it as
filters $T_\mu$ that fix $\psi$. Writing $B_\mu=QT_\mu|_{Q\cH}$ for their
action on the errors, the bound says that on average no error direction is
amplified. It remains to show that each $B_\mu$ is unitary. We first consider
the errors that arise from local perturbations of $\psi$. On these, $T_\mu$
acts by conjugation, which has determinant one, so it can damp one direction
only by amplifying another. Each conjugation must therefore be an isometry,
and this forces all eigenvalues of $T_\mu$ to have modulus one. Hence
$|\det B_\mu|=1$, and the same argument on the whole error space makes
$B_\mu$ unitary. This leaves no error weight for Kraus operators that
annihilate a perfect first input, so there are none.

\begin{proof}
Test the first input at $(1-\epsilon)P+\epsilon\sigma$ with
$\supp\sigma=Q\cH$; for sufficiently small $\epsilon>0$ it is best.
Its error weight is $\epsilon$, so multiplying its fidelity guarantee by
the success probability gives
\begin{equation}
 (1-\epsilon)\bra\psi H\ket\psi+\epsilon\Tr(H\sigma)
 \le\epsilon\bigl[(1-\epsilon)a+\epsilon\Tr(S\sigma)\bigr].
\end{equation}
Letting $\epsilon\to0^+$ gives $\bra\psi H\ket\psi=0$, hence
$H\ket\psi=0$ by positivity. Dividing by $\epsilon$ and letting
$\epsilon\to0^+$ now gives $\Tr(H\sigma)\le a$. Every unit vector of
$Q\cH$ can be tested by mixing its projector with an arbitrarily small
amount of $\omega_0$, which proves $H\le aQ$. If $a=0$, then $H=0$, and
evaluating at $I\otimes Y>0$ with Eq.~\eqref{eq:kraus-support} gives
$QK_\mu=0$ for every $\mu$. A nonzero product operator cannot have its
range in an entangled ray, so all $K_\mu$ would vanish, contrary to
positive success. Thus $a>0$, even though the perfect endpoint itself
was never tested.

Assume now full local ranks. Since $\bra\psi H\ket\psi=0$,
Eq.~\eqref{eq:kraus-support} gives $QK_\mu(P\otimes I)=0$, and by
Lemma~\ref{lem:mp-factor}(c) each term acting nontrivially on a perfect
first input factors as $T_\mu\otimes\bra{u_\mu}$ with
$T_\mu\ket\psi=c_\mu\ket\psi$. Absorbing $c_\mu$ into the spectator bra
gives Eq.~\eqref{eq:mp-quotient-fix}. For these terms put
$w_\mu=\bra{u_\mu}Y\ket{u_\mu}/a$ and $B_\mu=QT_\mu|_{Q\cH}$. They alone
contribute to $a$, so $w_\mu>0$ and $\sum_\mu w_\mu=1$. Omitting the
other positive contributions to $H$ gives
\begin{equation}
 \sum_\mu w_\mu B_\mu^\dagger B_\mu\le I_{Q\cH}.
 \label{eq:mp-average}
\end{equation}

To extract the consequence of this averaged inequality, perturb the target at a single
party $b$ by a traceless complex matrix $Z$. The error vector and
its squared norm are
\begin{equation}
 v_Z=Q(Z\otimes I_{\bar b})\ket\psi
 \label{eq:mp-error-vector}
\end{equation}
and
\begin{equation}
 \|v_Z\|^2=\Tr(\psi_bZ^\dagger Z)-|\Tr(\psi_bZ)|^2 .
 \label{eq:mp-variance}
\end{equation}
This defines an inner-product norm on the traceless matrices. Indeed,
$v_Z=0$ means that $(Z-\Tr(\psi_bZ)I)\otimes I$ annihilates $\psi$, and
full local rank forces $Z$ to be a scalar, hence zero. For the
conjugation $C_\mu(Z)=T_{\mu b}ZT_{\mu b}^{-1}$, moving $T_\mu$ past
$Z\otimes I$ and using Eq.~\eqref{eq:mp-quotient-fix} gives
\begin{equation}
 B_\mu v_Z=v_{C_\mu(Z)} .
 \label{eq:mp-conjugation}
\end{equation}
Conjugation has determinant one on the full matrix space: left
multiplication contributes $(\det T_{\mu b})^{d_b}$ and right
multiplication its reciprocal. It fixes the scalar line and preserves
the traceless subspace, so it has determinant one there as well. Sum
Eq.~\eqref{eq:mp-average} over a basis orthonormal for the norm in
Eq.~\eqref{eq:mp-variance}. With $h=d_b^2-1$ and singular values taken
in this norm, the result is
\begin{equation}
 \sum_\mu w_\mu\sum_{j=1}^{h}s_j(C_\mu)^2\le h .
\end{equation}
For each $\mu$ the product of the singular values is one, so their
squared sum is at least $h$ by the arithmetic--geometric mean
inequality. All weights are positive, so each term attains equality and
every $C_\mu$ is an isometry. A party with a one-dimensional space is simply
omitted.

This determines $|\det B_\mu|$. The eigenvalues of conjugation on all
matrices have modulus one, and they are the ratios of eigenvalues of
$T_{\mu b}$, as triangularizing both factors of
$T_{\mu b}\otimes(T_{\mu b}^{-1})^{\mathsf T}$ shows. All eigenvalues of
each local factor therefore have the same modulus. The product $T_\mu$
then has eigenvalues of a common modulus, which is one because
$T_\mu\ket\psi=\ket\psi$. Relative to $\mathbb C\ket\psi\oplus Q\cH$,
the operator $T_\mu$ is upper block triangular with diagonal blocks $1$
and $B_\mu$, so $|\det B_\mu|=1$. Taking the trace of
Eq.~\eqref{eq:mp-average} and repeating the singular-value argument in
dimension $D-1$ makes every $B_\mu$ unitary. Since $QT_\mu P=0$, this is
Eq.~\eqref{eq:mp-quotient}. These terms now account for all of $aQ$ in
$H$. Each omitted term therefore has zero error on $I\otimes Y$, so its
range lies in the target ray and it vanishes.
\end{proof}

\subsection{Unknown best input: proof of Theorem~\ref{thm:mp-unordered}}
\label{app:mp-unordered-proof}

\begin{proof}
\emph{Full local ranks.} Suppose that $\cE$ were universal
on the strictly noisy inputs of family~(b) with unknown order. Its
restriction to the tuples on which input~1 is best is ordered-universal,
so Lemma~\ref{lem:mp-error} applies. Fix a permitted
$\rho_1=F_1P+(1-F_1)\sigma_1$. For every state $Y'$ of the other inputs,
\begin{equation}
 \cE(\rho_1\otimes Y')=\sum_\mu\bra{u_\mu}Y'\ket{u_\mu}\,
 T_\mu\rho_1T_\mu^\dagger .
 \label{eq:mp-unordered-mixture}
\end{equation}
Each $T_\mu\rho_1T_\mu^\dagger$ is positive definite because $T_\mu$ is
invertible, so its normalized fidelity is below one. Let $u_{\max}<1$ be
the largest of these finitely many fidelities. Keep $\rho_1$ fixed and
choose permitted inputs $2,\ldots,n$ with $F_2>\max\{F_1,u_{\max},\tau\}$.
By Eq.~\eqref{eq:mp-unordered-mixture} the output is a positive
combination of the same states. This input has full rank, so the branch succeeds on
it, and its conditional fidelity is at most $u_{\max}<F_2=\max_iF_i$. The input is
therefore a non-universality witness.

\emph{General case.} If some $\psi_a$ is rank deficient, let
$V=\bigotimes_aV_a$ be the product inclusion of the intrinsic space
$\cH'=\bigotimes_a\supp\psi_a$ into $\cH$, and let
$\ket{\psi'}=V^\dagger\ket\psi$, $P'=\proj{\psi'}$, $Q'=I'-P'$, and
$D'=\dim\cH'$. The intrinsic target is entangled and has full local
ranks. A direct restriction of $\cE$ to embedded inputs could have zero
success, so we first add a small amount of white noise. For $0<t<1$
define
\begin{equation}
 \mathcal D_t(Z)=(1-t)VZV^\dagger+t\Tr(Z)\frac{I}{D}
 \label{eq:padding}
\end{equation}
and the compressed branch
\begin{equation}
 \cG_t(X)=V^\dagger\cE\bigl(\mathcal D_t^{\otimes n}(X)\bigr)V .
 \label{eq:compressed-branch}
\end{equation}
Shared randomness implements $\mathcal D_t$ by LOCC, and the compression
is local, so $\cG_t$ is SEP. For an intrinsic member
$Z'=FP'+(1-F)\sigma'$ of family~(b),
\begin{equation}
 \mathcal D_t(Z')=\Bigl[(1-t)F+\frac tD\Bigr]P
 +(1-t)(1-F)V\sigma'V^\dagger+\frac tDQ .
\end{equation}
The error part commutes with $P$, because $V\sigma'V^\dagger$ is
supported on $VQ'\cH'\subseteq Q\cH$, and it has full support on $Q\cH$
because of the last term. Thus $\mathcal D_t$ maps intrinsic members of
family~(b) to physical members of fidelity $(1-t)F+t/D$, which stays
above $\tau$ for sufficiently small $t$ whenever $F>\tau$. Compression
preserves the target numerator, since $VP'V^\dagger=P$, and cannot
increase the success trace. Hence, for every fixed strictly noisy
intrinsic tuple and all sufficiently small $t$, $\cG_t$ succeeds and its
conditional fidelity is at least $\max_i[(1-t)F_i+t/D]$.

Let $\nu'$ be the maximally mixed state of the $n$ intrinsic inputs. Fixing one
intrinsic tuple $X'>0$ and using $X'\le\lambda_{\max}(X')D'^n\nu'$ shows
that $\Tr\cG_t(\nu')>0$ for all sufficiently small $t$. Divide by this
trace before taking a limit. With the unnormalized Choi convention the
resulting Choi operators have trace $D'^n$, and the fully separable
positive operators of fixed trace form a compact set, being the convex
hull of a compact set in finite dimensions. A sequence $t\to0$ therefore
yields a SEP limit $\cG_0$ with $\Tr\cG_0(\nu')=1$. For each fixed
strictly noisy intrinsic tuple, the unnormalized universality inequality
passes to this limit, and its right side tends to $\max_iF_i$. Every
full-rank intrinsic tuple satisfies $X'\ge\lambda_{\min}(X')D'^n\nu'$, so
$\cG_0$ succeeds on it. After a common rescaling, $\cG_0$ is a SEP branch
universal on the strictly noisy intrinsic family~(b), which contradicts
the full-rank case.
\end{proof}

\subsection{Known best input: three noise models}
\label{app:mp-known}

With a known best input, the answer depends on how much freedom the
promise leaves the noise on the imperfect inputs. Table~\ref{tab:classification}
lists three promises together with the exact condition for a nontrivial
universal SEP branch.

\begin{table*}
\caption{Known best input, one output, and an entangled pure target
$\psi$ (Theorem~\ref{thm:mp-ordered-full}). Each promise restricts the
imperfect inputs and admits the perfect target $P$ as an endpoint. The
middle column is the exact condition for a nontrivial universal SEP
branch. When it fails, every universal SEP branch has conditional
fidelity $F_1$. Here $\psi_a=\Tr_{\bar a}P$, and parties with
one-dimensional physical spaces are omitted.}
\label{tab:classification}
\small
\renewcommand{\arraystretch}{1.15}
\begin{tabular}{@{}p{0.26\textwidth}@{\hspace{0.02\textwidth}}p{0.37\textwidth}@{\hspace{0.02\textwidth}}p{0.33\textwidth}@{}}
\hline\hline
\raggedright Promise on the imperfect inputs &
\raggedright Nontrivial universality possible exactly when &
\raggedright LOCC branch acting on input~1\tabularnewline
\hline
\raggedright (a)~Arbitrary positive-definite $\rho_i$, including
target--error coherences $P\rho_iQ\ne0$ &
\raggedright some party's share of the target does not fill its
physical system, i.e., some marginal $\psi_a$ is rank deficient on
$\cH_a$ &
\raggedright local support tests $\Pi=\bigotimes_a\Pi_a$, giving
$\Fout=F_1/\Tr(\Pi\rho_1)$; e.g., a Bell pair embedded in two qutrits
\tabularnewline[4pt]
\raggedright (b)~$\rho_i=F_iP+(1-F_i)\sigma_i$, with $\sigma_i$ of full
support on $Q\cH$ &
\raggedright the condition in (a) holds, or the target is an entangled
two-qubit state that is not maximally entangled &
\raggedright in addition to (a), the filter $A\otimes A$ of
Eq.~\eqref{eq:two-qubit-filter}\tabularnewline[4pt]
\raggedright (c)~Globally depolarized $\omega_{F_i}$ &
\raggedright some local filter that maps the target to a multiple of
itself passes the target with more weight than the error part of
uniform noise, or with equal weight while also converting some of that
noise into the target (Proposition~\ref{prop:ordered-criterion}); never
when every marginal of the target is maximally mixed &
\raggedright the filter $T$; e.g., $T=\diag(1,2^{-1/2})^{\otimes3}$ for
the $W_3$ state\tabularnewline
\hline\hline
\end{tabular}
\end{table*}

\begin{theorem}[Known best input, three noise models]
\label{thm:mp-ordered-full}
Let $\psi$ be entangled, $n\ge2$, $0\le\tau<1$, and let input~1 be known
to be best. For each promise in Table~\ref{tab:classification}, a
nontrivial universal SEP branch exists if and only if the condition in
the middle column holds. When it holds, the LOCC branch in the last
column strictly improves every promised input with $F_1<1$. When it
fails, every universal SEP branch has $F_{\cE}=F_1$ on every promised
input on which it succeeds.
\end{theorem}

The converses rest on the following idea. If every $\psi_a$ has full rank,
testing all full-support errors near a perfect first input forces each Kraus
operator to act on input~1 as a filter $T_\mu$ that fixes $\psi$ and preserves
the total error weight (Lemma~\ref{lem:mp-error}). All orthogonal error
directions must be tested, because each untested direction could be one in
which a filter amplifies the error. Unless $\psi$ is an entangled two-qubit
state with unequal Schmidt coefficients, $T_\mu$ is then a product unitary,
and the branch preserves $F_1$. In the exceptional case $T_\mu$ may still
feed error into the target. Coherent test inputs exclude this in row~(a).
They are unavailable in row~(b), where the filter $A\otimes A$ gives a
nontrivial branch. Depolarized noise has no preferred direction, so row~(c)
reduces to a single filter on input~1.

\begin{proof}
Rows~(a) and~(b) are proved in Appendix~\ref{app:mp-ordered-proof}, and
row~(c) is Proposition~\ref{prop:ordered-criterion}. If every $\psi_a$ is
maximally mixed, Corollary~\ref{cor:mp-isotropic} shows that the condition of
row~(c) never holds. It also applies to rows~(a) and~(b), because their
promises contain the depolarized one.
\end{proof}

\begin{proof}[Proof of Theorem~\ref{thm:mp-ordered}]
The theorem follows from row~(a). If some $\psi_a$ is
rank deficient, the support tests never lower the fidelity of any density
operator with $F_1>0$ and strictly raise that of every positive-definite
one. If every $\psi_a$ has full rank, a branch that is universal on
arbitrary states is universal on row~(a), and
Eq.~\eqref{eq:mp-ordered-mixture} gives $F_{\cE}=F_1$ on every independent
input on which it succeeds.
\end{proof}

\subsection{Proof of Theorem~\ref{thm:mp-ordered-full} for promises (a) and (b)}
\label{app:mp-ordered-proof}

\begin{proof}
\emph{Support tests.} Let $\Pi_a$ project onto $\supp\psi_a$ and
$\Pi=\bigotimes_a\Pi_a$. Then $\Pi\ket\psi=\ket\psi$ and $P\le\Pi$. Each
party measures $\{\Pi_a,I-\Pi_a\}$ on its share of input~1, and the
parties keep input~1 if every outcome is $\Pi_a$. For every density
operator $\rho_1$,
\begin{equation}
 p=\Tr(\Pi\rho_1)\ge\Tr(P\rho_1)=F_1
 \label{eq:mp-project-p}
\end{equation}
and
\begin{equation}
 \Fout=\frac{\Tr(P\Pi\rho_1\Pi)}{p}=\frac{F_1}{p}\ge F_1 .
 \label{eq:mp-project}
\end{equation}
If some $\psi_a$ is rank deficient, then $I-\Pi$ is a nonzero projector
with $I-\Pi\le Q$. Hence $p<1$ for every positive-definite $\rho_1$, and
also for every $\rho_1=FP+(1-F)\sigma$ of family~(b) with $F<1$, because
$\sigma$ has full support on $Q\cH$. The gain is then strict, since
$F_1>\tau\ge0$. At $F_1=1$ success is certain and the output is $P$. The
branch acts on input~1 alone, allows arbitrary target--error coherences,
and never lowers the fidelity of an input with $F_1>0$. For
$(\ket{00}+\ket{11})/\sqrt2$ embedded in two $d$-level systems with
$d>2$, both parties test the span of $\ket0$ and $\ket1$. A deterministic
LOCC variant prepares a fixed product vector $\ket v$ with
$\braket v\psi\ne0$ when a test fails, and its fidelity is
$F_1+(1-p)|\braket v\psi|^2$.

\emph{Converse with full local ranks.} Let every $\psi_a$ have full rank
and let $\cE$ be universal on the ordered promise of family~(b) or~(a).
Lemma~\ref{lem:mp-error} applies, because the tested inputs belong to
family~(b), which is contained in~(a). Equation~\eqref{eq:mp-quotient}
alone gives
\begin{equation}
 T_\mu^\dagger T_\mu-I=T_\mu^\dagger PT_\mu-P ,
 \label{eq:mp-ranktwo}
\end{equation}
so $\rank(T_\mu^\dagger T_\mu-I)\le2$. Suppose a local factor at
party $b$ has two distinct squared singular values. Fix a tuple of
eigenvectors of the other positive local factors of
$T_\mu^\dagger T_\mu$. The two eigenvalues of the product obtained from
these choices are distinct, so at least one differs from one, and
different tuples yield orthogonal eigenvectors. The rank on the left of
Eq.~\eqref{eq:mp-ranktwo} is therefore at least $\prod_{a\ne b}d_a$.
With at least three parties of local dimension greater than one this is at least four. With
two parties and full local ranks, the two local dimensions are
equal by the Schmidt decomposition, so only two qubits remain. Outside
that case every local factor has flat singular values, $T_\mu$ is a
scalar multiple of a product unitary, and the scalar has modulus one by
Eq.~\eqref{eq:mp-quotient-fix}. For a maximally entangled two-qubit
target, Eq.~\eqref{eq:mp-adjoint-lmm} gives
$T_\mu^\dagger\ket\psi=\ket\psi$, so the right side of
Eq.~\eqref{eq:mp-ranktwo} vanishes and $T_\mu$ is unitary as well.

It remains to consider family~(a) for a two-qubit target with unequal
Schmidt coefficients. Work in Schmidt bases and write
$\ket\psi=\vecop(C)$ with $C$ positive and diagonal. Relative to
$\mathbb C\ket\psi\oplus Q\cH$, Lemma~\ref{lem:mp-error} gives
\begin{equation}
 T_\mu=\begin{pmatrix}1&t_\mu^\dagger\\0&B_\mu\end{pmatrix},
 \qquad B_\mu^\dagger B_\mu=I_{Q\cH}.
 \label{eq:coherent-block}
\end{equation}
Only the row $t_\mu^\dagger$ can feed orthogonal error amplitude into the
target. To probe it, take any $v\perp\psi$ and
$\ket{\phi_z}=(\ket\psi+zv)/(1+|z|^2\|v\|^2)^{1/2}$. For small $z\ne0$
the first input is best. Test $(1-\delta)\proj{\phi_z}+\delta I/D$ and
let $\delta\to0^+$ in the unnormalized inequality. Since $H=aQ$, the
error at the limit is $a[1-F(\phi_z)]$, with
$F(\phi_z)=|\braket\psi{\phi_z}|^2$. Canceling the positive factor
$1-F(\phi_z)$ gives
\begin{equation}
 \bra{\phi_z}S\ket{\phi_z}\ge a=\bra\psi S\ket\psi .
\end{equation}
Real and imaginary $z$ of both signs force its linear term to vanish, so
$\bra\psi S\ket v=0$ for every $v\perp\psi$. With the weights of
Lemma~\ref{lem:mp-error}, $S=a\sum_\mu w_\mu T_\mu^\dagger T_\mu$, and
therefore
\begin{equation}
 \sum_\mu w_\mu t_\mu^\dagger=0 .
 \label{eq:mp-cross}
\end{equation}
To exclude cancellation between nonzero rows, consider the linear
functional $\ell(\vecop X)=\Tr(C^{-1}X)/2$. A product $A\otimes B$ fixes
$\ket\psi$ precisely when $ACB^{\mathsf T}=C$, which gives
$B^{\mathsf T}C^{-1}A=C^{-1}$ and hence $\ell T_\mu=\ell$. Since
$\ell(\psi)=1$, write $\ell=(1,h^\dagger)$ in the decomposition of
Eq.~\eqref{eq:coherent-block}. Then $t_\mu^\dagger=h^\dagger(I-B_\mu)$,
and unitarity of $B_\mu$ together with Eq.~\eqref{eq:mp-cross} gives
\begin{equation}
 \sum_\mu w_\mu\|(I-B_\mu)h\|^2
 =2\operatorname{Re}\sum_\mu w_\mu\,t_\mu^\dagger h=0 .
\end{equation}
Every $w_\mu$ is positive, so each $B_\mu$, and hence its adjoint, fixes
$h$, and all rows vanish. Thus $T_\mu$ is unitary in this case too.

In all cases each $T_\mu$ is a product unitary that fixes $\psi$. For
arbitrary independent inputs and any spectator state $Y'$,
\begin{equation}
 \cE(\rho_1\otimes Y')
 =\sum_\mu\bra{u_\mu}Y'\ket{u_\mu}\,T_\mu\rho_1T_\mu^\dagger ,
 \label{eq:mp-ordered-mixture}
\end{equation}
and every successful term has fidelity exactly $F_1$, including for ties.
The local factors were determined at a single full-rank $Y$ but are
identities of operators, so this conclusion holds for all promised
spectators.

\emph{The two-qubit exception for family (b).} Choose Schmidt bases with
$\ket\psi=s_0\ket{00}+s_1\ket{11}$, $s_0>s_1>0$, and
$s_0^2+s_1^2=1$, and let $T=A\otimes A$ with the local filter
\begin{equation}
 A=\sqrt{s_1/s_0}\,\ket1\bra0+\sqrt{s_0/s_1}\,\ket0\bra1 .
 \label{eq:two-qubit-filter}
\end{equation}
Then $A\ket0=\sqrt{s_1/s_0}\ket1$ and
$A\ket1=\sqrt{s_0/s_1}\ket0$, so $T$ fixes $\psi$ and interchanges
$\ket{01}$ and $\ket{10}$. On the remaining error vector
$\ket e=s_1\ket{00}-s_0\ket{11}$,
\begin{equation}
 T\ket e=b\ket\psi-\ket e,
 \qquad b=\frac{s_1^2-s_0^2}{s_0s_1}.
 \label{eq:two-qubit-e}
\end{equation}
Thus $QT|_{Q\cH}$ is unitary, while the $\ket e$ component also feeds the
target. On $\rho=FP+(1-F)\sigma$ of family~(b),
\begin{equation}
 \Tr(QT\rho T^\dagger)=1-F
 \label{eq:two-qubit-error}
\end{equation}
and
\begin{equation}
 \Tr(T\rho T^\dagger)=1+(1-F)b^2\bra e\sigma\ket e ,
 \label{eq:two-qubit-success}
\end{equation}
so the successful fidelity is
\begin{equation}
 \Fout=1-\frac{1-F}{1+(1-F)\,b^2\bra e\sigma\ket e}>F .
 \label{eq:two-qubit-fidelity}
\end{equation}
The inequality is
strict because $b\ne0$ and $\sigma$ has full support on $Q\cH$. Each
party implements $A/\|A\|_\infty$, an invertible contraction, and the
common rescaling cancels from the conditional fidelity. To see why the
promise matters, apply $T$ to $\ket\psi+t\ket e$ with small real $t$ and
$bt<0$. The squared norm changes from $1+t^2$ to $(1+bt)^2+t^2$, while
the error component keeps squared norm $t^2$. The conditional fidelity
therefore falls from $1/(1+t^2)$ to $(1+bt)^2/[(1+bt)^2+t^2]$. This
strict loss persists under a sufficiently small admixture of $I/4$,
arbitrarily close to fidelity one. These inputs are non-universality witnesses, so the filter is not universal
on family~(a).
\end{proof}

\section{Depolarized inputs: criteria and LOCC constructions}
\label{app:mp-locc}

In this section the promise is the depolarized family~(c), with
$\tau<F_i<1$ for the strictly noisy statements and any fixed
$0\le\tau<1$. Unknown best input comes first, then known best input, then the
$W$-state constructions, which use both.

\subsection{Unknown best input: two perfect inputs and the criterion}
\label{app:mp-depol-unordered}

We first record what universality implies on tuples with two perfect
inputs.

\begin{proposition}[Zero success at two perfect inputs]
\label{prop:two-perfect}
Let $\psi$ be entangled and $n\ge2$. Suppose that, wherever it succeeds, a
SEP branch meets the universality requirement on every tuple with one
perfect input and full-rank depolarized companions, or on every strictly
noisy depolarized tuple. Then it has zero success on every input that is perfect
at two positions.
\end{proposition}

\begin{proof}
Let $\cE$ meet the universality requirement, wherever it succeeds, on every promised tuple in
which input $i$ is perfect and the other inputs form a full-rank
depolarized product $Y$. Then $\Tr[Q\cE(P_i\otimes Y)]=0$, also if $\cE$
declines the tuple, and
Eq.~\eqref{eq:kraus-support} gives $QK_\ell(P_i\otimes I_{\ne i})=0$ for
every Kraus operator and every input $i$; Lemma~\ref{lem:perfect-constraint}
gives the same conclusion from strictly noisy tuples. By
Lemma~\ref{lem:double-perfect}, $K_\ell(P_i\otimes P_j\otimes I_{\ne i,j})=0$
for all $i\ne j$. Every input $X$ that is perfect at positions $i$ and $j$ has
$\supp X\subseteq\ran(P_i\otimes P_j\otimes I_{\ne i,j})$, so
$\cE(X)=0$.
\end{proof}

For a product Kraus operator $K$ with one output, set
\begin{equation}
 a_i=\Tr\bigl[K(\omega_0^{\otimes(i-1)}\otimes P\otimes\omega_0^{\otimes(n-i)})K^\dagger\bigr],
 \label{eq:ai}
\end{equation}
\begin{equation}
 b=\Tr\bigl(QK\omega_0^{\otimes n}K^\dagger\bigr),
 \label{eq:b}
\end{equation}
and $u_K=\Tr(PK\omega_0^{\otimes n}K^\dagger)$.

\begin{proposition}[Unordered depolarized criterion]
\label{prop:unordered-criterion}
On the depolarized promise with unknown best input and $n\ge2$, with or
without perfect inputs, a universal SEP branch exists if and only if some nonzero
product $K$ with $QK(P_i\otimes I_{\ne i})=0$ for every $i$ satisfies
\begin{equation}
 \sum_{i=1}^n a_i\ge n\,b .
 \label{eq:mp-depol-unordered-test}
\end{equation}
Averaging such a $K$ over permutations of the inputs gives an LOCC
branch that strictly improves every strictly noisy tuple.
\end{proposition}

\begin{proof}
For a nonzero $K$ obeying the perfect-input constraints, $b>0$.
Otherwise the all-error subspace would also map into the target ray,
and together with the perfect-input constraints this would put the whole
range of $K$ there. By Lemma~\ref{lem:double-perfect}, every sector of
$\Omega_{\fvec}$ with two or more perfect inputs is annihilated, and the
single-perfect sectors map into $P$. Expanding $\Omega_{\fvec}$ therefore
gives, with odds $o_j=F_j/(1-F_j)$,
\begin{equation}
 \frac{\text{target weight}}{\prod_j(1-F_j)}=u_K+\sum_ia_io_i
 \label{eq:mp-depol-target}
\end{equation}
and
\begin{equation}
 \frac{\text{error weight}}{\prod_j(1-F_j)}=b .
 \label{eq:mp-depol-error}
\end{equation}

\emph{Sufficiency.} Average $K$ over all permutations of the inputs,
which shared randomness implements locally. Every $a_i$ is replaced by
$\bar a=\sum_ia_i/n\ge b$, so the output odds are at least
$(\bar a/b)\sum_jo_j\ge\sum_jo_j$. For $n\ge2$ and positive fidelities
this strictly exceeds $\max_jo_j$. Rescaling each local factor of $K$ to
a contraction and conditioning on all local tests passing gives an LOCC
branch; the rescaling multiplies $a_i$, $b$, and $u_K$ by the same
positive number. If exactly one input is perfect, the output is $P$
whenever the branch succeeds, and if two or more are perfect it has zero
success. The branch is therefore universal also when perfect inputs are
allowed.

\emph{Necessity.} Let $\cE$ be universal, and consider only strictly noisy tuples. Lemma~\ref{lem:perfect-constraint}
applies at every input, so each Kraus operator obeys the perfect-input
constraints. Summing Eqs.~\eqref{eq:mp-depol-target}
and~\eqref{eq:mp-depol-error} over the Kraus operators gives total
coefficients $A_i$, $B>0$, and $U$, and universality requires
$(U+\sum_iA_io_i)/B\ge\max_jo_j$. Let $o_i\to\infty$ with the other
fidelities fixed above $\tau$. Comparing coefficients gives $A_i\ge B$
for every $i$, hence $\sum_iA_i\ge nB$, and at least one nonzero term
satisfies Eq.~\eqref{eq:mp-depol-unordered-test}.
\end{proof}

\subsection{Known best input: the product-filter criterion}
\label{app:mp-depol-ordered}

\begin{proposition}[Ordered depolarized criterion]
\label{prop:ordered-criterion}
Let input~1 be known to be best. A nontrivial universal SEP branch exists
on the depolarized promise if and only if some product operator $T$ on one
input with $T\ket\psi=c\ket\psi$, $c\ne0$, satisfies
\begin{equation}
 v<|c|^2\quad\text{or}\quad\bigl(v=|c|^2\ \text{and}\ u>0\bigr),
 \label{eq:mp-depol-ordered-test}
\end{equation}
where $v=\Tr(QT\omega_0T^\dagger)$ and $u=\Tr(PT\omega_0T^\dagger)$. Such a
$T$, applied locally to input~1 after rescaling, strictly improves every
promised tuple with $F_1<1$. If no such $T$ exists, every universal SEP
branch has $\Fout=F_1$ on every promised tuple on which it succeeds.
\end{proposition}

\begin{proof}
\emph{Sufficiency.} For $T\ket\psi=c\ket\psi$ we have $QTP=0$, so on
$\omega_F$ the target and error weights are $F|c|^2+(1-F)u$ and
$(1-F)v$. The fidelity gain multiplied by the unnormalized success weight
$\Tr(T\omega_FT^\dagger)$ is
\begin{equation}
 (1-F)\bigl[F(|c|^2-v)+(1-F)u\bigr],
 \label{eq:filter-gain}
\end{equation}
which is positive for every
$0<F<1$ under condition~\eqref{eq:mp-depol-ordered-test}. Each
party applies $T_a/\|T_a\|_\infty$ to its share of input~1 and
success is declared when all pass; this rescaling cancels from the
conditional fidelity. At $F_1=1$ the output is $P$ with positive
probability.

\emph{Necessity.} If a local support is deficient, the support
projection $\Pi$ satisfies the test, because $u=0$ and
$v=(\Tr\Pi-1)/(D-1)<1=|c|^2$. It remains to consider full local ranks.
Fix full-rank depolarized companions $Y$ with ordered fidelities above
$\tau$. By Lemma~\ref{lem:perfect-constraint} and
Lemma~\ref{lem:mp-factor}(c), each nonzero product Kraus operator either
factors as $T\otimes\bra u$ with $T\ket\psi=c\ket\psi$ and positive
spectator weight $\bra uY\ket u$, or annihilates $P\otimes I$. Suppose
no $T$ satisfies Eq.~\eqref{eq:mp-depol-ordered-test}, so that every
factorized term has $v\ge|c|^2$, with $u=0$ whenever equality holds. By
Lemma~\ref{lem:mp-factor}(b), an annihilating nonzero term has output
$(1-F)$ times a fixed positive operator on $\omega_F\otimes Y$, with a
strictly positive error weight. Universality bounds the total error by
$(1-F)$ times the total success weight. Divide this unnormalized
inequality by $1-F$ and let $F\to1^-$. The spectator-weighted sum of the
$v$ plus the error weights of the annihilating terms cannot exceed the
weighted sum of the $|c|^2$. Hence there are no annihilating terms, and
each factorized term has $v=|c|^2$ and $u=0$. Such a term multiplies
the target and error weights of $\omega_F$ by the same factor, so it
preserves the fidelity of every depolarized input~1, and
$\Fout=F_1$ on every promised tuple on which the branch succeeds.
\end{proof}

Full local rank alone gives the factorization into a filter and spectator
bras, but the fidelity inequality, $v\ge|c|^2$ with $u=0$, is guaranteed only
for maximally mixed marginals. In that case Lemma~\ref{lem:mp-factor}(d)
gives it for every $T$, so no filter qualifies, in agreement with
Corollary~\ref{cor:mp-isotropic}.

\emph{Target-preserving contraction filters.} Consider a product
$T=\bigotimes_aT_a$ of local contractions with
$T\ket\psi=c_0\ket\psi$ and $T^\dagger\ket\psi=\overline{c_0}\ket\psi$,
where $c_0\ne0$. Every party measures the two local outcomes with Kraus
operators $T_a$ and $(I-T_a^\dagger T_a)^{1/2}$, and success means that
everyone obtained the first outcome. Since both $T$ and its adjoint
preserve the target ray, $T\omega_0T^\dagger$ is supported on $Q\cH$, so
$u=0$. Relative to the transmission of the target, the transmission of
the uniform error is
\begin{equation}
 \beta=\frac{\Tr(T^\dagger T)/\alpha-1}{D-1},
 \qquad\alpha=|c_0|^2 ,
 \label{eq:mp-transmission}
\end{equation}
because $\Tr(TQT^\dagger)=\Tr(T^\dagger T)-\alpha$. Thus $v=\alpha\beta$,
and criterion~\eqref{eq:mp-depol-ordered-test} becomes $\beta<1$. On
$\omega_F$ the success probability and conditional fidelity are
\begin{equation}
 p_{\cE}(\omega_F)=\alpha\bigl[F+\beta(1-F)\bigr]
 \label{eq:mp-filter-success}
\end{equation}
and
\begin{equation}
 \Fout=\frac{F}{F+\beta(1-F)} .
 \label{eq:mp-filter-fidelity}
\end{equation}
Whenever $\beta<1$, applying this filter to the known best input strictly
improves every $0<F_1<1$, and at $F_1=1$ the output is perfect.

\emph{Fixed-excitation targets.} Take $m$ qubits and an arbitrary
normalized vector of fixed excitation number in a known local
basis~\cite{dicke1954coherence},
\begin{equation}
 \ket\psi=\sum_{x:\,|x|=w}a_x\ket x,\qquad 1\le w<m .
 \label{eq:mp-weight}
\end{equation}
The Dicke state has equal positive amplitudes, but arbitrary complex
amplitudes give the same calculation. Use the identical local
contraction
\begin{equation}
 T=\left[\frac{\diag(1,\sqrt u)}{\max\{1,\sqrt u\}}\right]^{\otimes m},
 \qquad u>0 .
\end{equation}
All strings of weight $w$ acquire the same amplitude, and $T$ is
diagonal and real, so $T^\dagger\ket\psi=\overline{c_0}\ket\psi$ as well.
Multiplying single-site traces gives
\begin{equation}
 \alpha=\frac{u^w}{\max\{1,u\}^m},
 \qquad
 \Tr(T^\dagger T)=\frac{(1+u)^m}{\max\{1,u\}^m},
\end{equation}
and hence
\begin{equation}
 \beta=\frac{(1+u)^m/u^w-1}{2^m-1}.
 \label{eq:mp-weight-filter}
\end{equation}
The logarithmic derivative of $(1+u)^m/u^w$ is $m/(1+u)-w/u$, which is
negative below $u=w/(m-w)$ and positive above it. Since $u=1$ gives
$\beta=1$, the minimum is strictly less than one exactly when
$w\ne m/2$, and its value is
\begin{equation}
 \min_{u>0}\beta=\frac{m^m/[w^w(m-w)^{m-w}]-1}{2^m-1}.
 \label{eq:mp-opt-weight}
\end{equation}
This proves strict ordered universality on the depolarized family for
every unbalanced Dicke or other fixed-excitation target. For
$\ket{W_3}=(\ket{100}+\ket{010}+\ket{001})/\sqrt3$~\cite{dur2000three}, whose
full-rank marginals are not maximally mixed, $u=1/2$ gives the filter
$T=\diag(1,2^{-1/2})^{\otimes3}$ with $\beta=23/28$, and
\begin{equation}
 \Fout=\frac{F}{F+23(1-F)/28}>F .
 \label{eq:w3-filter}
\end{equation}
This filter transmits the vacuum with probability one and the target with
probability $1/2$. On $FP+(1-F)\proj{000}$ its conditional fidelity is
therefore $F/(2-F)<F$ for $0<F<1$. Mixing the vacuum error with a
sufficiently small amount of $\omega_0$ makes the input positive definite and preserves
the strict loss by continuity, so it is a non-universality witness for this filter under promise~(a). An
isotropic-error guarantee thus cannot be extended merely by requiring
the actual noise to have full rank.

\subsection{\texorpdfstring{$W$}{W}-state constructions}

The following proposition states the $W$-state construction of
Sec.~\ref{sec:multipartite} and a second one for vacuum noise. The target is
$\ket{W_m}=m^{-1/2}\sum_a\ket{1_a}$, where $\ket{1_a}$ carries its single
excitation at party $a$, and both constructions work without
knowledge of the order.

\begin{proposition}[$W$-state constructions]
\label{prop:wstate}
\begin{enumerate}
\item[(i)] Let $n=2$, $m\ge5$, $T=\diag\bigl(1,(m-1)^{-1/2}\bigr)^{\otimes m}$,
and
\begin{equation}
 \beta=\frac{m^m(m-1)^{1-m}-1}{2^m-1} .
 \label{eq:wm-beta}
\end{equation}
A fair shared coin chooses one
input, the parties apply $T$ to it and project the other input onto
$\ket{0^m}$, and success is declared when every local test passes. On
$\omega_{F_1}\otimes\omega_{F_2}$ with $0<F_1,F_2<1$, the successful
odds are
\begin{equation}
 \frac{\Fout}{1-\Fout}
 =\frac1{2\beta}\left(\frac{F_1}{1-F_1}+\frac{F_2}{1-F_2}\right),
 \label{eq:wm-odds}
\end{equation}
and $\beta<1/2$, so $\Fout>\max\{F_1,F_2\}$. With exactly one perfect
input the branch outputs $P$ with positive probability; with two it
never succeeds.
\item[(ii)] Let $n=m$, and let every $\rho_i$ be supported on
$\operatorname{span}\{\ket{W_m},\ket{0^m}\}$ with $F_i>0$, coherences
allowed. Each party holds one qubit of every input. Let $\ket{e_j}$
be its local basis vector with a single excitation, located in input $j$,
and let each party apply
\begin{equation}
 A=\ket1\bra{e_1}+\frac1{\sqrt{m-1}}\ket0\sum_{j=2}^m\bra{e_j}.
 \label{eq:vacuum-filter}
\end{equation}
Then $A^{\otimes m}$ annihilates every product of target and vacuum
vectors that contains a vacuum, and
$A^{\otimes m}\ket{W_m}^{\otimes m}=a_m\ket{W_m}$ with
\begin{equation}
 a_m=\frac{(m-1)!}{[m(m-1)]^{(m-1)/2}} .
 \label{eq:vacuum-amplitude}
\end{equation}
The branch outputs exactly $W_m$ with probability $a_m^2\prod_iF_i$, for
any number of perfect inputs.
\end{enumerate}
\end{proposition}

Part~(i) instantiates the unordered depolarized criterion with
$K=T\otimes\bra{0^m}$; its success vanishes on doubly perfect tuples, as
Proposition~\ref{prop:two-perfect} requires. In part~(ii) every input
carries at most one excitation, whereas $A$ requires exactly one
excitation at each of the $m$ parties. A tuple containing a vacuum
carries at most $m-1$ excitations and is annihilated. In
$\ket{W_m}^{\otimes m}$ the surviving terms place the $m$ excitations at
distinct parties, and $A$ outputs $\ket1$ only at the party
holding the excitation of input~1. The error support is thus essential:
Theorem~\ref{thm:mp-unordered} excludes this behavior as soon as the
errors have full support. We prove part~(i) in this subsection and
part~(ii) in Appendix~\ref{app:wm-vacuum}.

\begin{proof}[Proof of Proposition~\ref{prop:wstate}(i)]
The parties can use the second input to decide whether the filtered first
input is retained, without knowing which input has the higher fidelity.
For the single-excitation target, $\ket{0^m}$ is a product vector
orthogonal to $\psi$. On $\omega_F$, the probability that every local
projection onto $\ket0$ succeeds is $(1-F)/(D-1)$. The filter $T$ of
Proposition~\ref{prop:wstate}(i) is the fixed-excitation filter with $w=1$
and $u=1/(m-1)$, so $\alpha=1/(m-1)$ and, by
Eq.~\eqref{eq:mp-weight-filter}, $\beta=[m^m(m-1)^{1-m}-1]/(2^m-1)$. In
input order the successful product operator is $K=T\otimes\bra{0^m}$. A
perfect first input is sent to the target ray, and a perfect second input
gives zero. Since $\bra{0^m}\omega_0\ket{0^m}=1/(D-1)$, the coefficients
of Eqs.~\eqref{eq:ai} and~\eqref{eq:b} are
\begin{equation}
 a_1=\frac{\alpha}{D-1},\qquad a_2=0,\qquad b=\frac{\alpha\beta}{D-1},
\end{equation}
and Eq.~\eqref{eq:mp-depol-unordered-test} becomes $\beta\le1/2$. A fair
shared coin exchanges the two roles. Independence gives the unnormalized
successful state
\begin{equation}
 \cE(\omega_{F_1}\otimes\omega_{F_2})
 =\frac{(1-F_2)T\omega_{F_1}T^\dagger+(1-F_1)T\omega_{F_2}T^\dagger}{2(D-1)} ,
 \label{eq:mp-two-filter}
\end{equation}
with success probability
\begin{equation}
 p_{\cE}=\frac{\alpha}{2(D-1)}
 \bigl[F_1(1-F_2)+F_2(1-F_1)+2\beta(1-F_1)(1-F_2)\bigr].
\end{equation}
Separating the target and error weights by
Eq.~\eqref{eq:mp-filter-fidelity} yields Eq.~\eqref{eq:wm-odds} for
$0<F_1,F_2<1$. For $\beta\le1/2$ the right side strictly exceeds both
input odds. If instead $\beta>1/2$, fixing $F_2$ and letting $F_1\to1^-$
shows that the coefficient of the divergent odds is below one, so such tuples would be
non-universality witnesses.

It remains to show $\beta<1/2$ for $m\ge5$, which is equivalent to
\begin{equation}
 \frac{m^m}{(m-1)^{m-1}}<\frac{2^m+1}{2}.
 \label{eq:mp-weight-condition}
\end{equation}
The binomial series gives $(1+1/N)^N<\sum_{j\ge0}1/j!<3$, so
$m^m/(m-1)^{m-1}=m[1+1/(m-1)]^{m-1}<3m$. Moreover $3m<2^{m-1}$ for
$m=5$, and the inequality persists when $m$ increases by one because
$3(m+1)<2\cdot3m$. Since $2^{m-1}<(2^m+1)/2$, this proves
Eq.~\eqref{eq:mp-weight-condition}. The same filter fixes every
single-excitation vector $\sum_ac_a\ket{1_a}$ with arbitrary complex
amplitudes, so the construction applies to all of them. When every
$c_a\ne0$, each nontrivial bipartition has Schmidt rank two, since the
excitation lies on one side or the other with probabilities in $(0,1)$
and these alternatives are orthogonal on both sides. These are
genuinely multipartite examples. With exactly one perfect input the
surviving term sends it to $P$ with probability
$\alpha(1-F)/[2(D-1)]>0$, where $F<1$ is the other fidelity; with two
perfect inputs both product tests have zero probability.
\end{proof}

\subsection{Exact purification of \texorpdfstring{$W_m$}{W\_m} with vacuum noise}
\label{app:wm-vacuum}

\begin{proof}[Proof of Proposition~\ref{prop:wstate}(ii)]
Party $a$ holds the $a$th qubit of each of the $m$ inputs, so its
local register is $(\mathbb C^2)^{\otimes m}$, indexed by inputs. The
bra $\bra{e_j}$ has exactly one excitation, so $A$ annihilates every
local basis vector whose excitation number differs from one. We first
evaluate $A^{\otimes m}$ on the products
$\ket{\chi_1}\otimes\cdots\otimes\ket{\chi_m}$ with each
$\ket{\chi_i}\in\{\ket{W_m},\ket{0^m}\}$. Expanding every target factor as
$m^{-1/2}\sum_a\ket{1_a}$ assigns to each target factor $i$ a party
$a_i$ that holds its excitation. The total number of excitations equals
the number of target factors. If some factor is the vacuum, this number
is at most $m-1$, so some party holds no excitation, and $A$
annihilates the term. Every product containing a vacuum is therefore
annihilated.

For the all-target product, a term survives only if every party
holds exactly one excitation. The assignment $i\mapsto a_i$ is then a
permutation $\sigma$ of the parties, and party $a$ holds the
excitation of factor $\sigma^{-1}(a)$ in its local vector
$\ket{e_{\sigma^{-1}(a)}}$. By Eq.~\eqref{eq:vacuum-filter}, $A$ maps this
vector to $\ket1$ if $\sigma^{-1}(a)=1$, that is, if $a=\sigma(1)$, and to
$(m-1)^{-1/2}\ket0$ otherwise. Each permutation therefore contributes
$(m-1)^{-(m-1)/2}\ket{1_{\sigma(1)}}$, and for each party $a$
exactly $(m-1)!$ permutations have $\sigma(1)=a$. Hence
\begin{align}
 A^{\otimes m}\ket{W_m}^{\otimes m}
 &=m^{-m/2}(m-1)^{-(m-1)/2}\sum_\sigma\ket{1_{\sigma(1)}}\nonumber\\
 &=m^{-m/2}(m-1)^{-(m-1)/2}(m-1)!\sum_a\ket{1_a}\nonumber\\
 &=a_m\ket{W_m},
\end{align}
where the last step uses $\sum_a\ket{1_a}=\sqrt m\,\ket{W_m}$ and $a_m$ is
given by Eq.~\eqref{eq:vacuum-amplitude}; for example $a_3=1/3$.

Now let every $\rho_i$ be supported on
$\operatorname{span}\{\ket{W_m},\ket{0^m}\}$, with arbitrary coherences.
Expanding $X=\bigotimes_i\rho_i$ in products of these two vectors, every
ket or bra containing a vacuum is annihilated, so
\begin{equation}
 A^{\otimes m}X(A^{\otimes m})^\dagger
 =\bra{W_m}^{\otimes m}X\ket{W_m}^{\otimes m}\,a_m^2P
 =a_m^2\prod_iF_i\,P .
\end{equation}
The output is exactly $P$, with probability $a_m^2\prod_iF_i>0$, for any
number of perfect inputs and without knowledge of the order. Finally,
$AA^\dagger=I$, so $A$ is a contraction. Each party measures the
two-outcome instrument with Kraus operators $A$ and
$(I-A^\dagger A)^{1/2}$, and success means that every party obtains
the first outcome. The construction uses exactly $m$ inputs, one
excitation per party, and relies on the specified error support:
errors that carry an excitation, such as other single-excitation
vectors, can pass the filter and lower the output fidelity.
\end{proof}

\section{Catalysts}
\label{app:catalytic}

\subsection{Setting and linear combinations of promised inputs}
\label{app:cat-span}

The catalyst is a fixed finite-dimensional state $\eta$ on
$C=C_1\cdots C_m$, prepared independently of the inputs. Each party
acts jointly on its share of $\eta$ and on its registers of the inputs.
The success branch is a SEP map $\Lambda_s$ with
product Kraus operators $K_\mu$, CP-TNI on the entire enlarged input
space. Its effective map $\cE_\eta(X)=\Tr_C\Lambda_s(X\otimes\eta)$ is
CP-TNI, but entanglement in $\eta$ prevents one from concluding directly
that it is SEP. Exact preservation on success is Eq.~\eqref{eq:exact-return}.
Marginal preservation on success is the weaker identity
\begin{equation}
 \Tr_{\rm out}\Lambda_s(X\otimes\eta)=\bigl[\Tr\Lambda_s(X\otimes\eta)\bigr]\eta .
 \label{eq:cat-marginal}
\end{equation}
Both are linear identities in the unnormalized input $X$. They are
meaningful even when the success vanishes, because positivity then makes
the whole joint output zero. If $\eta$ is separable, no preservation
condition is needed: preparing $\eta$ is SEP, so $\cE_\eta$ is SEP.

\begin{lemma}[Linear combinations of promised inputs]
\label{lem:cat-span}
For any pure target and $0\le\tau<1$, products of positive-definite
states with $1>F_1>\cdots>F_n>\tau$ span the space of all operators on
the inputs. Products of states of family~(b) in the same region span the
tensor product of the single-input spaces of operators
commuting with $P$, and depolarized products span the tensor product of
$\operatorname{span}\{P,Q\}$. In each case the maximally mixed input $\nu$
is a linear combination of these products. The same holds for weakly ordered or
unordered promises and for any higher threshold below one.
\end{lemma}

\begin{proof}
Choose disjoint open fidelity intervals $I_1,\ldots,I_n$ inside
$(\tau,1)$ such that every element of $I_i$ exceeds every element of
$I_{i+1}$. In each interval a full-rank $\omega_f$ admits all
sufficiently small traceless Hermitian perturbations, restricted to
operators commuting with $P$ when required, without leaving the family
or the interval. Their differences span every allowed traceless
direction, and $\omega_f$ itself supplies a trace-one direction. For
depolarized states, two different fidelities $a\ne b$ in one interval
already span $P$ and $Q$, because the coefficient vectors $(a,1-a)$ and
$(b,1-b)$ relative to $P$ and $\omega_0$ have determinant $a-b\ne0$.
Choices in distinct inputs are independent, so their tensor products
span the asserted spaces, and every product respects the strict order.
In each input $I=P+Q$ lies in the span, so $\nu$ does too.
\end{proof}

A linear preservation identity assumed on the promise therefore holds on all
linear combinations of promised inputs. Lemma~\ref{lem:cat-span} is used
only to extend such identities;
fidelity inequalities are imposed only on promised states.

\subsection{Proof of Lemma~\ref{lem:removal}}
\label{app:removal-proof}

\begin{proof}
We compare the normalized successful data of the catalytic protocol with
those obtainable by ordinary SEP maps. If they differed from all of
them, a finite experiment with separable preparations and a product
measurement could assign the catalytic protocol a strictly higher mean
score. We show that exact preservation of a finite catalyst precludes this
advantage.

\emph{Tests.} Let $\cV$ be the space of all linear combinations of
promised inputs. We first choose tests that determine a map on $\cV$. The
maximally mixed state is an interior point of the fully separable states
in the trace-one Hermitian slice. To see this, take a traceless
Hermitian basis at each party, and include the local normalized
identity plus and minus a sufficiently small multiple of every basis
element, using the identity alone in dimension one. These local states
average to the local identity state and span the local Hermitian space.
Their products affinely span the joint trace-one slice, and their uniform
average is $\nu$. A supporting hyperplane through that average would
contain all the products, hence the entire slice. Thus small
perturbations of $\nu$ in every direction remain fully separable. Every
$X\in\cV$ satisfies $X-\Tr(X)\nu\in\cV$, so $\cV$ is spanned by $\nu$
and its traceless part. Using a Hermitian basis of that traceless part, we choose
fully separable densities $X_j\in\cV$ spanning $\cV$, with probabilities
$\pi_j>0$ and mean $\sum_j\pi_jX_j=\nu$; if $\cV$ is one-dimensional,
take $X_1=\nu$. We also choose a product informationally complete output
measurement with effects $E_z$, $\sum_zE_z=I$. For instance, the local
plus and minus states just described, scaled to sum to the identity,
form such a local measurement, and a party with a one-dimensional space uses
its single identity effect.

\emph{Separation.} Write $p=\Tr\cE_\eta(\nu)$. Since $\cE_\eta\ne0$ and
$X\le\lambda_{\max}(X)D^n\nu$ for every $X\ge0$, $p>0$. The normalized data of
the catalytic protocol are the probabilities
$q_{jz}=\pi_j\Tr[E_z\cE_\eta(X_j)]/p$, which sum to one. For ordinary SEP
CP maps $\cG$ normalized by $\Tr\cG(\nu)=1$, the analogous data form a
compact convex set. Indeed, their fully separable Choi operators have
fixed trace, and the data depend linearly on the Choi operator.
Membership of $q$ in this set would give agreement of the normalized
maps on $\cV$, by tomography and the spanning property, which is the
claim. Suppose membership fails. Strict separation from a compact convex
set supplies real scores $w_{jz}$. All data vectors sum to one, so we
can shift and rescale the scores into $[0,1]$. Let $s_\eta$ be the
catalytic mean score and $s_0$ the largest mean score of an ordinary
normalized SEP map. Then
\begin{equation}
 0\le s_0<s_\eta\le1 .
 \label{eq:mp-separation}
\end{equation}

\emph{Bookkeeping maps.} The following maps act on a catalyst operator
$Z$ and keep the catalyst registers:
\begin{equation}
 \mathcal S_\mu(Z)=\Tr_{\rm out}\bigl[K_\mu(\nu\otimes Z)K_\mu^\dagger\bigr]
 \label{eq:mp-score-S}
\end{equation}
and
\begin{equation}
 \cA_\mu(Z)=\sum_{j,z}\pi_jw_{jz}\Tr_{\rm out}\Bigl[(\sqrt{E_z}\otimes I)
 K_\mu(X_j\otimes Z)K_\mu^\dagger(\sqrt{E_z}\otimes I)\Bigr].
 \label{eq:mp-score-A}
\end{equation}
The map $\mathcal S_\mu$ is a tensor product of local CP maps, because
$\nu$ is a product across the parties. The map $\cA_\mu$ is a SEP CP
map, because each $X_j$ is a mixture of product preparations, each $E_z$
is a product effect, and the scores are nonnegative. Exact preservation gives
\begin{equation}
 \sum_\mu\mathcal S_\mu(\eta)=p\,\eta
 \label{eq:mp-stationary-S}
\end{equation}
and
\begin{equation}
 \sum_\mu\cA_\mu(\eta)=p\,s_\eta\,\eta .
 \label{eq:mp-stationary-A}
\end{equation}

\emph{Separable catalysts.} Let $Z$ be a fully separable positive
operator and $W$ a positive product operator on the catalyst. Inserting
$Z$, applying $K_\mu$, and postselecting the catalyst on $W$ defines an
ordinary SEP system map, whose score is $\Tr[W\cA_\mu(Z)]$ and whose
normalization is $\Tr[W\mathcal S_\mu(Z)]$. The definition of $s_0$
therefore gives
\begin{equation}
 \Tr[W\cA_\mu(Z)]\le s_0\Tr[W\mathcal S_\mu(Z)] .
 \label{eq:mp-score-bound}
\end{equation}
If the right side vanishes, the ordinary map vanishes because $\nu$ is
full rank, and the inequality still holds.

\emph{Separable majorants.} It remains to apply this bound to the
possibly entangled $\eta$. For $W\ge0$, let $h(W)$ be the infimum of
$\Tr(WZ)$ over fully separable $Z\ge\eta$, and define
\begin{equation}
 L=\sup_{W=\bigotimes_bW_b,\ W_b>0}\frac{h(W)}{\Tr(W\eta)} .
\end{equation}
This number lies between one and the catalyst dimension. Indeed,
$Z\ge\eta$ gives $h(W)\ge\Tr(W\eta)$. For an invertible product $W$,
$W^{1/2}\eta W^{1/2}\le\Tr(W\eta)I$, so the product majorant
$Z=\Tr(W\eta)W^{-1}$ gives $h(W)\le\Tr(W\eta)\dim C$. For a singular
positive product $W$, replacing each factor by $W_b+\epsilon I$ and using
monotonicity of $h$ gives $h(W)\le L\Tr(W\eta)$ as well.

\emph{Contradiction.} Choose independently for each $\mu$ a fully
separable majorant $Z_\mu\ge\eta$. The operator
$\sum_\mu\cA_\mu(Z_\mu)/(ps_\eta)$ is fully separable, and it dominates
$\eta$ by positivity of $\cA_\mu$ and Eq.~\eqref{eq:mp-stationary-A}.
Applying the definition of $h(W)$ and then
Eq.~\eqref{eq:mp-score-bound}, and taking the independent infima, gives
\begin{align}
 p\,s_\eta\,h(W)
 &\le s_0\sum_\mu h\bigl(\mathcal S_\mu^\dagger(W)\bigr)\nonumber\\
 &\le s_0L\sum_\mu\Tr[W\mathcal S_\mu(\eta)]
 =p\,s_0L\Tr(W\eta).
\end{align}
The second line holds because each $\mathcal S_\mu^\dagger$ maps a
product $W$ to a positive product operator, and the final equality is
Eq.~\eqref{eq:mp-stationary-S}. Taking the supremum over positive-definite
product $W$ gives $s_\eta L\le s_0L$, which contradicts
Eq.~\eqref{eq:mp-separation}. The normalized data therefore have an
ordinary SEP realization $\cG$, and $\cE_\eta=p\,\cG$ on $\cV$. If $\cV$
is the whole input space, $\cE_\eta$ itself is SEP, because the SEP cone
is closed under positive scaling. A sufficiently small positive multiple
of $\cG$ is trace nonincreasing, and by the scaling argument of
Appendix~\ref{app:choi} it is the success branch of an LOCC instrument.
Using it in place of $\cG$ only changes $p$.
\end{proof}

\subsection{Scope of Theorem~\ref{thm:catalyst}}
\label{app:transfer-proof}

By the same argument, Corollary~\ref{cor:mp-isotropic} and
Propositions~\ref{prop:two-perfect}, \ref{prop:unordered-criterion}, and
\ref{prop:ordered-criterion} hold unchanged on the depolarized promise
when a catalyst is exactly preserved on success. Positive results remain
valid as well, because a catalyst can be left untouched.

All these conclusions concern promised inputs, because
Lemma~\ref{lem:removal} relates $\cE_\eta$ to a branch without a catalyst
only on their linear combinations. If the promise allows arbitrary
independent states, every operator is such a combination. Then $\cE_\eta$
itself is SEP, and the explicit forms~\eqref{eq:rigid-action-main}
and~\eqref{eq:mp-ordered-mixture} of universal branches with known best
input hold on every independent input. If exact preservation is assumed
only on depolarized or isotropic products, we do not infer the structure of
the untwirled effective map on other inputs.

\subsection{Other preservation conditions}
\label{app:cat-other}

\emph{A pure catalyst preserved in marginal.} Suppose $\eta=\proj\chi$ and
its marginal is preserved on success for even one full-rank system input
$X_*$. Let $V\ket v=\ket v\otimes\ket\chi$ and
$\Pi_\chi=I_{\rm out}\otimes(I_C-\eta)$. Applying
Eq.~\eqref{eq:kraus-support} to the enlarged Kraus operators gives
\begin{equation}
 0=\sum_\mu\|\Pi_\chi K_\mu VX_*^{1/2}\|_2^2 .
\end{equation}
Invertibility of $X_*^{1/2}$ gives $\Pi_\chi K_\mu V=0$ for each $\mu$, so
every $K_\mu V$ maps into $\cH_{\rm out}\otimes\mathbb C\ket\chi$. The
joint map then satisfies Eq.~\eqref{eq:exact-return} on the whole input
operator space, and Lemma~\ref{lem:removal} makes the effective map SEP.
The identically zero effective map is SEP as well. This also covers pure
catalysts on an isotropic-only promise, which contains one full-rank
input. A mixed catalyst cannot be treated component by component: preservation
of the mixture does not imply preservation of its pure components or of a
purification.

\emph{Unconditional marginal preservation by a complete instrument.} A complete
SEP instrument $\{\Lambda_y\}_y$ can preserve the catalyst marginal after
averaging over all outcomes, in the homogeneous form
\begin{equation}
 \sum_y\Tr_{\rm out}\Lambda_y(X\otimes\eta)=(\Tr X)\,\eta .
 \label{eq:cat-complete}
\end{equation}
Group the internal outcomes into success and failure, append fixed local
dummy outputs so that both outcomes share output spaces, and record the
announced outcome in identical local classical flags. This yields a
trace-preserving SEP channel $\cG(Z)=\sum_y\Lambda_y(Z)\otimes\proj
y^{\otimes m}$. Lemma~\ref{lem:cat-span} extends Eq.~\eqref{eq:cat-complete}
from the promised inputs to their linear combinations, and we use it only at
$\nu$.

\begin{proposition}[Complete instrument]
\label{prop:cat-complete}
If the flagged channel $\cG$ preserves the catalyst marginal at $\nu$, then
its effective channel $X\mapsto\Tr_C\cG(X\otimes\eta)$ is SEP, and so is
the effective success branch.
\end{proposition}

\begin{proof}
Each party prepares a normalized maximally entangled state between
its own inputs and a private reference; these preparations are products
across the parties. Apply $\cG$ once and call the resulting state
$\rho_{BC}$, where $C$ is the catalyst and $B$ comprises the references,
system outputs, and flags. Discarding the references first leaves the
input $\nu$, so $\rho_C=\eta$, and by the Choi correspondence $\rho_B$ is
the normalized Choi state of the effective flagged channel. Let
$E_R(\rho)=\inf_\zeta D(\rho\Vert\zeta)$, where $\zeta$ ranges over fully
separable states and $D$ is the quantum relative
entropy~\cite{vedral1997quantifying}. Data processing gives
$E_R(\rho_{BC})\le E_R(\eta)$, because any fully separable comparison
state for $\eta$ can undergo the same local preparations and SEP channel.
Conversely, measure $B$ with an informationally complete product
measurement, and write $p_z$ and $q_z$ for the outcome probabilities on
$\rho_B$ and $\zeta_B$, for any fully separable $\zeta_{BC}$. For
$q_z>0$ each conditional state $\zeta_{C|z}$ is fully separable, since
one product measurement outcome and discarding $B$ preserve full
separability. Data processing followed by the relative-entropy identity
for classical outcome registers gives
\begin{align}
 D(\rho_{BC}\Vert\zeta_{BC})
 &\ge D(p\Vert q)+\sum_zp_zD(\rho_{C|z}\Vert\zeta_{C|z})\nonumber\\
 &\ge D(p\Vert q)+E_R(\eta).
 \label{eq:flagged-relative-entropy}
\end{align}
If $p_z>0=q_z$ for some $z$, the bound is infinite. Otherwise the last
step uses $\sum_zp_z\rho_{C|z}=\eta$ and convexity of $E_R$, which
follows by mixing separable comparison states and applying joint
convexity of the relative entropy. If $\rho_B$ were not fully separable,
informational completeness would place $p$ outside the compact set of
outcome distributions of fully separable states, and the infimum of
$D(p\Vert q)$ on that set would be strictly positive by lower
semicontinuity. Taking the infimum in
Eq.~\eqref{eq:flagged-relative-entropy} would then contradict
$E_R(\rho_{BC})\le E_R(\eta)$. Thus $\rho_B$ is fully separable. Projecting
its local flags onto success and dropping the flags gives a SEP effective
success branch. The argument allows correlations with $C$ and uses trace
preservation before conditioning.
\end{proof}

\subsection{Marginal preservation on success alone: a counterexample}
\label{app:cat-counterexample}

We give a complete LOCC construction showing that marginal preservation on
success, Eq.~\eqref{eq:cat-marginal}, cannot replace exact preservation in
Theorem~\ref{thm:catalyst} for one output and a mixed catalyst. Choose
$0<\lambda<1$. Let each party's share of the catalyst consist of a
flag qubit and a resource register isomorphic to $\cH_a$, and let
$\ket{e}$ be a fixed product vector of the resource registers. Set
\begin{equation}
 \eta_H=\proj{1\cdots1}_{\rm flags}\otimes P,
 \qquad
 \eta_L=\proj{0\cdots0}_{\rm flags}\otimes\proj{e},
 \label{eq:cat-counter-parts}
\end{equation}
and
\begin{equation}
 \eta=\lambda\eta_H+(1-\lambda)\eta_L .
 \label{eq:cat-counter-catalyst}
\end{equation}
The parties measure their flags locally and broadcast the outcomes.
In the catalyst only the matched outcomes $H=(1,\ldots,1)$ and
$L=(0,\ldots,0)$ occur. Declare failure on $L$ and success on $H$, so
that the success probability is the constant $\lambda$. Unmatched flag
outcomes, which occur only on other physical catalyst inputs, are also
assigned to failure, which defines a complete instrument on the full
Hilbert space.

Discard every noisy input except the known best input $\rho_1$.
Conditional on $H$, use shared randomness. With probability $\lambda$,
output $\rho_1$ and leave the catalyst in $\eta_H$. With probability
$1-\lambda$, swap the resource copy of the target into the output by
local swaps, discard the noisy input, and reset the resource and flags to
$\eta_L$. Forget the internal random choice and announce only success.
All these steps are LOCC. The normalized joint state conditional on the
announced success is
\begin{equation}
 W_s=\lambda\rho_1\otimes\eta_H+(1-\lambda)P\otimes\eta_L .
 \label{eq:cat-counter-joint}
\end{equation}
Its catalyst marginal is $\Tr_{\rm out}W_s=\eta$, and its output
marginal is $\lambda\rho_1+(1-\lambda)P$, so
\begin{equation}
 \Fout=\lambda F_1+1-\lambda
 \label{eq:cat-counter-fidelity}
\end{equation}
and $\Fout-F_1=(1-\lambda)(1-F_1)$. This proves ordered universality for
every threshold $\tau<1$, with strict improvement whenever $F_1<1$, even
for arbitrary non-isotropic $\rho_1$. For $F_1=1$ the output fidelity
remains one. The example satisfies exactly the success-only marginal
preservation condition.

It does not satisfy the stronger conditions. Direct subtraction gives
\begin{equation}
 W_s-(\Tr_CW_s)\otimes\eta=\lambda(1-\lambda)(\rho_1-P)\otimes(\eta_H-\eta_L),
 \label{eq:cat-counter-correlation}
\end{equation}
so the joint state is correlated whenever $\rho_1\ne P$. On failure the
catalyst is $\eta_L$, so the unconditional final catalyst
$\lambda\eta+(1-\lambda)\eta_L$ differs from $\eta$. Preservation conditional
on every finer transcript would also fail, since neither internal random
choice preserves the mixture $\eta$ on its own. The example uses the
position of the best input, but Appendix~\ref{app:cat-unordered} removes
this requirement. Neither construction extends to several outputs, which
Theorem~\ref{thm:multiple-strong} excludes. Finally, the example needs an entangled resource, because a
separable $\eta$ always gives a SEP effective map.

\subsection{Marginal preservation on success with an unknown best input}
\label{app:cat-unordered}

The construction of Appendix~\ref{app:cat-counterexample} extends to an
unknown best input. Instead of keeping input~1, the parties keep a randomly
chosen input after testing all the others by local measurements that never
accept the target. As in Proposition~\ref{prop:wstate}(i), success thus
reveals that the tested inputs were faulty. The test relies on the following
lemma.

\begin{lemma}[Product vectors orthogonal to a pure state]
\label{lem:product-complement}
For every target $\psi$, the subspace $Q\cH$ is spanned by $D-1$ product
vectors.
\end{lemma}

\begin{proof}
Choose local orthonormal bases, labeled so that
$c_0=\braket{\psi}{0,\ldots,0}\ne0$. For each multi-index
$\boldsymbol\alpha=(\alpha_1,\ldots,\alpha_m)\ne\boldsymbol0$, let
$\ket{w_{\boldsymbol\alpha}(t)}$ be the product vector whose factor is
$\ket{\alpha_a}+t\ket0$ at every party $a$ with $\alpha_a\ne0$ and $\ket0$ at
every other party. The overlap $\braket{\psi}{w_{\boldsymbol\alpha}(t)}$ is a
polynomial in $t$ whose degree is the number of nonzero entries of
$\boldsymbol\alpha$ and whose leading coefficient is $c_0$. It therefore has a
complex root $t_{\boldsymbol\alpha}$, and
$\ket{w_{\boldsymbol\alpha}}=\ket{w_{\boldsymbol\alpha}(t_{\boldsymbol\alpha})}$
is orthogonal to $\psi$. Its coefficient on $\ket{\boldsymbol\alpha}$ is one,
and every other basis vector in its expansion has fewer nonzero entries.
Order the multi-indices by their number of nonzero entries. The coefficients
of the $D-1$ vectors $\ket{w_{\boldsymbol\alpha}}$ on the basis vectors
$\ket{\boldsymbol\beta}$ with $\boldsymbol\beta\ne\boldsymbol0$ then form a
triangular matrix with unit diagonal. The vectors are thus linearly
independent and span the $(D-1)$-dimensional space $Q\cH$.
\end{proof}

Let $\ket{v_{\boldsymbol\alpha}}$ be these vectors after normalization. In
the test, the parties choose $\boldsymbol\alpha\ne\boldsymbol0$ uniformly by
shared randomness, each party measures the projector onto its factor of
$\ket{v_{\boldsymbol\alpha}}$, and the test accepts if every party obtains
that outcome. The tested input is then discarded. The acceptance effect
\begin{equation}
 R=\frac1{D-1}\sum_{\boldsymbol\alpha\ne\boldsymbol0}\proj{v_{\boldsymbol\alpha}}
 \label{eq:cat-test}
\end{equation}
annihilates $\psi$ and, by Lemma~\ref{lem:product-complement}, is positive
definite on $Q\cH$. Let $c_1$ and $c_2$ be its smallest and largest
eigenvalues there, so that $0<c_1\le c_2\le1$ and $c_1Q\le R\le c_2Q$. Input
$i$ then passes the test with probability $q_i=\Tr(R\rho_i)$, and
\begin{equation}
 c_1(1-F_i)\le q_i\le c_2(1-F_i).
 \label{eq:cat-test-bounds}
\end{equation}
The construction below uses only these bounds, so any LOCC test whose
acceptance effect satisfies them can replace this one.

\begin{proposition}[Unknown best input with marginal preservation on success]
\label{prop:cat-unordered}
Let $\psi$ be entangled and $n\ge2$. There are a finite mixed catalyst $\eta$
and an LOCC success branch $\Lambda_s$ that satisfy
Eq.~\eqref{eq:cat-marginal} for every input operator $X$ and have the
following properties on every product input:
\begin{enumerate}
\item[(i)] If every $F_i<1$, success has positive probability and
\begin{equation}
 1-\Fout\le\Bigl(\sum_{i=1}^n\frac1{1-F_i}\Bigr)^{-1}<1-\max_iF_i .
 \label{eq:cat-unordered-bound}
\end{equation}
\item[(ii)] If exactly one $F_i=1$, success has positive probability and
$\Fout=1$.
\item[(iii)] If two or more $F_i=1$, success has zero probability.
\end{enumerate}
The branch uses no order information, so it is universal and nontrivial on
every promise with unknown best input.
\end{proposition}

\begin{proof}
Let $\cG$ be the LOCC branch without a catalyst that chooses $i$ uniformly,
tests every other input, and keeps input~$i$ as the provisional output if all
$n-1$ tests accept. On a product input $X=\bigotimes_i\rho_i$,
\begin{equation}
 \cG(X)=\frac1n\sum_{i=1}^n\rho_i\prod_{j\ne i}q_j .
 \label{eq:cat-select}
\end{equation}
Take the catalyst of Eqs.~\eqref{eq:cat-counter-parts}
and~\eqref{eq:cat-counter-catalyst} with $\lambda=c_1/(nc_2)$. The parties
measure the flags and declare failure unless they find $H$, then apply $\cG$
and declare failure if it fails. Otherwise, with probability $\lambda$ they
keep the provisional output and leave the catalyst in $\eta_H$, and with
probability $1-\lambda$ they discard the provisional output, swap the
resource copy of the target into the output, and reset the catalyst to
$\eta_L$. After all internal outcomes are forgotten, every input operator $X$
gives
\begin{equation}
 \Lambda_s(X\otimes\eta)=\lambda^2\cG(X)\otimes\eta_H
 +\lambda(1-\lambda)\Tr[\cG(X)]\,P\otimes\eta_L ,
 \label{eq:cat-unordered-joint}
\end{equation}
whose catalyst marginal is $\lambda\Tr[\cG(X)]\,\eta$. This is
Eq.~\eqref{eq:cat-marginal}, with success probability $\lambda\Tr\cG(X)$.

(i) Every $q_i$ is positive, so success has positive probability. The output
is $\lambda\sigma+(1-\lambda)P$, where $\sigma=\cG(X)/\Tr\cG(X)$ has
\begin{equation}
 1-\Tr(P\sigma)=\frac{\sum_i(1-F_i)/q_i}{\sum_i1/q_i}.
\end{equation}
By Eq.~\eqref{eq:cat-test-bounds}, the numerator is at most $n/c_1$ and the
denominator at least $c_2^{-1}\sum_i(1-F_i)^{-1}$. Multiplying by $\lambda$
gives the first inequality in Eq.~\eqref{eq:cat-unordered-bound}, and $n\ge2$
gives the second.
(ii) If only $\rho_k=P$, then only $q_k$ vanishes, so only the term $i=k$ of
Eq.~\eqref{eq:cat-select} survives, and it is nonzero. Hence $\sigma=P$.
(iii) If two inputs are perfect, every term of Eq.~\eqref{eq:cat-select}
contains a factor $q_j=0$.
\end{proof}

With the odds $o_i=F_i/(1-F_i)$, Eq.~\eqref{eq:cat-unordered-bound} states
that the output odds are at least $\sum_io_i+n-1$. For $\psi=\Phi_2$, a test
in which both parties measure the same uniformly random Pauli observable and
accept opposite outcomes for $\sigma_x$ and $\sigma_z$ and equal outcomes for
$\sigma_y$ has $R=2Q/3$. Then $\lambda=1/n$, the first inequality in
Eq.~\eqref{eq:cat-unordered-bound} is an equality, and for two inputs the
success probability is $(2-F_1-F_2)/6$.

As in Appendix~\ref{app:cat-counterexample}, the output is correlated with
the returned catalyst, and failure does not restore $\eta$. These
correlations matter when the catalyst is reused. If a second run on fresh
inputs also succeeds, the first output is left in the state $\sigma$, whose
fidelity can be below $\max_iF_i$. The two runs then form a SEP branch with
two outputs and a catalyst preserved in marginal on success, and
Theorem~\ref{thm:multiple-strong} shows that no such branch is universal.

\section{Several outputs with marginal catalyst preservation}
\label{app:multiple}

Let $P_k=P^{\otimes k}$ on the $k$ outputs. The successful system
state can be correlated across these outputs and with a catalyst. We
prove the following strengthening of Theorem~\ref{thm:multiple}. It
shows that the several-output no-go does not need exact preservation: a
catalyst whose marginal is preserved on success does not help.

\begin{theorem}[Several outputs, strengthened]
\label{thm:multiple-strong}
Let $\psi$ be entangled, $n\ge2$, $k\ge2$, and $0\le\tau<1$. Let $\eta$
be a finite, possibly mixed and entangled catalyst, or none, and let
$\Lambda_s$ be a SEP success branch whose catalyst marginal is preserved on
success, Eq.~\eqref{eq:cat-marginal}, on every promised input. Then
$\Lambda_s$ cannot satisfy $\Feff\ge\max_iF_i$ with positive success on
all strictly noisy, ordered, globally depolarized inputs above $\tau$.
The same holds for unconditional marginal preservation by a complete SEP
instrument.
\end{theorem}

\begin{proof}
Choose a bipartition across which $\psi$ has Schmidt rank $r\ge2$, and
write $s=\SN(\eta)$ on that bipartition, with $s=1$ if there is no
catalyst. A product Kraus operator over all parties is a product
across this bipartition, so Lemma~\ref{lem:schmidt}(a) applies. For any
$j\ge1$, Lemma~\ref{lem:schmidt}(b) gives
\begin{equation}
 \SN(P^{\otimes j}\otimes\eta)=r^js ,
 \label{eq:mp-sn-pure}
\end{equation}
and adjoining maximally mixed registers leaves Schmidt numbers unchanged
by Lemma~\ref{lem:schmidt}(c).

The preservation identity~\eqref{eq:cat-marginal} is linear, so by
Lemma~\ref{lem:cat-span} it holds on the span of all products of $P$
and $\omega_0$. This span contains every product with $I=P+(D-1)\omega_0$
in any slot, in particular $P\otimes\nu_{n-1}$ and $\nu_n$, where
$\nu_j$ is the maximally mixed state of $j$ inputs. A positive joint
output whose system support lies in the ray of $P_k$ has the form
$P_k\otimes Z$ with $Z\ge0$. If Eq.~\eqref{eq:cat-marginal} holds at the
corresponding input, it is a nonnegative multiple of $P_k\otimes\eta$.

Fix strictly ordered full-rank companions
$Y=\omega_{F_2}\otimes\cdots\otimes\omega_{F_n}$ above $\tau$, and put
$X_x=\omega_x\otimes Y$ with $F_2<x<1$ and
$L_x=\Lambda_s(X_x\otimes\eta)$. The fidelity requirement gives an
inequality of unnormalized weights,
\begin{equation}
 0\le\Tr\bigl[((I-P_k)\otimes I)L_x\bigr]\le(1-x^k)\Tr L_x\le1-x^k .
 \label{eq:mp-many-limit}
\end{equation}
The operator $L_x$ is affine in $x$, so the left side tends to its
value at $L_1=\Lambda_s(P\otimes Y\otimes\eta)$, which therefore vanishes.
A positive operator with zero weight on an orthogonal projector is
supported in its kernel, so $L_1$ has system support in the ray of
$P_k$. Since $P\otimes Y$ lies in the span, $L_1=a\,P_k\otimes\eta$ for
some $a\ge0$.

\emph{Case $a>0$.} Since $Y>0$, there are constants $0<y_1\le y_2$ with
$y_1\nu_{n-1}\le Y\le y_2\nu_{n-1}$. Tensoring with $P\otimes\eta$ and
applying the positive map $\Lambda_s$ gives
\begin{equation}
 y_1\Lambda_s(P\otimes\nu_{n-1}\otimes\eta)\le L_1\le
 y_2\Lambda_s(P\otimes\nu_{n-1}\otimes\eta).
\end{equation}
Hence $\Lambda_s(P\otimes\nu_{n-1}\otimes\eta)$ has the same support as
$L_1$ and is nonzero. Because $P\otimes\nu_{n-1}$ lies in the span, the
preservation identity holds there, and the output is a positive multiple of
$P_k\otimes\eta$. The input has Schmidt number $rs$ and the output
$r^ks$, by Eq.~\eqref{eq:mp-sn-pure}. Since $k\ge2$ and $r\ge2$, this
contradicts Lemma~\ref{lem:schmidt}(a). Hence $a=0$.

\emph{Case $a=0$.} Linearity gives
$L_x=(1-x)\Lambda_s(\omega_0\otimes Y\otimes\eta)$. Positive success on
the strictly noisy tuples makes
$\Lambda_s(\omega_0\otimes Y\otimes\eta)$ nonzero, and its normalized
version is independent of $x$. Its system overlap with $P_k$ must be at
least $x^k$ for every $x<1$ close to one, so the overlap is one. The
preservation identity at $\omega_0\otimes Y$ identifies the whole output as a
positive multiple of $P_k\otimes\eta$. Using $I=P+(D-1)\omega_0$ gives
\begin{equation}
 \Lambda_s(I\otimes Y\otimes\eta)=(D-1)\Lambda_s(\omega_0\otimes Y\otimes\eta),
\end{equation}
which is again a positive multiple of $P_k\otimes\eta$. Now $I\otimes Y$
is full rank on all inputs, and comparing it above and below with
$\nu_n$ as in the first case gives a nonzero output at
$\nu_n\otimes\eta$ with system support in the ray of $P_k$. The preservation
identity at $\nu_n$, which lies in the span, makes this output a
positive multiple of $P_k\otimes\eta$. The input Schmidt number is $s$
and the output Schmidt number is $r^ks>s$, a second contradiction.

Neither case used success at an unpromised perfect input, a positive
lower bound on success, or restoration of the catalyst on failure.
Output--catalyst decoupling was not assumed on imperfect inputs; it was
derived only where the output was forced to be pure. For unconditional
marginal preservation by a complete SEP instrument,
Proposition~\ref{prop:cat-complete} supplies an ordinary SEP effective
success branch on the full operator space, to which the case without a
catalyst applies.
\end{proof}

The proof uses a single input approaching perfection and companions of
fixed fidelity. It therefore works for $k>n$ as well, and also for
$n=1$, taking $Y=1$ and $\tau<x<1$. More generally, its limiting step
applies to any required joint overlap that tends to one as the best
fidelity tends to one with the other fidelities fixed. For $k=1$ the
first comparison of Schmidt numbers becomes an equality, which is why
retaining the best input remains possible for one output. For
$\psi=\Phi_d$ there is a single bipartition and $r=d$. A guarantee with
unknown order includes the ordered test tuples used here.

\section{The PPT instrument for arbitrary targets}
\label{app:ppt}

\subsection{Proof of Theorem~\ref{thm:ppt}}
\label{app:ppt-proof}

For each bipartition $A|\bar A$ of the parties across which $\psi$ is
entangled, let $s_A\ge s_A'$ be the two largest eigenvalues of the marginal
$\psi_A=\Tr_{\bar A}P$, that is, the two largest squared Schmidt
coefficients, and let $t_A=(s_As_A')^{1/2}$. We set
\begin{equation}
 \lambda_{n,k}=(D^k-1)\max_A\left(\frac{s_A}{1-s_A}\right)^n
 \frac{t_As_A^{k-1}}{1+t_As_A^{k-1}},
 \label{eq:lambda}
\end{equation}
where the maximum runs over the entangled bipartitions.

The proof checks the claims of Theorem~\ref{thm:ppt} for the instrument
whose success branch is a multiple of Eq.~\eqref{eq:ppt-map} with this
coefficient. Both outcomes measure the effects $P^{\otimes n}$ and
$Q^{\otimes n}$ and then prepare fixed outputs, so they are CP, and a small
scale $\kappa$ makes them sum to a trace-preserving instrument. PPT is
checked on the Choi operator (Appendix~\ref{app:choi}). Across each
bipartition, its partial transpose is diagonal in a product basis, so PPT
reduces to one scalar inequality for each combination of eigenvalues. The
most demanding combination pairs the most negative output eigenvalue with the
largest input eigenvalues, and Eq.~\eqref{eq:lambda} is the least
coefficient that satisfies it. The failure branch is PPT because $\kappa$
keeps the partially transposed success effect well below the identity.
Finally, universality is the odds inequality~\eqref{eq:ppt-odds}, which
holds above the threshold~\eqref{eq:tau}, strictly when all inputs are
imperfect, and this threshold is exact for the instrument. No step uses the
order of the inputs or a catalyst.

\begin{proof}
Write $\lambda=\lambda_{n,k}$, $P_k=P^{\otimes k}$,
$M=P^{\otimes n}+\lambda Q^{\otimes n}$, and
\begin{equation}
 \kappa=\frac{1}{2[1+\lambda(3/2)^n]} .
 \label{eq:ppt-scale}
\end{equation}
The success and failure branches are
\begin{equation}
 \cE_{\rm s}(X)=\kappa\left[\Tr(P^{\otimes n}X)P_k
 +\lambda\Tr(Q^{\otimes n}X)\frac{I-P_k}{D^k-1}\right]
 \label{eq:ppt-success}
\end{equation}
and
\begin{equation}
 \cE_{\rm f}(X)=\Tr\bigl[(I-\kappa M)X\bigr]\frac{I}{D^k}.
 \label{eq:ppt-failure}
\end{equation}

\emph{Complete positivity and trace.} The trace of a positive effect
against the input, followed by preparation of a positive operator,
defines a CP map. Both branches have this form once $I-\kappa M\ge0$,
which follows from the norm bound below. Their traces are
$\kappa\Tr(MX)$ and $\Tr X-\kappa\Tr(MX)$, so the instrument preserves
trace.

\emph{Choi operator.} The input-reference-first Choi operator of the
success branch is
\begin{equation}
 J_{\rm s}=\kappa\left[(P^{\mathsf T})^{\otimes n}\otimes P_k
 +\frac{\lambda}{D^k-1}(Q^{\mathsf T})^{\otimes n}\otimes(I-P_k)\right].
 \label{eq:mp-ppt-choi}
\end{equation}
The input effects carry an ordinary transpose, which matters for targets
with complex amplitudes.

\emph{Partial-transpose spectrum.} Fix a bipartition and choose Schmidt
bases with coefficients $\sqrt{s_j}$, $s_1\ge s_2\ge\cdots$. Up to local
unitaries, which do not change the spectrum, the partially transposed
target projector is
\begin{equation}
 P^\Gamma=\sum_{i,j}\sqrt{s_is_j}\,\ket{j,i}\bra{i,j}.
\end{equation}
The vectors $\ket{i,i}$ have eigenvalue $s_i$. In each subspace spanned
by $\ket{i,j}$ and $\ket{j,i}$ with $i<j$, the symmetric and
antisymmetric vectors have eigenvalues $\pm\sqrt{s_is_j}$, and the
remaining vectors have eigenvalue zero. On an entangled bipartition
write $s=s_1<1$ and $t=\sqrt{s_1s_2}$. The largest and smallest
eigenvalues of $P^\Gamma$ are $s$ and $-t$, and
$t\le(s_1+s_2)/2\le1/2$. On the output, the extreme eigenvalues of
$(P^\Gamma)^{\otimes k}$ are $s^k$ and $-ts^{k-1}$, because every
negative product contains a negative factor of magnitude at most $t$ and
every remaining factor has magnitude at most $s$. The partially
transposed input-reference projector is the full transpose of $P^\Gamma$
and has the same spectrum. Each complement is diagonal in the same
eigenbasis. If the $n$ input eigenvalues are $x_1,\ldots,x_n$ and the
output eigenvalue is $y$, the corresponding eigenvalue of
$J_{\rm s}^\Gamma$ is nonnegative exactly when
\begin{equation}
 y\prod_ix_i+\frac{\lambda}{D^k-1}(1-y)\prod_i(1-x_i)\ge0 .
 \label{eq:mp-eigenvalue}
\end{equation}
All complement factors are strictly positive on an entangled
bipartition, since $x_i\le s<1$ and $y\le s^k<1$. When
$y\prod_ix_i<0$, divide by them and compare magnitudes. For an input,
the largest positive ratio $x/(1-x)$ is $s/(1-s)$, the largest
magnitude $|x|/(1-x)$ of a negative factor is $t/(1+t)$, and the former
is larger because $s\ge t$. With negative output and positive input
product, the most demanding eigenvalue requires
\begin{equation}
 \frac{\lambda}{D^k-1}\ge\left(\frac{s}{1-s}\right)^n
 \frac{ts^{k-1}}{1+ts^{k-1}} .
 \label{eq:mp-first-sign}
\end{equation}
With positive output and negative input product, it requires
\begin{equation}
 \frac{\lambda}{D^k-1}\ge\left(\frac{s}{1-s}\right)^{n-1}
 \frac{t}{1+t}\,\frac{s^k}{1-s^k}.
 \label{eq:mp-second-sign}
\end{equation}
Both extrema are attained. After canceling common positive factors, the
first right side is at least the second, because
\begin{equation}
 (1+t)(1-s^k)-(1-s)(1+ts^{k-1})=(s+t)(1-s^{k-1})\ge0 .
\end{equation}
For a product bipartition $P^\Gamma$ and $Q^\Gamma$ are complementary
projectors, and Eq.~\eqref{eq:mp-eigenvalue} holds automatically. The
maximum in Eq.~\eqref{eq:lambda} is therefore the least coefficient for
which this particular map is PPT across every bipartition. Every larger
coefficient works as well, because the left side of
Eq.~\eqref{eq:mp-eigenvalue} increases with $\lambda$.

\emph{Failure branch.} On any bipartition $\|P^\Gamma\|_\infty\le1$ and
$\|Q^\Gamma\|_\infty\le1+t\le3/2$ by the preceding spectrum, and the same
bounds hold for the transposed input effects. Thus
$\|(M^{\mathsf T})^\Gamma\|_\infty\le1+\lambda(3/2)^n$, also without
partial transposition, and Eq.~\eqref{eq:ppt-scale} gives
$I-\kappa(M^{\mathsf T})^\Gamma\ge I/2$. The failure Choi operator
$(I-\kappa M)^{\mathsf T}\otimes I/D^k$ is therefore positive with
positive partial transpose on every bipartition. The two outcome
probabilities sum to $\Tr X$ because $\kappa M$ is the success effect.

\emph{Weights, fidelity, and threshold.} For arbitrary independent
inputs, $\Tr(P^{\otimes n}X)=\prod_iF_i$ and
$\Tr(Q^{\otimes n}X)=\prod_i(1-F_i)$, including in the presence of
target--error coherences. Thus the exact success probability is
\begin{equation}
 p(X)=\kappa\left[\prod_iF_i+\lambda\prod_i(1-F_i)\right],
 \label{eq:mp-ppt-output}
\end{equation}
and the joint fidelity is Eq.~\eqref{eq:ppt-fidelity}. If some $F_i=1$
and all $F_i>0$, the successful state is $P_k$ and its probability is
positive. If $x=\max_iF_i<1$, the universality requirement $\Feff\ge x$ is equivalent to
Eq.~\eqref{eq:ppt-odds}. Suppose all fidelities are at least $f>0$.
Factoring out $(1-x)/x$ for one maximizer leaves a product of at most
$[(1-f)/f]^{n-1}$, and the geometric sum gives
\begin{equation}
 \frac{x^{-k}-1}{(1-x)/x}=\sum_{h=0}^{k-1}x^{-h}\ge k .
\end{equation}
Hence $\lambda[(1-f)/f]^{n-1}\le k$ suffices, which is $f\ge\tau_{n,k}$.
The universality inequality is then met at every tuple with $F_i\ge\tau_{n,k}$, and it
holds strictly when every $F_i$ lies in $(\tau_{n,k},1)$, because the
remaining product is then strictly below $[(1-\tau_{n,k})/\tau_{n,k}]^{n-1}$.
For necessity for this particular instrument, hold all other fidelities
just above $f$ and let $x\to1^-$. The geometric sum tends to $k$, and
letting the remaining fidelities decrease to $f$ yields the same bound.
Solving it at $\lambda=\lambda_{n,k}$ gives Eq.~\eqref{eq:tau}, and
$\tau_{n,k}<1$ because $\lambda_{n,k}$ is finite.
\end{proof}

\emph{Nonseparability.} The adjoint of the unscaled success map
satisfies $\cE^\dagger(P_k)=P^{\otimes n}$. Across an entangled
bipartition of Schmidt rank $r>1$, the vectors $\psi^{\otimes k}$ and
$\psi^{\otimes n}$ have Schmidt ranks $r^k$ and $r^n$. For $n>k$,
Lemma~\ref{lem:schmidt}(d) shows that the branch is not SEP. For
$k\ge n\ge2$ we have $k\ge2$, and Theorem~\ref{thm:multiple} excludes
SEP for this universal branch.

\subsection{GHZ and graph-state examples}
\label{app:ppt-examples}

Equation~\eqref{eq:ppt-fidelity} covers $\omega_F$ and also white-noise
mixtures of $P$ with $I/D$, whose fidelity is at least $1/D$. The
depolarized impossibility proofs likewise work on the physical
white-noise segment, because their tests allow all fixed fidelities to
exceed $\max\{\tau,1/D\}$ and the best fidelity to approach one. For
$\ket{\mathrm{GHZ}_m}=(\ket{0^m}+\ket{1^m})/\sqrt2$, every nontrivial
bipartition has two squared Schmidt coefficients equal to $1/2$. With
$D=2^m$, Eq.~\eqref{eq:lambda} reduces to
\begin{equation}
 \lambda_{n,k}=\frac{D^k-1}{2^k+1}.
 \label{eq:mp-ghz}
\end{equation}
The same formula holds for a connected qubit graph
state~\cite{hein2004multiparty}. To check this, write its stabilizer projector
as $2^{-m}\sum_gg$, which follows by expanding the product of the
commuting projectors $(I+g_b)/2$ onto the positive eigenspaces of the
generators. Only stabilizers acting trivially outside a chosen subset
$A$ survive the partial trace. If the surviving subgroup has $u$
independent generators, its sum is $2^u$ times their joint positive
eigenspace projector. Including the partial-trace prefactor $2^{-|A|}$
shows that the nonzero probabilities of the marginal are flat, of rank
$r_A=2^{|A|-u}$. Every nontrivial bipartition of a connected graph has a
crossing edge. Measuring all qubits off that edge in the computational
basis leaves, up to local phases, the controlled-$Z$ state of two
$\ket+$ qubits, whose coefficient matrix has entries $(1,1,1,-1)/2$ in
row order and rank two. These local measurements certify entanglement
across the bipartition, and each one-qubit bipartition has $r_A=2$. A
flat bipartition of rank $r_A\ge2$ contributes
$(D^k-1)/[(r_A-1)^n(r_A^k+1)]$ to the maximum, which decreases with
$r_A$. This proves Eq.~\eqref{eq:mp-ghz}.

For a three-qubit GHZ target with $n=2$, these formulas give
$\tau_{2,1}=7/10$ and $\tau_{2,2}=63/73$. In the latter case
$F_1=19/20$ and $F_2=9/10$ yield $\Fjoint=95/102$ and
$\Feff=(95/102)^{1/2}>19/20$; the root is taken on the actual joint
output. For a target entangled across every bipartition and fixed $k$,
the thresholds achieved here tend to $\max_As_A$ as $n\to\infty$.
Indeed, each bipartition contributes a positive $n$-independent constant
times $[s_A/(1-s_A)]^n$ to $\lambda_{n,k}$, and taking the $(n-1)$st root
of the finite maximum in Eq.~\eqref{eq:tau} gives the stated limit.

\section{Optimal PPT protocols for a maximally entangled pair}
\label{app:optimum}
\label{sec:ppt-bell}

From here on $\psi=\Phi_d$, $P=\proj{\Phi_d}$, $Q=I-P$, and $D=d^2$. We
write $P_k=P^{\otimes k}$, which is the maximally entangled projector of
local dimension $d^k$ under the identification of $k$ basis labels with
one string. All PPT optimizations in this section are unassisted.

\emph{Isotropic twirl.}\label{app:twirl} For two $q$-level systems, write
$\ket{\Phi_q}$, $P_q=\proj{\Phi_q}$, $Q_q=I-P_q$, and $V_q$ for the swap. The
bilateral average over $U\otimes\overline U$ with Haar measure is an LOCC
channel, implemented by shared randomness, and it acts
by~\cite{horodecki1999reduction}
\begin{equation}
 \cT_q(Z)=\Tr(P_qZ)P_q+\Tr(Q_qZ)\frac{Q_q}{q^2-1},
 \label{eq:twirl-formula}
\end{equation}
because after partial transposition its output commutes with every
$U\otimes U$ and therefore lies in the span of $I$ and $V_q$, while the trace
and the overlap with $P_q$ are preserved. We use
\begin{equation}
 P_q^\Gamma=\frac{V_q}{q},\qquad Q_q^\Gamma=I-\frac{V_q}{q}.
 \label{eq:swap-identities}
\end{equation}
The isotropic state of fidelity $F$ is separable exactly when $F\le1/q$.
Separable states have overlap at most $1/q$ with $\ket{\Phi_q}$, by the
Cauchy--Schwarz inequality for product vectors and convexity, and for
$0\le F\le1/q$ the twirl of the product vector
$\ket0\otimes(\sqrt{qF}\ket0+\sqrt{1-qF}\ket1)$ is the isotropic state of
fidelity $F$. In particular $\omega_{1/d}=(I+dP)/[d(d+1)]$ is full rank and
PPT. Twirling each input and the output independently preserves success
weights and target overlaps on isotropic tuples, as well as CP-TNI, PPT,
and SEP. On Choi operators it acts as independent bilateral twirls of the
input references and of the output.

For $\psi=\Phi_d$ every squared Schmidt coefficient equals $1/d$, and the
coefficient in Eq.~\eqref{eq:ppt-fidelity} becomes
\begin{equation}
 \lambda_{n,k}=\frac{d^k-1}{(d-1)^n}.
 \label{eq:lambda-bell}
\end{equation}
We write $\Fstar^{(k)}(\fvec)$ for the right side of
Eq.~\eqref{eq:ppt-fidelity} with this value.

This section proves the following theorem. It shows that, for a
maximally entangled pair, the PPT protocol of Theorem~\ref{thm:ppt} is
optimal among unassisted PPT protocols for fidelities at or above the
separability threshold. For one output and unknown order, every universal
PPT protocol above that threshold has the same twirled Choi operator up
to scale, and several outputs require a strictly higher threshold.

\begin{theorem}[Optimal PPT purification of a maximally entangled pair]
\label{thm:bell-ppt}
Let $\psi=\Phi_d$ with $d,n\ge2$ and $k\ge1$.
\begin{enumerate}
\item[(i)] For every $\fvec\in[1/d,1]^n$, every unassisted PPT branch
with positive success on $\Omega_{\fvec}$ has $\Fjoint\le\Fstar^{(k)}(\fvec)$
there. The branch of Theorem~\ref{thm:ppt} attains $\Fstar^{(k)}(\fvec)$
on every independent input with these fidelities. Hence
$\Fstar^{(k)}(\fvec)$ is also the optimal worst-case guarantee over all
independent inputs with fidelities $\fvec$, whether the branch is chosen
before or after the input. If $1/d<F_i<1$ for every $i$, equality on
$\Omega_{\fvec}$ determines the independently twirled branch up to a
positive factor.
\item[(ii)] For $k=1$, every PPT branch universal on unordered isotropic
inputs with $F_i>1/d$ has, after independent twirling of each input and
of the output, the Choi operator $bJ_\star$ with $b>0$ and
\begin{equation}
 J_\star=(d-1)^{n-1}P^{\otimes(n+1)}+\frac{Q^{\otimes(n+1)}}{d^2-1},
 \label{eq:Jstar}
\end{equation}
also when perfect inputs are excluded. No unordered universal PPT branch
exists below $1/d$. The operator $J_\star$ is PPT but not separable.
\item[(iii)] For $k\ge2$, an unassisted universal PPT branch for
$\Fjoint\ge(\max_iF_i)^k$ exists if and only if $\tau\ge\tau_{n,k}$, with
or without known order, and $\tau_{n,k}>1/d$. At $\tau=\tau_{n,k}$ the
twirled Choi operator of a universal branch is unique up to a positive
factor.
\end{enumerate}
\end{theorem}

Appendices~\ref{app:pointwise-optimum}--\ref{app:multi-threshold} prove
parts~(i)--(iii) in order. Part~(i) holds for every PPT branch, and
parts~(ii) and~(iii) add universality to determine the branch.
Appendix~\ref{app:further-branches} collects other universal PPT branches.

\subsection{Part (i): optimal successful fidelity and the worst-case guarantee}
\label{app:pointwise-optimum}

Part~(i) holds for every PPT branch, universal or not. The idea is to compare
the branch with its behavior at the reference input $\Omega_{1/d}$, which is
full rank and PPT. A PPT branch maps it to a PPT output, and a PPT state has
overlap at most $1/d^k$ with $P_k$, which bounds the ratio of target to error
weight at $\Omega_{1/d}$. Every isotropic input with $F_i\ge1/d$ lies
between two multiples of $\Omega_{1/d}$, so the bound transfers to it and
gives $\Fstar^{(k)}$. The protocol of Theorem~\ref{thm:ppt} attains the bound
on every independent input, which also gives the worst-case statement, and
the cases of equality determine the twirled branch.

It is convenient to normalize the target coefficient. For $c\ge0$ let
\begin{equation}
 J_c^{(k)}=c\,P^{\otimes n}\otimes P_k
 +Q^{\otimes n}\otimes\frac{I-P_k}{d^{2k}-1},
 \label{eq:multi-canonical-map}
\end{equation}
which is proportional to the Choi operator of Eq.~\eqref{eq:ppt-map} with
$\lambda=1/c$, and let $c_\star=1/\lambda_{n,k}=(d-1)^n/(d^k-1)$. On
independent inputs the corresponding map gives
\begin{equation}
 \cE_c^{(k)}(X)=c\Bigl(\prod_iF_i\Bigr)P_k
 +\Bigl(\prod_i(1-F_i)\Bigr)\frac{I-P_k}{d^{2k}-1}.
 \label{eq:multi-canonical-output}
\end{equation}

\begin{proof}[Proof of Theorem~\ref{thm:bell-ppt}(i)]
For any competing PPT branch put $G(X)=\Tr[P_k\cE(X)]$ and
$H(X)=\Tr[(I-P_k)\cE(X)]$, which correspond to the positive effects
$\cE^\dagger(P_k)$ and $\cE^\dagger(I-P_k)$. The reference
$\Omega_{1/d}$ is full rank and PPT, so its nonzero output
$Z=\cE(\Omega_{1/d})$ is PPT. From $P_k^\Gamma=V_{d^k}/d^k$ and
$V_{d^k}\le I$,
\begin{equation}
 \Tr(P_kZ)\le\frac{\Tr Z}{d^k},
 \label{eq:ppt-fidelity-ceiling}
\end{equation}
and therefore
\begin{equation}
 (d^k-1)\,G(\Omega_{1/d})\le H(\Omega_{1/d}).
 \label{eq:reference-odds-bound}
\end{equation}
The latter error weight is strictly positive, since $\Omega_{1/d}>0$
and the branch is nonzero. For imperfect inputs the eigenvalue ratios of
$\omega_{F_i}$ to $\omega_{1/d}$ are $dF_i$ on $P$ and $d(1-F_i)/(d-1)$
on $Q$, and their difference $d(dF_i-1)/(d-1)$ is nonnegative. Taking the
largest and smallest products gives the operator sandwich
\begin{equation}
 \ell\,\Omega_{1/d}\le\Omega_{\fvec}\le u\,\Omega_{1/d},
 \label{eq:sandwich-main}
\end{equation}
with $u=\prod_idF_i$ and $\ell=\prod_id(1-F_i)/(d-1)>0$. Testing the upper inequality against the
target effect and the lower one against the error effect gives
\begin{equation}
 G(\Omega_{\fvec})\le u\,G(\Omega_{1/d})
 \label{eq:target-comparison}
\end{equation}
and
\begin{equation}
 H(\Omega_{\fvec})\ge\ell\,H(\Omega_{1/d})>0 .
 \label{eq:error-comparison}
\end{equation}
Thus
\begin{equation}
 \frac{G(\Omega_{\fvec})}{H(\Omega_{\fvec})}\le\frac{u}{(d^k-1)\ell}
 =c_\star\prod_i\frac{F_i}{1-F_i},
 \label{eq:multi-odds-bound}
\end{equation}
and converting odds to fidelity gives $\Fjoint\le\Fstar^{(k)}(\fvec)$. If
some fidelity equals one, unit overlap is the bound. The comparison
uses only complete positivity and PPT preservation at one reference
state. It requires neither universality nor knowledge of an order, and
evaluating the branch at $\Omega_{1/d}$ is legitimate even when that
state lies outside its promise. This comparison is an instance of
bounding probabilistic conversions by a free reference
state~\cite{regula2022tight}.

For attainment, Eq.~\eqref{eq:lambda} with $s_A=t_A=1/d$ gives
$\lambda_{n,k}=1/c_\star$, so $J_{c_\star}^{(k)}$ is PPT. At $c=0$ the
partial transpose is positive definite, because $Q^\Gamma$ and
$(I-P_k)^\Gamma$ are. Convexity makes $(J_c^{(k)})^\Gamma$ positive
definite for $0\le c<c_\star$, and the reference inequality
Eq.~\eqref{eq:reference-odds-bound}, applied to these weights, requires
$c\le c_\star$. This is the full feasible interval up to physical
scaling. At $c_\star$ the success probability is positive on
$[1/d,1]^n$, and Eq.~\eqref{eq:multi-canonical-output} attains the bound
on every independent input with fidelities $\fvec$, including perfect
endpoints.

Let $\cS_{\fvec}$ be the set of independent inputs with the specified
fidelities and $F^{(k)}_{\cE}(X)$ the successful joint fidelity. One branch
attains $\Fstar^{(k)}(\fvec)$ on all of $\cS_{\fvec}$, and the isotropic
product belongs to $\cS_{\fvec}$. These two facts give both orders of
optimization,
\begin{equation}
 \sup_{\cE}\ \inf_{X\in\cS_{\fvec}}F^{(k)}_{\cE}(X)=\Fstar^{(k)}(\fvec)
 \label{eq:minimax-first}
\end{equation}
and
\begin{equation}
 \inf_{X\in\cS_{\fvec}}\ \sup_{\cE} F^{(k)}_{\cE}(X)=\Fstar^{(k)}(\fvec).
 \label{eq:minimax-second}
\end{equation}
In both, the supremum runs over unassisted PPT branches; in the first
the branch must succeed throughout $\cS_{\fvec}$, and in the second only
on the particular $X$. No minimax theorem or convexity of the conditional
fidelity is invoked. The same reasoning applies under any higher
threshold or ordering consistent with $\fvec$, and a competitor that
knows the exact numerical fidelities cannot do better.

Finally, suppose every $1/d<F_i<1$. Equality in the odds bound forces
equality separately in Eqs.~\eqref{eq:target-comparison},
\eqref{eq:error-comparison}, and~\eqref{eq:reference-odds-bound}. If
$A,B\ge0$ and $\Tr(AB)=0$, their supports are orthogonal. The kernel of
$u\Omega_{1/d}-\Omega_{\fvec}$ is precisely the all-$P$ sector, and the
kernel of $\Omega_{\fvec}-\ell\Omega_{1/d}$ is precisely the all-$Q$
sector, because every single-input ratio is strict. Thus only the first
sector can carry target weight, and only the second can carry error.
After the twirls each weight is constant on its sector, and the ceiling
at $\Omega_{1/d}$ fixes their ratio to $c_\star$, so the twirled ray is
$J_{c_\star}^{(k)}$. Conversely, this twirled ray attains equality. If
every input is imperfect but some fidelities equal $1/d$, the same
support tests constrain only the inputs with $F_i>1/d$. Where a perfect
input is present, attaining the bound one instead requires positive
success and zero error on that tuple.
\end{proof}

\subsection{Part (ii): the unique one-output Choi operator}
\label{app:canonical}

Part~(ii) is proved by parameterizing every twirled PPT success branch and
only then imposing universality, so no candidate map is assumed. The
progression follows the two-qubit derivation of Ref.~\cite{zang2025no}.
After independent twirls of the inputs and the output, the Choi operator is
a combination of $\Pi_S\otimes P$ and $\Pi_S\otimes Q$ over patterns $S$ of
target and error sectors, with nonnegative coefficients $a_S$ and $b_S$.
Universality near a perfect input removes every error coefficient except
the all-error one, $b$. A single PPT sector bounds all target coefficients
by $b$, and inputs approaching the separability threshold $1/d$ then remove
every target coefficient except the all-target one and fix it. The
surviving operator is $J_\star$. We then check that it is PPT and universal,
that no PPT branch is universal below $1/d$, and that $J_\star$ is not
separable.

\begin{proof}[Proof of Theorem~\ref{thm:bell-ppt}(ii)]
\emph{Reduction to a twirled branch.} Let $\cE$ be a PPT success branch
universal on the unordered isotropic promise $F_i>1/d$, with or without
perfect inputs. Its twirled version
$\widetilde\cE=\cT_d\circ\cE\circ\cT_d^{\otimes n}$ has the same success
probability and conditional fidelity on every isotropic product, and it
is CP-TNI and PPT. It suffices to determine its Choi operator
$\widetilde J$.

\emph{General twirled parameterization.} For a subset $S$ of
$[n]=\{1,\ldots,n\}$, let $\Pi_S$ have factor $P$ on the inputs in $S$
and $Q$ elsewhere. These are orthogonal projectors that sum to the
identity and equal their transposes. Independent twirling of the input
references and the output gives the most general form
\begin{equation}
 \widetilde J=\sum_{S\subseteq[n]}\Pi_S\otimes
 \left(a_SP+b_S\frac{Q}{d^2-1}\right).
 \label{eq:general-twirled-J}
\end{equation}
Orthogonality of the blocks makes positivity equivalent to $a_S\ge0$
and $b_S\ge0$, and trace nonincrease equivalent to $a_S+b_S\le1$, for
every $S$. On an isotropic product,
\begin{equation}
 w_S(\fvec)=\Tr(\Pi_S\Omega_{\fvec})=\prod_{i\in S}F_i\prod_{i\notin S}(1-F_i).
 \label{eq:pattern-weight}
\end{equation}
There is no factor $d^2-1$ here: the isotropic eigenvalue on the $Q$
sector is $(1-F_i)/(d^2-1)$, so its trace weight is $1-F_i$. The target
and error weights are
\begin{equation}
 G(\fvec)=\sum_Sa_Sw_S(\fvec),
 \qquad
 H(\fvec)=\sum_Sb_Sw_S(\fvec),
 \label{eq:general-pattern-output}
\end{equation}
and universality against input $j$, at positive success, reads
\begin{equation}
 (1-F_j)\,G(\fvec)\ge F_j\,H(\fvec).
 \label{eq:general-universal-weight-inequality}
\end{equation}

\emph{PPT constraints.} Assign a swap eigenvalue $\varepsilon_i=\pm1$ to
each input-reference pair and $\varepsilon_0=\pm1$ to the output. By
Eq.~\eqref{eq:swap-identities}, a $P$ factor has partial-transpose
eigenvalue $\varepsilon_i/d$ and a $Q$ factor has $(d-\varepsilon_i)/d$.
All $n+1$ swaps commute, every sign sector is nonempty for $d\ge2$, and
the eigenvalue of $\widetilde J^\Gamma$ on a joint sector is
\begin{equation}
 d^{n+1}\lambda_{\boldsymbol\varepsilon}=\sum_S
 \Bigl(\prod_{i\in S}\varepsilon_i\Bigr)
 \Bigl(\prod_{i\notin S}(d-\varepsilon_i)\Bigr)
 \left(a_S\varepsilon_0+b_S\frac{d-\varepsilon_0}{d^2-1}\right).
 \label{eq:general-twirled-ppt-spectrum}
\end{equation}
PPT is equivalent to $\lambda_{\boldsymbol\varepsilon}\ge0$ for every
$\boldsymbol\varepsilon\in\{1,-1\}^{n+1}$. Together with positivity and
trace nonincrease, this is a complete parameterization of the admissible
twirled success branches before universality is used.

\emph{Perfect inputs eliminate output-error coefficients.} Fix an input
$j$ and let $F_j\to1^-$ with every other fidelity fixed in $(1/d,1)$.
By Lemma~\ref{lem:perfect-constraint}, or directly when $F_j=1$ is
promised, the error weight vanishes at $F_j=1$. There $w_S>0$ for every
$S\ni j$, and $w_S=0$ otherwise. All $b_S$ are nonnegative, so $b_S=0$
whenever $j\in S$. Varying $j$ leaves only $b=b_\emptyset$, and every
universal twirled branch has the restricted form
\begin{equation}
 \widetilde J=\sum_Sa_S\Pi_S\otimes P+b\,Q^{\otimes n}\otimes\frac{Q}{d^2-1}.
 \label{eq:boundary-block}
\end{equation}

\emph{One PPT sector bounds the target coefficients.} Take all input
signs equal to $+1$ and the output sign equal to $-1$ in
Eq.~\eqref{eq:general-twirled-ppt-spectrum}. A target block contributes
$-a_S(d-1)^{n-|S|}$, and the error block contributes
$b(d-1)^n(d+1)/(d^2-1)=b(d-1)^{n-1}$. Hence
\begin{equation}
 \sum_Sa_S(d-1)^{n-|S|}\le b(d-1)^{n-1}.
 \label{eq:ppt-budget}
\end{equation}
If $b=0$, every $a_S$ vanishes and $\widetilde J=0$, contrary to positive
success on an interior isotropic input. Therefore $b>0$. Only one PPT
inequality has been used so far.

\emph{Threshold inputs eliminate mixed patterns.} Fix an input $j$ and
$t\in(1/d,1)$, and consider tuples with $F_j=t$ and every other fidelity
in $(1/d,t)$, approaching $1/d$; input $j$ stays best. Let $X_j$ be the
limiting product, with $F_j=t$ and $F_i=1/d$ for $i\ne j$, and let
$\Omega_{1/d}=\omega_{1/d}^{\otimes n}$. Since $1-1/d=(d-1)/d$,
\begin{equation}
 w_S(\Omega_{1/d})=d^{-n}(d-1)^{n-|S|},
\end{equation}
and $w_S(X_j)$ is this weight multiplied by $dt$ if $j\in S$ and by
$d(1-t)/(d-1)<dt$ otherwise. The surviving error weight is
$H(X_j)=b(1-t)[(d-1)/d]^{n-1}>0$, so passing to the boundary requires
no division by a vanishing quantity. Continuity of
Eq.~\eqref{eq:general-universal-weight-inequality} gives
$(1-t)G(X_j)\ge tH(X_j)$. Consequently
\begin{align}
 tb\left(\frac{d-1}{d}\right)^{n-1}
 &\le G(X_j)\le dt\,G(\Omega_{1/d})\nonumber\\
 &=td^{1-n}\sum_Sa_S(d-1)^{n-|S|}
 \le tb\left(\frac{d-1}{d}\right)^{n-1}.
 \label{eq:threshold-chain}
\end{align}
The second inequality compares pattern weights and is an equality
exactly when $a_S=0$ for every $S$ that omits $j$, because the two
multipliers differ strictly. The last inequality is
Eq.~\eqref{eq:ppt-budget}. All inequalities in
Eq.~\eqref{eq:threshold-chain} are therefore equalities. Every proper
subset of $[n]$ omits some possible best index, so $a_S=0$ for
$S\ne[n]$.

\emph{Equality pins the last coefficient.} Equality in
Eq.~\eqref{eq:ppt-budget} now gives $a_{[n]}=b(d-1)^{n-1}$, so
\begin{equation}
 \widetilde J=bJ_\star ,
 \label{eq:derived-canonical-choi}
\end{equation}
with $J_\star$ from Eq.~\eqref{eq:Jstar}, and trace nonincrease gives
$0<b\le(d-1)^{1-n}$. This proves uniqueness of the twirled ray, without
asserting uniqueness of an untwirled operation. Perfect inputs entered
only through a limit, so uniqueness also holds when they are excluded.

\emph{Verification of the surviving operator.} Both summands of
$J_\star$ are positive. Its partial-transpose eigenvalues satisfy
\begin{equation}
 d^{n+1}\lambda_{\boldsymbol\varepsilon}(J_\star^\Gamma)
 =(d-1)^{n-1}\prod_{i=0}^n\varepsilon_i
 +\frac{\prod_{i=0}^n(d-\varepsilon_i)}{d^2-1}.
 \label{eq:canonical-ppt-spectrum}
\end{equation}
When the sign product is negative, at least one factor $d-\varepsilon_i$
equals $d+1$, so the second term is at least $(d-1)^{n-1}$; all other
sectors are positive. With $r$ negative signs the eigenvalue is
proportional to $(-1)^r+[(d+1)/(d-1)]^{r-1}$, which vanishes exactly for
$r=1$. Thus $J_\star$ is PPT. The input transpose leaves $P$ and $Q$
unchanged, so Choi reconstruction gives
\begin{equation}
 \cE_\star(X)=(d-1)^{n-1}\Tr(P^{\otimes n}X)P+\Tr(Q^{\otimes n}X)\frac{Q}{d^2-1}.
 \label{eq:canonical-map}
\end{equation}
Its output partial trace $(d-1)^{n-1}P^{\otimes n}+Q^{\otimes n}$ has
eigenvalues $(d-1)^{n-1}$, $1$, and $0$ on the all-target, all-error, and
mixed input sectors. A scale $0<\kappa\le(d-1)^{1-n}$ makes the branch
TNI, and Lemma~\ref{lem:completion} supplies a possibly smaller scale
with a PPT failure outcome. On any independent input we have
unscaled weights $G=(d-1)^{n-1}\prod_iF_i$ and $H=\prod_i(1-F_i)$. If
$F_i\ge1/d$ for every $i$, success is positive. If some input is
perfect, the output is $P$. Otherwise, for every possible best position
$j$,
\begin{equation}
 \frac{G}{H}=\frac{F_j}{1-F_j}\prod_{i\ne j}\frac{(d-1)F_i}{1-F_i}
 \ge\frac{F_j}{1-F_j},
 \label{eq:canonical-odds}
\end{equation}
because each factor in the product is at least one when $F_i\ge1/d$.
Thus $\cE_\star$ is universal on all independent inputs with
$F_i\ge1/d$, and its conditional fidelity is $\Fstar^{(1)}$. For example,
$d=n=2$ and $F_1=F_2=3/4$ give $(9/16)/(9/16+1/16)=9/10$.

\emph{No universality below $1/d$.} Suppose $\tau<1/d$ and $\cE$ were
universal on the unordered isotropic promise $F_i>\tau$. Its restriction
to $F_i>1/d$ forces its twirl to be $bJ_\star$. Choose
$\max\{\tau,0\}<r<1/d$. With normalized odds $r_d(F)=(d-1)F/(1-F)$, the
weights of $\cE_\star$ on the all-$r$ tuple give
$r_d(\Fout)=r_d(r)^n<r_d(r)$, because $0<r_d(r)<1$. Twirling preserves the
weights also below $1/d$, so this tuple is a non-universality witness for $\cE$.

\emph{An adjoint certificate of nonseparability.}\label{app:adjoint}
By Eq.~\eqref{eq:canonical-map}, the Hilbert--Schmidt adjoint of
$\cE_\star$ satisfies
\begin{equation}
 \cE_\star^\dagger(P)=(d-1)^{n-1}P^{\otimes n}.
 \label{eq:adjoint-identities}
\end{equation}
Across the bipartition between Alice and Bob,
$\ket{\Phi_d}^{\otimes n}=\ket{\Phi_{d^n}}$ after relabeling basis strings,
so its Schmidt rank is $d^n>d$. Lemma~\ref{lem:schmidt}(d) therefore
excludes SEP for $\cE_\star$ and for every positive multiple of
it~\cite{terhal2000schmidt}. By the Choi characterization of
Appendix~\ref{app:choi}, $J_\star$ is nonseparable, and together with
Eq.~\eqref{eq:canonical-ppt-spectrum} its normalized version is PPT
entangled. Local twirls preserve SEP, so every branch with this twirled
Choi ray is nonseparable; in particular no universal full-range branch is
SEP, in agreement with Theorem~\ref{thm:bell}. The same argument shows
that $\alpha P^{\otimes(n+1)}+\beta Q^{\otimes(n+1)}$ is nonseparable
whenever $\alpha>0$ and $\beta\ge0$, irrespective of whether that
operator is PPT, because its adjoint sends $P$ to $\alpha P^{\otimes n}$.
The adjoint test uses no trace condition on the adjoint.
\end{proof}

\subsection{Part (iii): several outputs, exact threshold and uniqueness}
\label{app:multi-threshold}

Part~(iii) is proved within the family $J_c^{(k)}$ of
Appendix~\ref{app:pointwise-optimum}. Near a perfect best input,
universality requires $c$ to be at least a value set by $\tau$, while PPT
requires $c\le c_\star$; the two meet exactly at $\tau=\tau_{n,k}$, which
lies above $1/d$ for $k\ge2$. Below this threshold part~(i) shows that no
PPT branch beats $J_{c_\star}^{(k)}$, so a tuple on which
$J_{c_\star}^{(k)}$ fails is a non-universality witness for every PPT
branch. At the threshold, a universal branch must attain the bound of
part~(i) at the tuple with all fidelities equal to $\tau_{n,k}$, and the
equality case of part~(i) fixes its twirled Choi operator. Above it, a whole
interval of $c$ works, so the branch is no longer unique.

\begin{proof}[Proof of Theorem~\ref{thm:bell-ppt}(iii)]
For $J_c^{(k)}$ and $0<x=\max_iF_i<1$ attained at input $j$, the universality requirement
reduces to
\begin{equation}
 \prod_{i\ne j}\frac{1-F_i}{F_i}\le c\,\frac{1-x^k}{x^{k-1}(1-x)}
 =c\sum_{h=0}^{k-1}x^{-h}.
 \label{eq:multi-benchmark-comparison}
\end{equation}
The right side is at least $kc$ and tends to $kc$ as $x\to1^-$. For
$0<\tau<1$ this proves sufficiency of
\begin{equation}
 c\ge\frac1k\left(\frac{1-\tau}{\tau}\right)^{n-1}
 \label{eq:multi-cmin}
\end{equation}
uniformly over the location of $j$. For necessity within this family,
hold the spectators at $r>\tau$, let $x\to1^-$, and then let
$r\to\tau^+$; perfect inputs are covered by
Eq.~\eqref{eq:multi-canonical-output}. Taking $c=c_\star$ gives the
threshold $\tau_{n,k}$ of Eq.~\eqref{eq:tau}. For $k\ge2$,
$d^k-1=(d-1)\sum_{h=0}^{k-1}d^h>k(d-1)$, so $kc_\star<(d-1)^{n-1}$ and
$\tau_{n,k}>1/d$. If $\tau<\tau_{n,k}$, choose
$\max\{\tau,1/d\}<r<\tau_{n,k}$ and $x<1$ close enough to one that even
$c_\star$ violates Eq.~\eqref{eq:multi-benchmark-comparison} on
$(x,r,\ldots,r)$. Part~(i) makes this tuple a non-universality witness against every
PPT branch that succeeds there. A small perturbation of the spectators also
gives strict order, and the argument includes $\tau=0$.

To prove uniqueness for $k\ge2$, put $f=\tau_{n,k}$ and compare the
full-rank isotropic product with fidelities $(x,f,\ldots,f)$ to
$\omega_f^{\otimes n}$. As in Eq.~\eqref{eq:sandwich-main}, their largest
single-input eigenvalue ratio is $x/f$ and their smallest is
$(1-x)/(1-f)$. At the first tuple the output odds must be at least
$x^k/(1-x^k)$. For a strict lower bound or a strict order, first
approach the equal spectators from the promised region; the output trace
and error stay positive on these full-rank inputs by the sandwich. It
follows that
\begin{equation}
 \frac{G(\omega_f^{\otimes n})}{H(\omega_f^{\otimes n})}
 \ge\frac f{1-f}\,\frac{(1-x)x^{k-1}}{1-x^k}
 \xrightarrow[x\to1^-]{}\frac{f}{k(1-f)} .
\end{equation}
At $f=\tau_{n,k}$ this limit equals $c_\star[f/(1-f)]^n$, the PPT upper
bound at the all-$f$ tuple. Since $1/d<f<1$, the equality argument of
part~(i) determines the entire twirled ray. For $k=1$ at $1/d$ this
interior argument does not apply, and part~(ii) instead tests every
possible best position. The argument uses ordered tuples only, so
uniqueness holds with known order as well.

For either $k=1$ or $k>1$ above its unordered threshold,
Eq.~\eqref{eq:multi-cmin} and $c\le c_\star$ leave a nondegenerate
interval of coefficients. All its rays are universal and have different
ratios of the target and error coefficients, which proves nonuniqueness
above the threshold.
\end{proof}

\subsection{Other universal PPT branches}
\label{app:further-branches}

The branches below show that the optimum of part~(i) holds pointwise on
isotropic tuples only, and that above the thresholds, or with known order,
many other universal PPT branches exist.

\emph{Performance on a specified non-isotropic input.}\label{app:nonisotropic-example}
The isotropic bound is pointwise on isotropic tuples and a guarantee over
compatible inputs; a particular non-isotropic input can do better. For
$k=1$, a single branch can even be universal above some $\tau>1/d$ and
beat $\Fstar^{(1)}$ on a particular compatible input. Set
$r_d(F)=(d-1)F/(1-F)$, choose $r_d(\tau)^{-(n-1)}\le\xi<1$, and prefilter
the first pair by the local contraction
\begin{equation}
 K=\diag(\sqrt\xi,1,\ldots,1)\otimes\diag(1,\sqrt\xi,\ldots,\sqrt\xi).
\end{equation}
Follow success by $\cE_\star$. The filter is diagonal and
Hermitian with $K\ket{\Phi_d}=\sqrt\xi\ket{\Phi_d}$, so it commutes with
$P$, $KPK=\xi P$, and $\xi^2Q\le KQK\le Q$, because its amplitudes on the
error basis vectors lie between $\xi$ and $1$. For imperfect tuples the
normalized output odds satisfy
\begin{equation}
 r_d(\Fout)\ge\xi\prod_ir_d(F_i)\ge r_d(F_j)\,\xi\,r_d(\tau)^{n-1}\ge r_d(F_j)
\end{equation}
for every $j$, and a perfect input still forces zero error with positive
success. On $\rho_1=F_1P+(1-F_1)\proj{0,1}$ the error transmission is
exactly $\xi^2$, giving $r_d(\Fout)=\xi^{-1}\prod_ir_d(F_i)$. For $d=n=2$,
$\tau=3/4$, $\xi=1/2\ge r_2(3/4)^{-1}=1/3$, and $(F_1,F_2)=(9/10,4/5)$,
the unnormalized weights are $\xi F_1F_2=9/25$ and
$\xi^2(1-F_1)(1-F_2)=1/200$. The filtered fidelity is $72/73$, above
$\Fstar^{(1)}=36/37$. Admixing a sufficiently small amount of
$\omega_{F_1}$ into $\rho_1$ preserves its fidelity and this strict
inequality while making the input positive definite.

\emph{Further branches above threshold.} For $k>1$ and $\tau>\tau_{n,k}$
choose $k^{-1}[(1-\tau)/\tau]^{n-1}<c<c_\star$. The strict positivity of
$(J_c^{(k)})^\Gamma$ permits weight in mixed input sectors too. For any
nonempty proper $S\subset[n]$, the positive perturbation
$J_c^{(k)}+\epsilon\,\Pi_S\otimes P_k$ remains PPT provided
\begin{equation}
 0<\epsilon<\lambda_{\min}\bigl((J_c^{(k)})^\Gamma\bigr)\,
 \frac{d^kd^n}{(d+1)^{n-|S|}} .
\end{equation}
Indeed, the norm of $(\Pi_S\otimes P_k)^\Gamma$ is the product of $1/d$
for each input $P$, $(d+1)/d$ for each input $Q$, and $1/d^k$ at the
output. The added term increases only the target weight, so the
perturbed ray remains universal.

There are also PPT branches that require input~1 to be best. Add
$\epsilon(Q_1\otimes I_{\ne1})\otimes I/d^{2k}$ to $J_{c_\star}^{(k)}$;
this term is PPT because $Q^\Gamma>0$. On an ordered imperfect tuple it
adds success weight $\epsilon(1-F_1)$, of which a fraction $1/d^{2k}$ is
target. Multiplying the universality inequality by the new total weight and dividing
by $(1-F_1)F_1^k>0$ gives the condition
\begin{equation}
 c_\star\prod_{i=2}^nF_i\sum_{h=0}^{k-1}F_1^{-h}-\prod_{i=2}^n(1-F_i)
 \ge\epsilon\bigl(1-d^{-2k}F_1^{-k}\bigr).
\end{equation}
The left side is at least $kc_\star\tau^{n-1}-(1-\tau)^{n-1}$, which is
positive exactly above $\tau_{n,k}$, and any positive $\epsilon$ bounded
by this difference works. If $F_1=1$, the extra term vanishes. If
instead $F_2=1$ and $F_1<1$, the extra term produces nonzero error where
the universality inequality requires a perfect output, so this tuple is a non-universality witness on the unordered promise, and by
continuity so are nearby tuples of imperfect inputs. Each ray admits a PPT failure outcome
after the scaling of Lemma~\ref{lem:completion}.

For $k=1$, a second way to exploit order is to choose the scaled
branch $\kappa\cE_\star$ with probability $q$ and retain input~1 otherwise. If
its success probability is $p_\star$, this mixture has
\begin{equation}
 \Fout=\frac{q\,p_\star\Fstar^{(1)}+(1-q)F_1}{q\,p_\star+1-q}.
\end{equation}
For $0<q<1$ it meets the ordered universality requirement on $F_i\ge1/d$, but when only input~2
is perfect it succeeds with fidelity below one, so such tuples are non-universality witnesses
without the order. Knowledge of the order thus enlarges the set of universal PPT
branches without improving the optimum of part~(i). For $d=n=k=2$,
$c_\star=1/3$ and $\tau_{2,2}=3/5$, and already on the strictly imperfect
ordered tuple $(9/10,11/20)$ the optimal joint fidelity is
$11/14<(9/10)^2$. In contrast to $k=1$, knowledge of the order does not
lower this threshold.

\end{document}